\documentclass[aps, 10pt, prd,
               notitlepage, twocolumn, superscriptaddress,
               longbibliography,
               nofootinbib, floatfix]{revtex4-2}

\usepackage{amsmath}
\usepackage{amssymb}
\usepackage{amsfonts}
\usepackage[utf8]{inputenc}
\usepackage[T1]{fontenc}
\usepackage{mathrsfs}
\usepackage{microtype}
\usepackage[linktocpage,breaklinks]{hyperref}
\usepackage[dvipsnames]{xcolor}
\usepackage{tensor}
\usepackage{bm}
\usepackage{graphicx}
\usepackage{enumitem}

\renewcommand{\arraystretch}{2}

\hypersetup{colorlinks=true,
            citecolor=NavyBlue,
            linkcolor=NavyBlue,
            urlcolor=NavyBlue}
\newcommand{\nn}{\nonumber \\}
\newcommand{\dd}{{\rm d}}
\newcommand{\ii}{{\rm i}}
\newcommand{\ee}{{\rm e}}

\newcommand{\dV}{{\rm d}^{4}x \, \sqrt{-g}}
\newcommand{\rh}{r_\textrm{h}}
\newcommand{\css}{c_\textrm{s}^2}
\newcommand{\ps}{\,(+)}
\newcommand{\mn}{\,(-)}
\newcommand{\pd}{\partial}
\newcommand{\lm}{\ell m}
\newcommand{\lw}{\ell \omega}

\newcommand{\lamo}{\lambda_{\rm o}}
\newcommand{\lame}{\lambda_{\rm e}}
\newcommand{\lameo}{\lambda_{\rm e,\, o}}
\newcommand{\epse}{\varepsilon_{\rm e}}
\newcommand{\epso}{\varepsilon_{\rm o}}

\newcommand{\lamone}{\lambda_{1}}
\newcommand{\lamtwo}{\lambda_{2}}
\newcommand{\lamthree}{\lambda_{3}}
\newcommand{\epsone}{\varepsilon_{1}}
\newcommand{\epstwo}{\varepsilon_{2}}
\newcommand{\epsthree}{\varepsilon_{3}}
\newcommand{\Cinv}{\mathcal{C}}
\newcommand{\Ctinv}{\tilde{\mathcal{C}}}
\newcommand{\kv}{\xi}
\newcommand{\nv}{n}
\newcommand{\rhov}{\rho}

\newcommand{\lambl}{\lambda_{\ell}}
\newcommand{\Lambl}{\Lambda_{\ell}}
\newcommand{\lel}{\ell(\ell+1)}

\newcommand{\fS}{\bar f}
\newcommand{\ft}{\tilde f}

\newcommand{\mpart}{m_{\rm p}}
\newcommand{\rp}{r_{\rm p}}
\newcommand{\phip}{\varphi_{\rm p}}
\newcommand{\thp}{\theta_{\rm p}}
\newcommand{\ut}{u^{t}}
\newcommand{\ur}{u^{r}}

\newcommand{\mlab}[1]{{\scriptscriptstyle\rm #1}}
\newcommand{\RW}{\mlab{RW}}
\newcommand{\ZM}{\mlab{ZM}}
\newcommand{\ZMRW}{\mlab{ZM/RW}}
\newcommand{\PsiRW}{\Psi_{\RW}}
\newcommand{\PsiZM}{\Psi_{\ZM}}
\newcommand{\PsiZMRW}{\Psi_{\ZMRW}}
\newcommand{\Psiax}{\Psi_{\rm ax}}
\newcommand{\Psipol}{\Psi_{\rm pol}}

\newcommand{\dbg}[2]{\delta #1^{#2}}

\newcommand{\dVl}[2]{\delta V^{#2}_{#1}}
\newcommand{\Umix}[2]{\mathcal U^{#2}\if\relax\detokenize{#1}\relax\else_{\rm #1}\fi}
\newcommand{\Wmix}[2]{\mathcal W^{#2}\if\relax\detokenize{#1}\relax\else_{\rm #1}\fi}

\newcommand{\Dgr}{\mathcal{D}_{0}^{2}}
\newcommand{\Dop}{\mathcal{D}^{2}}
\newcommand{\Lrad}{\mathcal{L}}

\newcommand{\ethz}{\affiliation{Institut für Theoretische Physik, ETH Zürich, 8093 Zürich, Switzerland}}
\newcommand{\uiuc}{\affiliation{Department of Physics and Illinois Center for Advanced Studies of the Universe,\\
The Grainger College of Engineering, University of Illinois Urbana-Champaign, Urbana, Illinois 61801, USA}}
\newcommand{\murcia}{\affiliation{Departamento de Física, Universidad de Murcia, Murcia, E-30100, Spain}}
\newcommand{\tubingen}{\affiliation{Theoretical Astrophysics, University of Tübingen, Auf der Morgenstelle 10, D-72076 Tübingen, Germany}}
\newcommand{\virginia}{\affiliation{Department of Physics, University of Virginia, Charlottesville, Virginia 22904, USA}}

\begin{document}
\allowdisplaybreaks[3]

\title{Quasinormal modes and their excitation beyond general relativity. III:\texorpdfstring{\\}{ }
formulation of the inhomogeneous problem}

\author{Giovanni Tambalo} \ethz
\author{Hector O. Silva} \uiuc
\author{Kostas Glampedakis} \murcia \tubingen
\author{Kent Yagi} \virginia

\begin{abstract}
The effective-field-theory (EFT) extension of general relativity adds
higher powers of the Riemann tensor in the action without new light degrees of freedom,
and describes, in a model-independent way, the leading deviations from
general relativity in gravitational waves from black-hole binaries.
For small mass ratios, waveform calculations require the master equations describing
the linear gravitational perturbations to
the larger black hole, sourced by the energy-momentum tensor of the smaller
body.
For a nonrotating black hole, we derive these equations for an arbitrary
energy-momentum tensor and for all the independent cubic and quartic EFT
operators, at linear order in the couplings, complementing existing results
in the literature.
We show that the sources are regular at the horizon by
writing them as scalar projections of the energy-momentum tensor.
The EFT operators introduce higher derivatives of the metric perturbations, and
while the standard order-reduction procedure brings the equations to second order
in the derivatives of the master functions, the procedure moves the higher derivatives
onto the sources.
We extend this procedure with a change of master functions
that brings the sources of every operator to the
same derivative order as in general relativity, making the equations well
suited for numerical integration.
Our equations are the starting point for computing the waveforms of
inspiralling and plunging particles, their ringdown excitation and the
imprint of the loss of isospectrality.
\end{abstract}

\maketitle
\tableofcontents

\section{Introduction}
\label{sec:intro}

The study of the response of black holes to external perturbations dates
back to the works of Regge and Wheeler~\cite{Regge:1957td} and of
Zerilli~\cite{Zerilli:1970se}.
At late times this response is a ringdown, i.e., a superposition of damped
oscillations, the quasinormal modes, whose frequencies depend only on the
parameters of the black hole~\cite{Chandrasekhar:1975zza}.
The amplitude with which each mode contributes to the signal depends, on the
other hand, on the process that perturbs the black hole.
In black-hole perturbation theory this information is carried by the source
term of the master equations, which is built from the energy-momentum tensor
of the perturbing matter~\cite{Zerilli:1970wzz,Martel:2005ir}.

The observation of gravitational waves from the coalescence of black holes
has made it possible to test general relativity with the
ringdown~\cite{LIGOScientific:2025wao}, and has motivated the study of the
quasinormal modes of black holes in theories beyond general relativity; see, e.g., Refs.~\cite{Berti:2015itd,Barack:2018yly,Berti:2018vdi,Berti:2025hly}.
A systematic framework to describe such theories is the effective field
theory (EFT) of gravity, in which general relativity is supplemented by
terms of higher order in the curvature~\cite{Endlich:2017tqa}.
The black holes of this EFT and their quasinormal modes were studied in
Refs.~\cite{Cardoso:2018ptl,Cano:2019ore,deRham:2020ejn,Cano:2021myl,Cano:2023tmv,Cano:2023jbk},
and its length scale was constrained with gravitational-wave
observations~\cite{Sennett:2019bpc,Silva:2022srr,Maenaut:2024oci}.

In our previous works~\cite{Silva:2024ffz,Silva:2026td}, we initiated a
program to understand the quasinormal modes and their excitation in this EFT, focusing on nonrotating black holes.
There, we computed quasinormal frequencies and excitation factors, and
studied the ringdown in the time domain, for the parity-even cubic operator
of the EFT.
These calculations rely on the master equations for metric perturbations of
these black holes in the absence of matter.
The EFT breaks the isospectrality of general relativity: the quasinormal
frequencies of axial and polar parity, equal for the Schwarzschild black
hole~\cite{Chandrasekhar:1975zza}, split into two distinct
values~\cite{Cardoso:2018ptl,deRham:2020ejn,Cano:2021myl,Silva:2024ffz,Weller:2026jqu}.
In the time domain, we found that this splitting of the fundamental
quasinormal frequency is difficult to identify in the gravitational-wave
polarizations and that a deviation from general relativity is easiest to
detect when the polar mode dominates the ringdown~\cite{Silva:2026td}.
In that study, the relative amplitude of the two parities was fixed by hand
through the initial data.

To predict the signal produced by a definite process, for instance, a particle
plunging into the black hole~\cite{Silva:2023cer}, one needs the master
equations in the presence of a source.
The source determines, for instance, how strongly each quasinormal mode is
excited and therefore how the loss of isospectrality appears in the waveform.
The purpose of this paper is to derive these equations systematically.
Three difficulties arise that are absent in general relativity.
First, the EFT operators contain higher derivatives of the metric.
The perturbation equations can be brought to second order in the master
functions, at linear order in the couplings, but the reduction moves the
higher derivatives onto the energy-momentum tensor, and the sources contain up
to four of its radial derivatives.
For a point particle this corresponds to equally high derivatives of delta functions,
which are challenging to handle in numerical schemes.
Second, the regularity of the source terms at the horizon is not manifest.
Hence, checking this physical requirement needs care.
Third, the operators that violate parity couple the perturbations of axial
and polar parity~\cite{Cardoso:2018ptl,Cano:2021myl}.

Master equations with sources were recently obtained in
Ref.~\cite{Cano:2026hlv} for the parity-even cubic and quartic
operators, and applied to the gravitational waves emitted by a test particle
in a circular orbit.
Here we consider the two cubic (even and odd) and the three quartic (even-even, odd-odd and even-odd) operators of the EFT,
including those that violate parity, and we address the three difficulties
above.
We first derive, for each operator, the master equations sourced by an
arbitrary energy-momentum tensor.
We then express the sources in terms of frame scalars, projections of the
energy-momentum tensor and of its derivatives on a frame that is regular
at the horizon, and this makes regularity manifest.
Finally, we determine a set of master functions satisfying second-order
equations that are regular at the horizon, can be written in the time domain, and whose
sources contain at most first-order radial derivatives of the energy-momentum tensor.
The order reduction alone does not achieve this: the new step is a
transformation of the master functions by terms linear in the
energy-momentum tensor, which generalizes the relation between the
Regge--Wheeler and Cunningham--Price--Moncrief functions of general
relativity~\cite{Cunningham:1978zfa}.

This work is organized as follows.
In Sec.~\ref{sec:eft}, we review the EFT extension of general relativity and
its nonrotating black-hole solution.
In Sec.~\ref{sec:constraints}, we also review the phenomenological and theoretical constraints on the EFT of gravity, from the gravitational waves emitted by binary systems to positivity bounds from scattering amplitudes.
In Sec.~\ref{sec:pert}, we define the perturbations of the metric and of the
energy-momentum tensor and describe how we derive the master equations.
In Sec.~\ref{sec:gr}, we derive the master equations with sources in general
relativity.
In Sec.~\ref{sec:cubic}, we do the same for the parity-even
and the parity-odd cubic operators, and in Sec.~\ref{sec:quartic} for the
three quartic operators.
In Sec.~\ref{sec:regularity}, we show that the sources of these equations are
regular at the horizon.
In Sec.~\ref{sec:shifts}, we construct the transformations of the master
functions that lower the derivative order of the sources.
In Sec.~\ref{sec:final}, we collect the master equations in their final
form, Eqs.~\eqref{eq:final_system}, together with
Table~\ref{tab:final_summary}, which lists where each quantity that enters
them is presented.
There, we also compare our results with previous works.
In Sec.~\ref{sec:conclusions}, we summarize our results.
The main text is supplemented by eight appendices.
First, in Appendix~\ref{app:tortoise}, we discuss the choice for the tortoise coordinate on the corrected black-hole backgrounds.
In Appendix~\ref{app:order_reduction}, we show that the order reduction of
the equations is equivalent to solving them order by order in the couplings.
In Appendix~\ref{app:covariant_decomposition}, we give the covariant
decomposition of the energy-momentum tensor, and in
Appendix~\ref{app:point_particle} we apply it to a point particle.
In Appendix~\ref{app:unreduced_sources}, we discuss the sources of the
equations before the transformations of the master functions, and in
Appendix~\ref{app:transformations} we detail how these transformations are
constructed.
In Appendix~\ref{app:coeffs}, we list the coefficients of the effective
potentials, and in Appendix~\ref{app:final_sources} the sources of the final
equations.
Lengthy expressions that are not displayed herein are provided in the ancillary
files of the arXiv submission.

We use units where $c = G = 1$ and the mostly plus metric signature.
Parentheses around indices denote symmetrization, as in
$T_{(\mu\nu)} = (T_{\mu\nu} + T_{\nu\mu})/2$.
Primes and overdots denote derivatives with respect to $r$ and $t$ respectively.
We work at linear order in the couplings of the EFT throughout.

\section{Effective-field-theory extension of general relativity}
\label{sec:eft}

\subsection{Action and field equations}
\label{sec:eft_action}

We consider the EFT extension of general relativity containing only the
metric, with action of the general form~\cite{Endlich:2017tqa,Cano:2019ore}
\begin{equation}
    S = \frac{1}{16 \pi} \int \dV~R
    + \frac{1}{16 \pi} \sum_{n \geqslant 2} {l^{2n - 2}} \, S^{(2n)},
    \label{eq:action_schematic}
\end{equation}
where $l$ is a length scale assumed to be small compared to the length scale
associated with a black hole of mass $M$, i.e., $M \gg l$, and $S^{(2n)}$ is
the action built from $n$th-order curvature terms, which carry $2n$
derivatives of the metric; hence the terminology ``dimension-$2n$ operator.''

Let us review each order of the EFT in turn up to dimension eight and present the action that we study in this paper.
As long as the EFT is built around vacuum general relativity, the
dimension-four operators either can be removed by field redefinitions or
are total derivatives.\footnote{The field redefinitions that remove these operators, and those
that reduce the operators of dimensions six and eight to
Eqs.~\eqref{eq:l6} and~\eqref{eq:L8}, would also change how the metric
couples to any matter fields; for the operators of dimension four, see
Ref.~\cite{Endlich:2017tqa}.
When the source is itself a black hole, such as the
secondary of an extreme-mass-ratio inspiral, the spacetime contains no
matter fields, and the redefinitions act as in vacuum; the energy-momentum
tensor of Eq.~\eqref{eq:action_matter} is then an effective description of
the small black hole as a point particle.}
The leading corrections then arise at dimension six, where only two
operators, cubic in the curvature, exist~\cite{Cano:2019ore},
\begin{align}
    \begin{split}
    \mathscr{L}_{(6)} &=
    \lame \, R_{\mu\nu}{}^{\rho\sigma} R_{\rho\sigma}{}^{\delta\gamma}R_{\delta\gamma}{}^{\mu\nu}
    \\ &\quad
    + \lamo \, R_{\mu\nu}{}^{\rho\sigma} R_{\rho\sigma}{}^{\delta\gamma} \tilde{R}_{\delta\gamma}{}^{\mu\nu} \,,
    \label{eq:l6}
    \end{split}
\end{align}
where
$\tilde{R}_{\mu\nu\rho\sigma} = (1/2) \,  \epsilon_{\mu\nu}{}^{\alpha\beta} R_{\alpha\beta\rho\sigma}$
is the dual of the Riemann tensor and $\epsilon_{\mu\nu\rho\sigma}$ is the
Levi-Civita tensor.
At dimension eight, a basis is formed by three operators that are quartic
in the curvature~\cite{Endlich:2017tqa,Cano:2019ore},
\begin{equation}
  \mathscr{L}_{(8)} = \lamone\,\Cinv^{2} + \lamtwo\,\Ctinv^{2}
                    + \lamthree\,\Cinv\Ctinv \,,
  \label{eq:L8}
\end{equation}
with $\Cinv = R_{\mu\nu\rho\sigma}R^{\mu\nu\rho\sigma}$ and
$\Ctinv = R_{\mu\nu\rho\sigma}\tilde R^{\mu\nu\rho\sigma}$.
The couplings $\lameo$ and $\lambda_{1,2,3}$ are dimensionless.
The operators multiplied by $\lame$, $\lamone$ and $\lamtwo$ preserve parity,
while those multiplied by $\lamo$ and $\lamthree$ violate it.
The sign of the latter two couplings depends on the orientation of the
Levi-Civita tensor.
We take $\epsilon_{t r \theta \varphi} = \sqrt{-g}$ in the coordinates of
Eq.~\eqref{eq:line_element} in the next subsection.
The action we consider is then
\begin{equation}
S = \frac{1}{16 \pi} \int \dV \,
\left[R + {l^{4}}  \mathscr{L}_{(6)} + {l^{6}}  \mathscr{L}_{(8)} \right] + S_{\rm m} \,,
\label{eq:s6_action}
\end{equation}
where $S_{\rm m}$ is the matter action, discussed below.
We work to linear order in the couplings, so that the contributions of the
five operators add, and we consider them one at a time: the dimension-six
operators in Sec.~\ref{sec:cubic}, and the dimension-eight
operators in Sec.~\ref{sec:quartic}.

The field equations, obtained by varying Eq.~\eqref{eq:s6_action} with
respect to $g^{\mu\nu}$, are
\begin{equation}
    \mathscr{E}_{\alpha\beta} = G_{\alpha\beta}
    + \mathscr{S}_{\alpha\beta} - 8\pi T_{\alpha\beta} = 0,
    \label{eq:field_equations_schematic}
\end{equation}
where~\cite{Cano:2019ore,Cano:2021myl}
\begin{subequations}
\label{eq:field_equations}
\begin{align}
    \mathscr{S}_{\alpha\beta}
    &=
    P_{(\alpha}{}^{\rho\sigma\gamma} R_{\beta)\rho\sigma\gamma}
    - \tfrac{1}{2} g_{\alpha\beta} \, \mathscr{L}
    \nn
    &\quad
    + 2 \nabla^{\sigma} \nabla^{\rho} P_{(\alpha|\sigma|\beta)\rho},
    \label{eq:def_field_eqs}
    \\
    P^{\alpha\beta\mu\nu}
    &=
    \frac{\partial \mathscr{L}}{\partial R_{\alpha\beta\mu\nu}},
    \label{eq:def_p_tensor}
\end{align}
\end{subequations}
with
$\mathscr{L} = l^{4} \mathscr{L}_{(6)} + l^{6} \mathscr{L}_{(8)}$.
The explicit form of $P^{\alpha\beta\mu\nu}$ for the parity-even operator
of Eq.~\eqref{eq:l6} is given for example in Ref.~\cite{Silva:2024ffz}.
Here, however, we do not use the covariant field equations directly.
Instead, we derive the perturbation equations from the action expanded to second
order in the perturbations, as described in Sec.~\ref{sec:pert}.

For the matter sector, we expand the action around the background
$\bar g_{\mu\nu}$,
\begin{equation}
  S_{\rm m}
  \simeq
  S_{\rm m}[\Phi, \bar g_{\mu\nu}]
  - \frac{1}{2} \int \dd^4 x \sqrt{- \bar g} \;
  T_{\mu\nu} \, \delta g^{\mu\nu},
  \label{eq:action_matter}
\end{equation}
where $\Phi$ denotes the matter fields,
$\delta g^{\mu\nu} = g^{\mu\nu} - \bar g^{\mu\nu}$, and $T_{\mu\nu}$ is the
energy-momentum tensor of matter.
We take $T_{\mu\nu}$ to have no background component.
It then starts at linear order in the perturbations, the last term in
Eq.~\eqref{eq:action_matter} is quadratic, and it contributes to the
linearized field equations as a source.
Consistency of Eq.~\eqref{eq:field_equations_schematic} requires
$\nabla^{\mu} T_{\mu\nu} = 0$ on the background, which we use repeatedly to
simplify the sources.

\subsection{Nonrotating black-hole solution}
\label{sec:bh_solution}

The nonrotating black-hole solution of the theory~\eqref{eq:s6_action} at
linear order in the couplings was found in
Refs.~\cite{Cano:2019ore,deRham:2020ejn,Cano:2021myl} for the dimension-six
operators and in Refs.~\cite{Cardoso:2018ptl,Cano:2019ore} for the
dimension-eight operators.
The line element in Schwarzschild--Droste coordinates
$x^{\alpha}=\{t,r,\theta,\varphi\}$ is
\begin{equation}
    \dd s^2 =
    - N(r)^2 f(r) \, \dd t^2
    + f(r)^{-1} \, \dd r^2
    + r^2 \, \dd \Omega^2 \,,
    \label{eq:line_element}
\end{equation}
where $\dd \Omega^2 = \dd \theta^2 + \sin^2\theta \, \dd \varphi^2$
is the line element on the unit sphere.
We denote by
\begin{equation} \label{eq:f_sch}
    \fS = 1 - 2M/r \,,
\end{equation}
the familiar Schwarzschild metric function, where $M$ is the Arnowitt--Deser--Misner
mass of the black hole. We write
\begin{equation}
  N(r) = 1 + \varepsilon \, \dbg{N}{\varepsilon}(r) \,,
  \qquad
  f(r) = \fS(r) + \varepsilon \, \dbg{f}{\varepsilon}(r) \,,
  \label{eq:metric_split}
\end{equation}
where $\varepsilon$ stands for the dimensionless coupling of the operator
under consideration,
\begin{equation}
\epse = \frac{\lame \, l^{4}}{M^4} \,,
\quad
\epso = \frac{\lamo \, l^{4}}{M^4} \,,
\quad
\varepsilon_{i} = \frac{\lambda_{i} \, l^{6}}{M^6} \,,
\label{eq:def_eps}
\end{equation}
with $i = 1,\, 2,\, 3$.
The parameter $\epse$ coincides with the parameter $\varepsilon$ of
Refs.~\cite{Silva:2024ffz,Silva:2026td}.

Three of the five operators do not correct the background.
On a static, spherically symmetric metric, the operators multiplied by
$\lamo$ and $\lamthree$, and their contributions to the field equations,
vanish~\cite{Cano:2019ore,Silva:2024ffz}.
The same holds for $\Ctinv^{2}$, because $\Ctinv$ itself vanishes on such a
metric.
At linear order in $\epso$, $\epstwo$ and $\epsthree$, the background is
therefore the Schwarzschild solution, $\dbg{N}{\varepsilon} =
\dbg{f}{\varepsilon} = 0$.

We now present the metric functions for the remaining two operators that correct the background.
For the parity-even cubic operator, $\varepsilon = \epse$, the corrections
are~\cite{Cano:2019ore,deRham:2020ejn}
\begin{subequations}
\label{eq:metric_Nf}
\begin{align}
    \dbg{N}{\epse} &= - 108 \, \frac{M^6}{r^6} \,,
    \label{eq:metric_N}
    \\
    \dbg{f}{\epse} &= 216 \left( 1 - \frac{49}{27} \frac{M}{r} \right)
    \frac{M^6}{r^6} \,.
    \label{eq:metric_f}
\end{align}
The event horizon, located at the largest root of $f$, is at
\begin{equation}
    \rh = 2 M \left( 1 - \frac{5}{16} \, \epse \right).
    \label{eq:event_horizon}
\end{equation}
\end{subequations}
For the quartic operator $\Cinv^{2}$, $\varepsilon = \epsone$, we
find~\cite{Cardoso:2018ptl,Cano:2019ore}
\begin{subequations} \label{eq:q_background}
    \begin{align}
      \dbg{N}{\epsone} &= - 1792 \frac{M^9}{r^9} \,,
      \\
      \dbg{f}{\epsone} &= 4608 \left( 1 - \frac{67}{36} \frac{M}{r} \right) \frac{M^9}{r^9} \,,
    \end{align}
and the event horizon is located at
\begin{equation}
  \rh = 2M\left(1 - \frac{5}{8}\,\epsone\right) \,.
  \label{eq:q_event_horizon}
\end{equation}
\end{subequations}

Finally, we define
\begin{equation}
    \ft = 1 - \rh/r \,,
    \label{eq:f_tilde}
\end{equation}
which, like $f$, vanishes at the horizon.
Here, $\rh$ is the location of the event horizon for the operator under consideration.
For the three operators that do not correct the background, $\rh = 2M$ (as in
general relativity) and $f = \ft = \fS$.
We use $\ft$ throughout the paper, in particular in the master equations,
Eq.~\eqref{eq:canonical_form}. The reason for this is explained next.

\subsection{Resummation}
\label{sec:resummation}

As discussed in Ref.~\cite{Silva:2024ffz}, the expansion in $\epse$ of the
metric functions degrades as $r \to 2M$, where the $\mathcal{O}(\epse)$
terms in Eq.~\eqref{eq:metric_Nf} overtake the general-relativistic ones.
To resolve this issue, one factors $\ft$ out of each metric function and
expands only the remainder,
\begin{equation}
z(r)  = \ft~[1 + \varepsilon \, \delta z(r)],
\quad z~\textrm{arbitrary},
\label{eq:resum_schematic}
\end{equation}
so that the $\mathcal{O}(\varepsilon)$ terms stay uniformly small for
$r \geqslant \rh$.
We refer to this procedure as a ``resummation.''
For the parity-even cubic operator this gives~\cite{Silva:2024ffz}
\begin{subequations} \label{eq:resum_gtt_grr}
    \begin{align}
    \label{eq:gtt_resum_final}
    N^2 f &=
    \ft \left[ 1 - \epse  \left(
    \frac{5 M}{8 r}+\frac{5 M^2}{4 r^2}+\frac{5 M^3}{2 r^3}+\frac{5 M^4}{r^4}
    \right. \right.
    \nonumber \\
    &\quad \left.\left. +\frac{10 M^5}{r^5}+\frac{20 M^6}{r^6}\right)\right],
    \\[2ex]
    \label{eq:resum_f}
    f^{-1} &= \ft^{-1}  \, \left[
    1 + \epse
    \left( \frac{5 M}{8 r} + \frac{5 M^2}{4 r^2} + \frac{5 M^3}{2 r^3}
    \right.
    \right.
    \nn
    & \left.\left. \quad
    + \frac{5 M^4}{r^4} + \frac{10 M^5}{r^5} - \frac{196 M^6}{r^6}
    \right)\right].
    \end{align}
\end{subequations}
For the quartic operator $\Cinv^{2}$ the same steps give
\begin{subequations} \label{eq:q_resum_gtt_grr}
    \begin{align}
    N^2 f &=
    \ft \left[ 1 - \epsone \left(
    \frac{5 M}{4 r} + \frac{5 M^{2}}{2 r^{2}} + \frac{5 M^{3}}{r^{3}}        \right. \right. \nonumber\\
    &\left.\left. \quad + \frac{10 M^{4}}{r^{4}} + \frac{20 M^{5}}{r^{5}} + \frac{40 M^{6}}{r^{6}} + \frac{80 M^{7}}{r^{7}}    \right. \right. \nonumber\\
    &\left.\left. \quad + \frac{160 M^{8}}{r^{8}} - \frac{704 M^{9}}{r^{9}}
    \right)\right],
    \\[2ex]
    f^{-1} &= \ft^{-1}  \,
    \left[ 1 + \epsone \left(
    \frac{5 M}{4 r} + \frac{5 M^{2}}{2 r^{2}} + \frac{5 M^{3}}{r^{3}} \right. \right. \nonumber\\
    &\left.\left.\quad + \frac{10 M^{4}}{r^{4}} + \frac{20 M^{5}}{r^{5}} + \frac{40 M^{6}}{r^{6}} \right.\right.\nonumber\\
    &\left.\left.\quad + \frac{80 M^{7}}{r^{7}} + \frac{160 M^{8}}{r^{8}} - \frac{4288 M^{9}}{r^{9}}
    \right)\right].
    \end{align}
\end{subequations}
We will use the same construction in the master equations, where $\ft$ multiplies the effective potentials and the sources.
Inside terms that already carry one power of the couplings the difference
between $f$ and $\fS$ is $\mathcal{O}(\varepsilon^2)$ and can be neglected.

\subsection{Constraints on the effective field theory and its applicability}
\label{sec:constraints}
Having defined the main quantities in the EFT allows us to comment on the
regimes where useful bounds on the EFT can be obtained.

\subsubsection{Observational constraints}
Gravitational-wave observations already constrain the size of the EFT
operators.
The analyses use either the ringdown~\cite{Silva:2022srr,Maenaut:2024oci},
the complete inspiral-merger-ringdown signal~\cite{Liu:2024atc}, or the
inspiral alone~\cite{Sennett:2019bpc}.
Each of them considers a subset of the operators.
For instance, Ref.~\cite{Silva:2022srr} sets $\lame = \lamo = 1$ for the
cubic operators and considers $\Cinv^{2}$ separately, while
Ref.~\cite{Maenaut:2024oci} considers $\lame$, $\lamone$ and $\lamtwo$ one at
a time.
No analysis constrains the parity-odd couplings $\lamo$ and $\lamthree$
separately.
The bounds obtained are mostly of order $l \lesssim 35\,{\rm km}$.
In terms of the black-hole mass, the couplings of Eq.~\eqref{eq:def_eps} read
\begin{align}
  \begin{split}
  \varepsilon_{\rm e,o} &\simeq 0.39 \, \lambda_{\rm e,o} \left(\frac{l}{35\,{\rm km}}\right)^{4} \left(\frac{30\,M_\odot}{M}\right)^{4} ,
  \\
  \varepsilon_{i} &\simeq 0.24 \, \lambda_{i} \left(\frac{l}{35\,{\rm km}}\right)^{6} \left(\frac{30\,M_\odot}{M}\right)^{6} .
  \label{eq:eps_mass_scaling}
  \end{split}
\end{align}
The inspiral-only analysis instead disfavors a window around
$l \sim 150\,{\rm km}$ for $\Cinv^{2}$, where the black holes are smaller
than $l$~\cite{Sennett:2019bpc}.
Recently, a stronger bound on $\lame$ has been obtained from the quasi-periodic
oscillations of the x-ray binary GRO J1655$-$40~\cite{Allahyari:2025bvf}, giving
$l \lesssim 9\, {\rm km}$.\footnote{This bound relies on a model of the
accretion flow, and corresponds to $|\epse|$ of order one for the black hole of
that system.}

Cosmological probes and bounds from the propagation speed give no relevant
constraints on the EFT operators~\cite{Endlich:2017tqa}. For instance, the
speeds of gravitational waves and electromagnetic signals are modified in the EFT, but only within a
distance of order $M$
around the black hole, which gives extremely small corrections.

\subsubsection{Theoretical bounds}
\label{sec:theory_bounds}

We briefly comment on the theoretical bounds on the operators considered
here.

\begin{itemize}[leftmargin=*]
    \item \textit{Causality bounds:} The cubic operators of Eq.~\eqref{eq:l6} are special as they modify the
three-graviton amplitude around flat space and thus also the scattering of
gravitons at large impact parameter $b$, in a polarization-dependent way~\cite{Camanho:2014apa}.
The couplings enter through the combination $|\lame + \ii\lamo|$, and
causality of this scattering process constrains them~\cite{Camanho:2014apa}.
For asymptotically flat spacetimes, in $D > 4$ dimensions,
one of the two
polarizations acquires a time advance that violates asymptotic causality,
unless new physics appears at the length scale $l$.
If the completion is tree-level, then an infinite tower of
states of spin larger than two enter at $l$~\cite{Camanho:2014apa}, while for
loop-level, but still weakly coupled completions, one needs a large number of
species; see Ref.~\cite{Serra:2022pzl}.
In asymptotically flat spacetimes with $D = 4$, the bound is harder to
establish, because asymptotic causality is not a useful criterion: the
Shapiro time delay of general relativity grows logarithmically with distance,
and no EFT produces an asymptotic time advance~\cite{Bucciotti:2026svg}.
If the bound holds nonetheless, gravity is strongly modified at distances
below $l$, which laboratory tests exclude, barring environmental
effects~\cite{Endlich:2017tqa,Serra:2022pzl}.
Keeping this compelling argument in mind, we remain agnostic and consider
the effects of all the cubic and quartic operators.

\item \textit{Positivity bounds:} Related constraints follow from positivity bounds~\cite{Adams:2006sv}.
Dispersion relations express EFT coefficients as integrals of the
imaginary part of the $2 \to 2$ scattering amplitude, positive by unitarity,
and therefore require certain combinations of the coefficients to be
positive; for gravity see
Refs.~\cite{Bellazzini:2015cra,Bern:2021ppb,Caron-Huot:2022ugt}.
The dispersion relations with two subtractions, which are needed to
compare the couplings with $G$, contain the $t$-channel pole of graviton
exchange: in $D = 4$ this requires an infrared cutoff, on which the bounds
depend logarithmically~\cite{Caron-Huot:2022ugt,Bellazzini:2025bay}.
Up to this logarithm, $|\lame + \ii\lamo|\, l^4$ and
$(\lamone + \lamtwo)\, l^6$ are bounded by the corresponding powers of the
cutoff length, as expected from dimensional
analysis~\cite{Caron-Huot:2022ugt}.
The dispersion relations with more subtractions do not contain the pole.
They require $\lamone,\, \lamtwo \geqslant 0$ and, in our normalization,
$\lamthree^2 \leqslant 4\lamone\lamtwo$~\cite{Gruzinov:2006ie,Endlich:2017tqa,Bellazzini:2015cra,Caron-Huot:2022ugt},
and a cubic coupling must be accompanied by quartic ones,
$\lamone + \lamtwo \gtrsim |\lame + \ii\lamo|^2$ when $l$ is of the order
of the cutoff length~\cite{Bern:2021ppb,Caron-Huot:2022ugt}.
Graviton loops correct these bounds only at relative order
$(\ell_{\rm P}/l)^2$, where $\ell_{\rm P} = \sqrt{\hbar G}$ is the Planck
length~\cite{Caron-Huot:2022ugt,Chang:2025cxc}.

\item \textit{Propagation speed and hyperbolicity:} Contrary to a naive expectation, these bounds do not require the metric
perturbations to propagate more slowly than light.
The propagation speeds of Eqs.~\eqref{eq:sound_speed}
and~\eqref{eq:q_cs2}, given below, can be larger or smaller than one~\cite{deRham:2020ejn}: for $\epse$ this
depends on its sign, and for $\epsone \geqslant 0$, as required by
positivity, the speed exceeds one; see also Ref.~\cite{deRham:2019ctd}.
This is not in tension with causality since in the presence of
gravity the local comparison with the light cone of the background metric
has no invariant meaning~\cite{Bucciotti:2026svg}.\footnote{The speed can be
set to one by a change of the radial variable and a rescaling of the
master function, at the price of a modified potential; see Appendix~B of Ref.~\cite{Silva:2026td}.}

The requirement that the EFT breaks down before the principal symbol of the
perturbations loses hyperbolicity~\cite{Bucciotti:2026svg} does not constrain the
EFT of gravity either.
This criterion applies when the field equations are of second order and
can be trusted where the background changes the principal symbol at order
one, as in Ref.~\cite{Nicolis:2004qq}.
This is not our case: in perturbation theory in the couplings, the
differential operator at each order is that of general relativity, and the
corrections act as sources; see Appendix~\ref{app:order_reduction}.
\end{itemize}

\subsubsection{Regime of validity}
Given the phenomenological constraints, let us highlight in what situations
our EFT can be applied for gravitational-wave physics, and in particular for binary systems; we
assume both are black holes, but the same arguments apply to other compact objects.
The system is then described by the EFT only if the length scale $l$ is smaller than the size of
each of its components.
Consider the parity-even cubic operator and two black holes of masses
$M_1 \geqslant M_2$, with mass ratio $q = M_2/M_1$, and let
$\varepsilon_{M_i} = \lame\, l^4/M_i^4$ be the coupling of
Eq.~\eqref{eq:def_eps} evaluated on each of them. (We use this notation only in this subsection.)
Both must satisfy $\varepsilon_{M_i} \lesssim 1$ for the same $l$ and $\lame$.
Thus, $\varepsilon_{M_1} = q^4\, \varepsilon_{M_2} < \varepsilon_{M_2} < \mathcal O(1)$.
Given the steep dependence on $q$, measurable effects are possible only for comparable-mass black holes. For example, with
$q = 0.1$
and $\varepsilon_{M_2} \sim 0.3$ one gets $\varepsilon_{M_1} \sim 3 \times 10^{-5}$.
For quartic operators, the situation worsens, as $q^4$ is replaced by~$q^6$.

We now apply these estimates to current and planned detectors, for the parity-even cubic operator with $\lame = 1$ and the scale $l$ close to the upper limit set by gravitational-wave observations, $l \sim 35 \, {\rm km}$. Binaries observable by the LIGO--Virgo--KAGRA collaboration have component masses of about $10$ to $60 \, M_\odot$, for which $\varepsilon_{M_i}$ decreases from about $30$ to $0.02$. The EFT therefore applies only to the heaviest binaries: requiring $\varepsilon_{M_1}, \, \varepsilon_{M_2} \lesssim 0.3$ gives $M_2 \gtrsim 30 \, M_{\odot}$, that is, both components must be heavier than about $30\,M_\odot$.
For the sources measurable by the Laser Interferometer Space Antenna (LISA), with masses in the range $10^5$ to $10^7\,M_\odot$, the couplings are much smaller, $\varepsilon_{M_i} \lesssim 3 \times 10^{-15}$ to $3 \times 10^{-23}$, making the EFT corrections in practice irrelevant.

Here, we are idealizing the companion as a point source. This is a valid
approximation in the limits of either very small $q$ or early times in the inspiral
process.
From the comments above, the first case of small $q$ is in practice not
compelling for testing the EFT operators.
However, formulating the problem for a point-particle companion is useful
for connecting the inspiral phase with the ringdown phase, and thus for providing
a complete model for the inspiral-merger-ringdown process.

\section{Black-hole perturbations}
\label{sec:pert}

In this section, we define the perturbations of the metric and of the
energy-momentum tensor, and describe how we derive the master equations.

\subsection{Multipole decomposition}
\label{sec:decomposition}

We expand the metric as $g_{\mu\nu} = \bar{g}_{\mu\nu} + h_{\mu\nu}$ and
decompose $h_{\mu\nu}$ and $T_{\mu\nu}$ in tensor spherical harmonics,
following Martel and Poisson~\cite{Martel:2005ir}.
Lowercase indices $a, b = \{t, r\}$ label the time and radial coordinates and
uppercase indices $A, B = \{\theta, \varphi\}$ the coordinates on the unit sphere.
We denote by $Y^{\lm}$, $Y_A^{\lm}$ and $Y_{AB}^{\lm}$ the scalar, vector, and
tensor harmonics of even parity, and by $X_A^{\lm}$ and $X_{AB}^{\lm}$ their
odd-parity counterparts.
The odd-parity harmonics are built with the Levi-Civita tensor of the unit
sphere, for which the orientation of Sec.~\ref{sec:eft_action} gives
$\varepsilon_{\theta\varphi} = \sin\theta$.
They coincide with those of Ref.~\cite{Martel:2005ir}; their definition is
given in Appendix~\ref{app:covariant_decomposition}.

In the odd-parity (axial) sector we expand,
\begin{subequations}\label{eq:odd_sector_dec}
\begin{align}
    h_{aB} &= \sum_{\lm} h_{a}^{\lm} X_{B}^{\lm}\,, \\
    8 \pi \,T_{aB} &= \sum_{\lm} s_{a}^{\lm} X_{B}^{\lm}\,, \\
    8 \pi \,T_{AB} &= \sum_{\lm} r^2 s_{2}^{\lm} X_{AB}^{\lm}\,,
\end{align}
\end{subequations}
with $h_{ab} = 0 = T_{ab}$.
We write $h_0 = h_t^{\lm}$, $h_1 = h_r^{\lm}$, and likewise $s_0$, $s_1$,
$s_2$ for the multipoles of the energy-momentum tensor, and suppress the
harmonic indices hereafter.
We adopt the Regge--Wheeler gauge, $h_{AB}=0$.

In the even-parity (polar) sector we expand,
\begin{subequations}
\label{eq:even_sector_dec}
\begin{align}
    h_{ab} &= \sum_{\lm} p_{ab}^{\lm} \, Y^{\lm}\,,\\
    h_{AB} &= \sum_{\lm} r^2 \, K^{\lm} \, \Omega_{AB} Y^{\lm}\,,\\
    8 \pi \, T_{ab} &= \sum_{\lm} \chi_{ab}^{\lm} \, Y^{\lm}\,,\\
    8 \pi \, T_{aB} &= \sum_{\lm} \sigma_{a}^{\lm} \, Y_{B}^{\lm}\,, \\
    8 \pi \, T_{AB} &= \sum_{\lm} r^2\left(\zeta^{\lm} \, \Omega_{AB}\,  Y^{\lm} + \sigma_{2}^{\lm} \, Y_{AB}^{\lm}\right),
\end{align}
\end{subequations}
where $\Omega_{AB}$ is the metric of the unit sphere.
Here we again adopted the Regge--Wheeler gauge, in which $h_{aB} = 0$
and $h_{AB}$ has no component along $Y_{AB}^{\lm}$.
We define
\begin{align}
  H_0 &= \frac{p_{tt}}{N^2 f} , &
  H_1 &= p_{tr}, &
  H_2 &= f p_{rr} - u K - v K' ,
  \label{eq:def_H012}
\end{align}
and, for the multipoles of the energy-momentum tensor,
\begin{equation}
\begin{aligned}
  \chi_0 &= \frac{\chi_{tt}}{N^2 f} \,, &\quad
  \chi_1 &= \chi_{tr} \,, &\quad
  \chi_2 &= f \chi_{rr} \,,
  \\
  \sigma_0 &= \sigma_t \,, &\quad
  \sigma_1 &= \sigma_r \,.
\end{aligned}
\label{eq:def_chi_sigma}
\end{equation}
The functions $u(r)$ and $v(r)$ in Eq.~\eqref{eq:def_H012} are at our
disposal.
They correspond to \emph{field redefinitions}, not to gauge choices.
We will fix them later so that $H_2$ is directly related to the propagating polar
degree of freedom and, in the EFT, so that the relation between $K$ and the
master function remains independent of $\omega$, when working in the
frequency domain.

Because the background is static and spherically symmetric, the
perturbation equations do not depend on the azimuthal number $m$.
We set $m = 0$ without loss of generality, so that the angular dependence
reduces to Legendre polynomials $P_\ell(\cos\theta)$.
The quadratic action is then integrated over the sphere.
The integrals of products of two harmonics that this requires are the norms
of the harmonics, Eq.~\eqref{eq:app_harmonic_norms}, together with the
orthogonality of harmonics of different type.

Before proceeding, let us make a few remarks about notation.
We will use the multipole shorthands of Ref.~\cite{Silva:2024ffz},
\begin{equation}
    \lambl = {(\ell + 2) (\ell - 1)}/{2},
    \quad \textrm{and} \quad
    \Lambl = \lambl + {3M}/{r},
\label{eq:def_lambdas}
\end{equation}
and consider the radiative multipoles, $\ell \geqslant 2$.
The multipole factor $\lambl$ should not be confused with the couplings
$\lamone$, $\lamtwo$, and $\lamthree$ of Eq.~\eqref{eq:L8}.
In the master equations, we work in the frequency domain, i.e., we write
$F(t, r) = (2\pi)^{-1} \int \dd\omega \, \exp(-\ii\omega t) \, F(\omega, r)$
for every perturbation, and we use the same symbol for a function and
its transform.
A time derivative becomes a factor $-\ii\omega$.

\subsection{Conservation equations}
\label{sec:conservation}

The conservation of the energy-momentum tensor on the background,
$\nabla_\mu T^{\mu\nu} = 0$, provides one equation in the axial sector and
three in the polar sector.
They relate the multipoles, and we use them to reduce the number of
independent multipoles in the sources.
In the axial sector, the $\varphi$ component gives
\begin{equation}
  \frac{1}{N r^2}\,\bigl(N r^2 f\, s_1\bigr)'
  - \frac{\dot s_0}{N^2 f}
  - \lambl\, s_2 = 0
  \,.
  \label{eq:cons_axial}
\end{equation}
In the frequency domain, this equation is algebraic in $s_0$ and $s_2$,
so that either can be eliminated in favor of the remaining multipoles.
In the polar sector, the radial component is
\begin{align}
  &f\,\chi_2' - \frac{\dot\chi_1}{N^2}
  + \left(\frac{f'}{2f} + \frac{N'}{N} + \frac{2}{r}\right) f\,\chi_2
  \nn
  &\quad
  + \left(\frac{f'}{2f} + \frac{N'}{N}\right) f\,\chi_0
  - \frac{\lel\, f\,\sigma_1}{r^2}
  - \frac{2 f\,\zeta}{r} = 0 \,,
  \label{eq:cons_R}
\end{align}
and the $t$ and $\theta$ components are
\begin{subequations}
\label{eq:cons_TTheta}
\begin{align}
  \frac{1}{N r^2}\,\bigl(N r^2 f\, \chi_1\bigr)'
  - \dot\chi_0
  - \frac{\lel}{r^2}\, \sigma_0 &= 0
  \,,
  \label{eq:cons_T}
  \\
  \frac{1}{N r^2}\,\bigl(N r^2 f\, \sigma_1\bigr)'
  - \frac{\dot\sigma_0}{N^2 f}
  + \zeta - \lambl\, \sigma_2 &= 0
  \,,
  \label{eq:cons_Theta}
\end{align}
\end{subequations}
respectively. In the Regge--Wheeler gauge, the multipoles $\sigma_0$, $\sigma_1$, and
$\sigma_2$ do not couple directly to the metric perturbations, and the
sources are built from $\{\chi_0,\, \chi_1,\, \chi_2,\, \zeta\}$.
Equation~\eqref{eq:cons_R} is linear in $\zeta$ and can be used to eliminate
it in favor of $\{\sigma_1,\, \chi_0,\, \chi_1,\, \chi_2\}$, or vice versa.
The two choices define two equivalent sets of independent multipoles for the
polar sources.
We state which one is used for each result.

\subsection{Derivation of the master equations}
\label{sec:strategy}

Rather than perturbing the covariant field
equations~\eqref{eq:field_equations_schematic}, we expand the
action~\eqref{eq:s6_action}, including the matter
term~\eqref{eq:action_matter}, to second order in the perturbations,
integrate over the sphere, and vary with respect to the perturbations of the
metric.
For each multipole, and for the operator with coupling $\varepsilon$, the
action at second order in the perturbations and at linear order in $\varepsilon$
takes the form
\begin{equation}
  S = \frac{1}{16\pi} \int \dd t \, \dd r \,
  \bigl( \Lrad_{\rm GR} + \varepsilon \, \Lrad_{\varepsilon} \bigr) \,,
  \label{eq:radial_action}
\end{equation}
where the \emph{radial Lagrangians} are the integrals over the unit sphere
\begin{equation}
  \Lrad_{\rm GR} \equiv \int \dd\Omega \; \mathscr{L}_{\rm GR} \,,
  \qquad
  \Lrad_{\varepsilon} \equiv \int \dd\Omega \; \mathscr{L}_{\varepsilon} \,,
  \label{eq:radial_lagrangians}
\end{equation}
where $\dd\Omega = \sin\theta \, \dd\theta \, \dd \varphi$. Here,
$\sin\theta \, (\mathscr{L}_{\rm GR} + \varepsilon \, \mathscr{L}_{\varepsilon})$
is the term of second order in the perturbations of
$\sqrt{-g} \, (R + \mathscr{L})
- 8\pi \sqrt{-\bar g} \; T_{\mu\nu} \, \delta g^{\mu\nu}$,
cf.\ Eqs.~\eqref{eq:s6_action} and~\eqref{eq:action_matter}.
The first term, $\mathscr{L}_{\rm GR}$, is its value in general relativity.
The second, $\mathscr{L}_{\varepsilon}$, contains the contribution of the
operator and, for the two operators that correct the background, that of the
corrections $\dbg{N}{\varepsilon}$ and $\dbg{f}{\varepsilon}$ of
Eq.~\eqref{eq:metric_split}.
The radial Lagrangians are functionals of the multipoles of the metric, which
we indicate as arguments, e.g., $\Lrad_{\rm GR}[h_0, h_1]$ for the axial
sector of general relativity; the multipoles of the energy-momentum tensor
enter linearly.
Their expressions for the EFT operators are lengthy, and we provide them in
the ancillary files.
A similar Lagrangian treatment of black-hole perturbations, in vacuum, can
be found, e.g., in Refs.~\cite{Ripley:2017kqg,Tomikawa:2021pca,Hui:2020xxx}.
In general relativity, for each parity, we first solve the equations for the
dependent metric functions in terms of the dynamical one and of the
multipoles of the energy-momentum tensor.
We then insert these solutions in the equation for the dynamical function,
and obtain one master equation for each parity.

In the EFT, we follow the same procedure at linear order in the couplings.
The EFT operators contain higher derivatives of the metric, and the
perturbation equations therefore contain derivatives of order higher than
two.
Since we work to linear order in the couplings, such terms can be
\emph{order-reduced}, as in Ref.~\cite{Cardoso:2018ptl}: inside the $\mathcal{O}(\varepsilon)$ terms we use the
equations of general relativity to remove every radial derivative of the metric
perturbations beyond the second, at the price of additional source terms.
In Appendix~\ref{app:order_reduction}, we show that this procedure is
equivalent to solving the equations order by order in the couplings.
It also removes the spurious modes associated with the higher
derivatives; see, e.g., Ref.~\cite{Creminelli:2005qk}.

We look for master equations that are
\begin{itemize}
    \item[(i)] of second order in the radial derivatives of the master functions,
    \item[(ii)] written in the resummed form of Eq.~\eqref{eq:resum_schematic}, with $\ft$ multiplying the potentials and the sources, and
    \item[(iii)] sourced by terms that are regular at the horizon, local in time, and
contain at most first radial derivatives of the energy-momentum tensor.
\end{itemize}
The last requirement matters in practice for numerical evaluations.
For a point particle, a source with high derivatives of the multipoles
requires equally high derivatives of delta functions.
The equations obtained from the order reduction do not satisfy it, since
their sources contain up to four radial derivatives of the multipoles.
We therefore proceed in two steps.
We first derive the master equations for the Regge--Wheeler (RW) and
Zerilli--Moncrief (ZM) functions $\PsiRW$ and $\PsiZM$.
We then transform the master functions by terms linear in the
energy-momentum tensor (in the axial sector, together with a factor
$-\ii\omega/2$, as for the Cunningham--Price--Moncrief (CPM) function of
general relativity), and obtain sources that satisfy requirement~(iii).
We denote the transformed master functions by $\Psiax$ and $\Psipol$.
In general relativity, the former is the CPM function and the latter
coincides with $\PsiZM$.

For each master function $\Psi_X$, where $X$ is one of ``${\rm RW}$,''
``${\rm ZM}$,'' ``${\rm ax}$'' and ``${\rm pol}$,'' we write the master equation in the canonical form
\begin{align}
  \left[ \frac{\dd^2}{\dd x^2}
  + \frac{\omega^2}{\css} - \ft\,V_X \right]
  \Psi_{X} = \ft\,
  S_X
   \,,
  \label{eq:canonical_form}
\end{align}
where $x$ is the tortoise coordinate, $\css$ is the square of the propagation
speed,\footnote{As for other quantities corrected by the EFT operators, $\css$ is also expanded in $\varepsilon$ as $\css = 1 + \varepsilon \, \delta \css $. Since we work up to linear order in $\varepsilon$, the expression $\omega^2 / \css$ should be expanded at the same order. We prefer keeping this expansion implicit to keep the potential $V_X$ $\omega$-independent.} $\ft$ is the function of Eq.~\eqref{eq:f_tilde}, and $V_X = \bar V_X + \varepsilon\,\dVl{X}{\varepsilon}$ is the effective potential. The latter reduces to the potential $\bar V_X$ of general relativity as $\varepsilon \to 0$.
The propagation speed and the potentials are given in the following
sections.
Similarly, $S_X = \bar S_X + \varepsilon\,\delta S^{\varepsilon}_X$ is the source.
It reduces to the source $\bar{S}_X$ of general relativity as $\varepsilon \to 0$, and
$\delta S^{\varepsilon}_X$ incorporates the corrections from the operator with coupling $\varepsilon$.
Here and below, $V_X$, $S_X$ and $\css$ carry no label for the operator:
they refer to the operator under consideration.
For the operators that violate parity, the left-hand side also contains terms
that couple the two parities.
For the operators that preserve parity, and with the variables $\Psiax$ and $\Psipol$,
the sources $\bar S_X$ keep
the form of general relativity but contain terms of
$\mathcal{O}(\varepsilon)$ from corrections to $f$ and $N$; see Sec.~\ref{sec:final}.

Since the transformation of Sec.~\ref{sec:shifts} changes only the sources, the potentials are not affected: $V_{\rm ax} = V_{\RW}$ and $V_{\rm pol} = V_{\ZM}$.
The functions that couple the two parities are labeled by the parity,
``ax'' in the equation for $\PsiRW$ or $\Psiax$ and ``pol'' in that for
$\PsiZM$ or $\Psipol$.
In vacuum, $\PsiRW$ and $\PsiZM$ obey the equations of
Refs.~\cite{Silva:2024ffz,Silva:2026td}, where they were denoted by
$X^{(-)}_{\lw}$ and $X^{(+)}_{\lw}$; their potentials $V^{(-)}_\ell$ and $V^{(+)}_\ell$ are our $\ft\,V_{\RW}$ and $\ft\,V_{\ZM}$.

\section{General relativity}
\label{sec:gr}

We first consider general relativity, i.e., we set all the EFT couplings to
zero.
This fixes the master functions, the effective potentials and the
conventions for the sources that we use in the following sections.

\subsection{Axial sector}
\label{sec:gr_axial}

In the axial sector, the radial Lagrangian of
Eq.~\eqref{eq:radial_lagrangians} is a functional of $h_0$ and $h_1$ only,
$\Lrad_{\rm GR}[h_0, h_1]$, and a single combination of them is dynamical.
We vary it with respect to both functions and move to the frequency domain.
The equation obtained from the variation with respect to $h_1$ gives $h_0'$
in terms of $h_0$, $h_1$ and the multipoles; with it, the equation obtained
from the variation with respect to $h_0$ becomes algebraic in $h_0$, which
can then be eliminated, and we obtain a single wave equation for $h_1$.
We introduce the Regge--Wheeler master function
\begin{equation}
  \PsiRW =  \frac{A f}{r} \; h_1
  \,,
  \label{eq:def_Psi_RW}
\end{equation}
where $A(r) = 1$ in general relativity.
In terms of $\PsiRW$ and of the tortoise coordinate
\begin{equation}
\label{eq:def_tortoise}
    \frac{\dd x}{\dd r}
    = \sqrt{- \frac{g_{rr}}{g_{tt}}}
    = \frac{1}{Nf}\,,
\end{equation}%
that maps the domain
$r \in [ \rh,\, +\infty)$ into $x \in (-\infty,\, +\infty)$
within the validity of the EFT, as discussed in Appendix~\ref{app:tortoise},
the equation takes the canonical form
\begin{equation}
  \label{eq:rw_gr}
  \left[
   \frac{\dd^2}{\dd x^2}
    + \omega^2 - \fS \, \bar V_{\RW}
  \right] \PsiRW
    = \fS \, \bar S_{\RW}
  \,,
\end{equation}
with the Regge--Wheeler potential~\cite{Regge:1957td}
\begin{equation}
  \bar V_{\RW}
  =
  \frac{\lel}{r^2}
  - \frac{6 M}{r^3}
  \,,
  \label{eq:pot_rw}
\end{equation}
and the source
\begin{equation}
   \bar S_{\RW}
  =
  -\frac{2 \fS}{r} \, s_1+ r \fS s_2' + \frac{2 M}{r}\, s_2
  \,,
 \label{eq:S_RW_GR}
\end{equation}
where we used the conservation equation~\eqref{eq:cons_axial} to eliminate
$s_0$.

The master function most directly related to the gravitational radiation at
infinity is the CPM function
$\Psiax$~\cite{Cunningham:1978zfa,Martel:2005ir,Nagar:2005ea}.
In the presence of matter, it is related to $\PsiRW$ by
\begin{equation}
  \PsiRW
  =
  - \frac{\ii \omega}{2} \, \Psiax + \frac{f r}{\lambl} s_1
  \,,
  \label{eq:RW_to_CPM}
\end{equation}
which in the time domain reads
$\PsiRW = \dot \Psi_{\rm ax}/2 + frs_1/\lambl$.
Here, $f$ is the metric function of Eq.~\eqref{eq:metric_split}, which is
equal to $\fS$ in general relativity; we write the relation in this form
for later use.
The function $\Psiax$ obeys the same homogeneous equation as $\PsiRW$, with
the source
\begin{equation}
  \bar S_{\rm ax}
  =
  -\frac{2 r}{\lambl} \left( s_0' + \ii \omega s_1 \right)
  \, .
  \label{eq:CPM_source_GR}
\end{equation}
Notice that the two sources use the conservation equation in opposite
directions.
Namely, the source of the CPM equation, Eq.~\eqref{eq:CPM_source_GR}, is written
with $\{s_0, s_1\}$, whereas in Eq.~\eqref{eq:S_RW_GR} we used the
conservation equation to trade $s_0$ for $s_2$.
In Eq.~\eqref{eq:RW_to_CPM}, $\Psiax$ is multiplied by a function of
$\omega$ only, and the remaining term is linear in the energy-momentum
tensor.
The effective potentials are identical, $\bar V_{\rm ax} = \bar V_{\RW}$, hence the
quasinormal-mode spectrum is the same for the two master functions, and only the source
differs.
We use this freedom systematically in Sec.~\ref{sec:shifts}.

\subsection{Polar sector}
\label{sec:gr_polar}

In the polar sector, the radial Lagrangian is a functional of $H_0$, $H_1$,
$H_2$ and $K$, $\Lrad_{\rm GR}[H_0, H_1, H_2, K]$, and also contains a
single dynamical function.
Up to total derivatives, it is linear in $H_0$, which is therefore a
Lagrange multiplier, and it contains $H_1$ without derivatives, so that
$H_1$ is an auxiliary function.
We take $H_2$ as the dynamical function and treat $\{H_0, H_1, K\}$ as
dependent functions.
In the frequency domain, the equations obtained by varying with respect to
$H_0$, $H_1$ and $K$ can be solved algebraically for $K$, $H_1$ and $H_0$,
respectively, in terms of $H_2$, its first derivative, and the multipoles of
the energy-momentum tensor, once the functions $u$ and $v$ of
Eq.~\eqref{eq:def_H012} are fixed.
We set $v = r$, which removes the term proportional to $K''$ from the
equation obtained by varying with respect to $H_0$, and further require that the
same equation contain no term proportional to $K'$.
This gives
\begin{equation}
  u = -\frac{\Lambl}{\fS}
  \,.
  \label{eq:solu_gr}
\end{equation}
We then solve the three equations for $\{H_0, H_1, K\}$ in terms of the
dynamical function $H_2$ and of the multipoles.
We introduce the Zerilli--Moncrief master function~\cite{Zerilli:1970se,Moncrief:1974am,Martel:2005ir}
\begin{equation}
  \PsiZM = \frac{2 B r \fS}{\lel\,\Lambl}\,H_2 \,,
  \label{eq:def_Psi_ZM}
\end{equation}
where $B(r) = 1$ in general relativity.
It obeys
\begin{equation}
  \left[\frac{\dd^2}{\dd x^2}
  + \omega^2 - \fS \, \bar V_{\ZM}
  \right] \PsiZM
  = \fS \, \bar S_{\ZM} \,,
  \label{eq:zm_gr}
\end{equation}
with the Zerilli potential~\cite{Zerilli:1970se}, in the form of
Ref.~\cite{Silva:2024ffz},
\begin{align}
    \bar V_{\ZM} &= \frac{1}{(r \Lambl)^2} \left[
        2 \lambl^2 \left(\Lambl + 1\right)
        + \frac{18 M^2}{r^2} \left( \lambl + \frac{M}{r} \right)
    \right].
    \nonumber \\
    \label{eq:pot_zerilli}
\end{align}

For the source, we use the conservation equation~\eqref{eq:cons_R} to
eliminate $\zeta$ in favor of $\{\sigma_1, \chi_0, \chi_1, \chi_2\}$.
In terms of these multipoles the source contains only their first
derivatives.
We write it as
\begin{equation}
  \bar S_{\ZM} =
    \bar S_{\ZM}|_{\sigma_1}
  + \bar S_{\ZM}|_{\chi_0}
  + \bar S_{\ZM}|_{\chi_1}
  + \bar S_{\ZM}|_{\chi_2} \,,
  \label{eq:S_pol_GR_sum}
\end{equation}
where each term collects the contributions of one multipole,
\begin{widetext}
\begin{subequations}
\label{eq:S_pol_GR_terms}
\begin{align}
  \bar S_{\ZM}|_{\sigma_1} &=
\frac{2}{\Lambl \lambl} \left[\frac{6 M^{2}}{r^{2}} + (\lambl - 1) \frac{3 M}{r} + \lambl^2\right]\,\sigma _1 - \frac{2 \fS r}{\lambl}\,\sigma _1'
  \,, \label{eq:S_pol_GR_sigma1}
  \\
  \bar S_{\ZM}|_{\chi_0} &=
\frac{r}{\fS \lambl (\lambl + 1)} \left\{\frac{1}{\Lambl^{2}} \left[(3 \lambl - 1) \frac{9 M^{3}}{r^{3}} + \lambl (2 \lambl - 21) \frac{2 M^{2}}{r^{2}} + \lambl (\lambl^2 - 8 \lambl + 9) \frac{M}{r} - \lambl^2 (\lambl - 1)\right] + \omega^{2} r^{2}\right\}\,\chi _0 \nonumber\\*
  &\quad + \frac{\fS r^{2}}{\Lambl (\lambl + 1)}\,\chi _0'
  \,, \label{eq:S_pol_GR_chi0}
  \\
  \bar S_{\ZM}|_{\chi_1} &=
\frac{\ii \omega r^{2}}{\Lambl \fS \lambl (\lambl + 1)} \left[\frac{6 M^{2}}{r^{2}} - (\lambl + 3) \frac{3 M}{r} - \lambl (\lambl + 2)\right]\,\chi _1 - \frac{\ii \omega r^{3}}{\lambl (\lambl + 1)}\,\chi _1'
  \,, \label{eq:S_pol_GR_chi1}
  \\
  \bar S_{\ZM}|_{\chi_2} &=
\frac{r}{\Lambl \fS \lambl} \left[\frac{9 M^{2}}{r^{2}} + (\lambl - 6) \frac{M}{r} - \lambl\right]\,\chi _2 - \frac{r^{2}}{\lambl}\,\chi _2'
  \,.
  \label{eq:S_pol_GR_chi2}
\end{align}
\end{subequations}
\end{widetext}

\section{Cubic operators}
\label{sec:cubic}
In this section, we consider the two cubic operators of Eq.~\eqref{eq:l6}, one at a time.

\subsection{The parity-even operator}
\label{sec:even}

We now consider the parity-even cubic operator, i.e., the term multiplied by
$\lame$ in Eq.~\eqref{eq:l6}:
\begin{equation}\label{eq:l6_lame}
      \lame \, R_{\mu\nu}{}^{\rho\sigma} R_{\rho\sigma}{}^{\delta\gamma}R_{\delta\gamma}{}^{\mu\nu}
      \;.
\end{equation}
We set $\lamo = 0$ and $\lambda_{1,2,3} = 0$, and work at linear order in
$\epse$.
The perturbations of the two parities remain decoupled, and the background
is corrected according to
Eqs.~\eqref{eq:metric_Nf} and~\eqref{eq:event_horizon}.
The horizon is at $\rh$, the tortoise coordinate~\eqref{eq:def_tortoise} is
built from the corrected $N f$, and the potentials and the sources enter the master equations multiplied by $\ft$, resummed as in Eq.~\eqref{eq:resum_schematic}.

The derivation follows that of Sec.~\ref{sec:gr}, supplemented by the order
reduction described in Sec.~\ref{sec:strategy}.
We first expand the action to second order in the perturbations and
integrate over the sphere.
We then perform the order reduction of the $\mathcal{O}(\epse)$ terms.
Next, we solve for the dependent functions in terms of $h_1$ and $H_2$, in
the axial and polar sectors respectively, at linear order in $\epse$.
Finally, we write the equation for the dynamical function of each parity
in terms of the master functions of Eqs.~\eqref{eq:def_Psi_RW}
and~\eqref{eq:def_Psi_ZM}.
Perturbations of both parities propagate with the same position-dependent
speed~\cite{deRham:2020ejn,Silva:2024ffz},
\begin{equation}
    \css = 1 - 288 \, \epse \, \fS \, \frac{M^5}{r^5},
    \label{eq:sound_speed}
\end{equation}
which enters the master equations through $\omega^2/\css$, and which is
equal to one at the horizon and at spatial infinity.

For this operator and for the quartic operator $\Cinv^{2}$, which also correct the background, the functions $A$, $u$ and $B$ of Eqs.~\eqref{eq:def_Psi_RW}, \eqref{eq:solu_gr} and~\eqref{eq:def_Psi_ZM} acquire corrections $\dbg{A}{\varepsilon}$, $\dbg{u}{\varepsilon}$ and $\dbg{B}{\varepsilon}$ of order $\varepsilon$, given below and in Sec.~\ref{sec:quartic_eps1}. For the three operators that do not correct the background, $A = B = 1$ and $\dbg{u}{\varepsilon} = 0$.

\subsubsection{Axial sector}
\label{sec:even_axial}

In the axial sector, only one function, $h_0$, has to be eliminated, as in
general relativity.
The function $A$ of Eq.~\eqref{eq:def_Psi_RW} becomes
$A = 1 + \epse\,\dbg{A}{\epse}$, where
\begin{equation}
  \dbg{A}{\epse} = -\frac{144 M^5}{r^5} \left(1 - \frac{7 M}{12 r}\right) \, 
  \label{eq:delta_A_ax}
\end{equation}
is determined by requiring that the master equation contain no term
proportional to the first derivative of $\PsiRW$.
Notice that Eq.~\eqref{eq:def_Psi_RW} is written with the corrected metric
function $f$, whereas Eq.~\eqref{eq:def_Psi_ZM} is written with $\fS$.
These different choices do not affect the final master equations.
The master equation for $\PsiRW$ is
\begin{align}
  \left[\frac{\dd^2}{\dd x^2}
  + \frac{\omega^2}{\css} - \ft\,V_{\RW}\right]\PsiRW
  = \ft
  S_{\RW} \,,
  \label{eq:master_even_axial_RW}
\end{align}
with the effective potential
\begin{equation}
  V_{\RW} = \bar V_{\RW} + \epse\,\dVl{\RW}{\epse},
  \label{eq:potential_even_axial_RW}
\end{equation}
and source
\begin{equation}
  S_{\RW} = \bar S_{\RW} + \epse \, \delta S^{\epse}_{\RW} \,.
  \label{eq:source_even_axial_RW}
\end{equation}
In Eq.~\eqref{eq:potential_even_axial_RW}, $\bar V_{\RW}$ is the Regge--Wheeler
potential~\eqref{eq:pot_rw} and
\begin{equation}
  \dVl{\RW}{\epse} = \frac{1}{r^2}\sum_{i=1}^{7}
     v^{\mn}_{i\ell}\,\left(\frac{M}{r}\right)^{i} \,,
  \label{eq:dV_even_axial}
\end{equation}
where the coefficients $v^{\mn}_{i\ell}$, which do not depend on $r$, are
given in Appendix~\ref{app:coeffs}.
They were derived in Refs.~\cite{Silva:2024ffz,Silva:2026td}; see
Sec.~\ref{sec:final}.
In Eq.~\eqref{eq:source_even_axial_RW}, the source $\bar S_{\RW}$ is that of
Eq.~\eqref{eq:S_RW_GR}, and its correction $\delta S^{\epse}_{\RW}$, written in
terms of the same multipoles $\{s_1, s_2\}$, contains up to three radial
derivatives; it is defined in Appendix~\ref{app:unreduced_sources} and provided
in the ancillary files.
The equation for the CPM function $\Psiax$ is discussed in
Sec.~\ref{sec:shifts}.

\subsubsection{Polar sector}
\label{sec:even_polar}

The polar sector is treated in the same way, with one additional step.
At $\mathcal{O}(\epse)$ the function $u$ of Eq.~\eqref{eq:def_H012} acquires
the correction $\dbg{u}{\epse}$ to Eq.~\eqref{eq:solu_gr}, while a correction to
$v$ is redundant at this order and we set it to zero.
The condition on the term proportional to $K'$ fixes $u$ in general
relativity, as discussed in Sec.~\ref{sec:gr_polar}.
To determine $\dbg{u}{\epse}$ we require, in addition, that the relation between
$K$ and the master function remain independent of $\omega$, as is the case
in general relativity.
This gives
\begin{align}
  \dbg{u}{\epse}
    &= \frac{4}{\fS^2} \left[ \frac{588M^8}{r^8} - (98 \lambl + 711)\frac{M^7}{r^7}
    \right.
    \nn
    &\qquad \left.
    + 54 ( \lambl+4) \frac{M^6}{r^6} \right]
    .
  \label{eq:delta_u}
\end{align}
The function $B$ of Eq.~\eqref{eq:def_Psi_ZM} becomes
$B = 1 + \epse\,\dbg{B}{\epse}$, where
\begin{align}
  \dbg{B}{\epse}
  &= \frac{4}{\Lambl\fS}
  \left[
      \frac{732M^8}{r^8} + (310 \lambl - 783) \frac{M^7}{r^7}
  \right.
  \nn
  &\qquad\left.
      - (165 \lambl - 108) \frac{2M^6}{r^6} + \lambl \frac{90M^5}{r^5}
  \right] 
  \label{eq:delta_B}
\end{align}
is determined, as $\dbg{A}{\epse}$ was, by requiring that the equation for
the master function contain no term proportional to its first derivative.\footnote{
The poles at $r = 2M$ in Eqs.~\eqref{eq:delta_u} and~\eqref{eq:delta_B}, and in Eqs.~\eqref{eq:q_du_eps1} and~\eqref{eq:q_dB_eps1} for the operator~$\Cinv^{2}$, are
an artifact of the expansion in the coupling: up to linear order in the coupling, the
relations~\eqref{eq:def_H012} and~\eqref{eq:def_Psi_ZM} between the metric
perturbations and $\PsiZM$ are singular only at the horizon $\rh$, as in
general relativity.}
The master equation for $\PsiZM$ is then
\begin{align}
  \left[\frac{\dd^2}{\dd x^2}
    + \frac{\omega^2}{\css} - \ft\,V_{\ZM}
  \right]\PsiZM
  = \ft
    S_{\ZM} \,,
  \label{eq:master_even_polar_ZM}
\end{align}
with the effective potential
\begin{equation}
  V_{\ZM} = \bar V_{\ZM} + \epse \, \dVl{\ZM}{\epse} \,,
  \label{eq:potential_even_polar_ZM}
\end{equation}
and source
\begin{equation}
  S_{\ZM} = \bar S_{\ZM} + \epse \, \delta S^{\epse}_{\ZM} \,.
  \label{eq:source_even_polar_ZM}
\end{equation}
In Eq.~\eqref{eq:potential_even_polar_ZM}, $\bar V_{\ZM}$ is the Zerilli
potential~\eqref{eq:pot_zerilli} and
\begin{equation}
    \dVl{\ZM}{\epse} = \frac{1}{(r \Lambl)^2} \, \sum_{i=1}^{10} v^{\ps}_{i \ell}(r) \, \left(\frac{M}{r}\right)^i ,
    \label{eq:dV_even_polar}
\end{equation}
where the coefficients $v^{\ps}_{i\ell}$ are given in
Appendix~\ref{app:coeffs}.
Those with $i \geqslant 5$ depend on $r$, through $M/r$ and $\Lambl$.
They agree with those of Ref.~\cite{Silva:2026td} and with those of
Ref.~\cite{Silva:2024ffz} up to a typo discussed in Sec.~\ref{sec:final}.
In Eq.~\eqref{eq:source_even_polar_ZM}, the source $\bar S_{\ZM}$ is that of
Eqs.~\eqref{eq:S_pol_GR_sigma1}--\eqref{eq:S_pol_GR_chi2} with $\sigma_1$
eliminated by Eq.~\eqref{eq:cons_R} on the Schwarzschild background.
Its correction $\delta S^{\epse}_{\ZM}$ contains up to four
radial derivatives of the multipoles $\{\zeta, \chi_0, \chi_1, \chi_2\}$;
it is defined in Appendix~\ref{app:unreduced_sources} and provided in the
ancillary files.

\begin{figure}[t]
    \includegraphics{"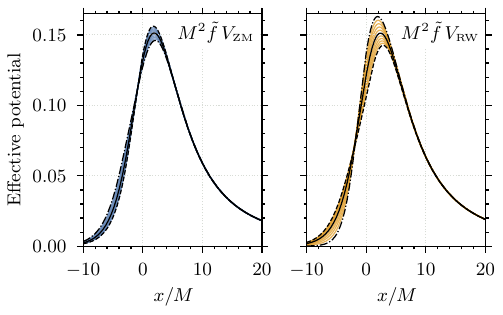"}
    \caption{The effective potentials for the parity-even cubic
    operator~\eqref{eq:l6_lame} as functions of the tortoise
    coordinate $x$ of Eqs.~\eqref{eq:tortoise_schema} and~\eqref{eq:delta_x_cubic}.
    The left panel shows the modified
    Zerilli potential $M^2 \tilde{f} \, V_{\ZM}$, while the right panel shows the
    modified Regge--Wheeler potential $M^2 \tilde{f} \, V_{\RW}$
    for $\ell = 2$;
    their expressions are given in Eqs.~\eqref{eq:potential_even_polar_ZM}
    and~\eqref{eq:potential_even_axial_RW}, respectively. In both panels, the black solid
    curve corresponds to $\epse = 0$, the dashed curve to $\epse =
    - 0.05$, and the dot-dashed curve to $\epse = 0.05$. The colored curves
    correspond to $|\epse| < 0.05$ in increments of 0.01.}
    \label{fig:veff_cubic_even}
\end{figure}

Figure~\ref{fig:veff_cubic_even} shows the Zerilli
[Eq.~\eqref{eq:potential_even_polar_ZM}, left panel] and Regge--Wheeler
[Eq.~\eqref{eq:potential_even_axial_RW}, right panel] potentials as functions
of the tortoise coordinate $x$ of Eqs.~\eqref{eq:tortoise_schema} and~\eqref{eq:delta_x_cubic}
for $\ell = 2$. In each panel, the solid black curve corresponds to the limit
of general relativity, $\epse = 0$, the dashed curve to $\epse = - 0.05$, and
the dot-dashed curve to $\epse = 0.05$. The colored curves in between
correspond to $|\epse| < 0.05$ in increments of $0.01$. The corrections to
$\bar{V}_{\ZM/\RW}$ are smooth and restricted to the near-horizon region.

\subsection{The parity-odd operator}
\label{sec:odd}
\label{sec:odd_system_RWZM}

We now consider the parity-odd cubic operator, i.e., the term multiplied by
$\lamo$ in Eq.~\eqref{eq:l6}:
\begin{equation} \label{eq:l6_lamo}
 \lamo \, R_{\mu\nu}{}^{\rho\sigma} R_{\rho\sigma}{}^{\delta\gamma} \tilde{R}_{\delta\gamma}{}^{\mu\nu} \,.
\end{equation}
We set $\lame = 0$ and $\lambda_{1,2,3} = 0$, and work at linear order in
$\epso$.
Two salient properties distinguish this case from the previous one.
First, as discussed in Sec.~\ref{sec:bh_solution}, the background is the
Schwarzschild solution, with $f = \fS$, $N = 1$, and $\rh = 2M$.
No resummation is needed, and the tortoise coordinate is that of general
relativity.
Second, the operator couples the perturbations of the two
parities~\cite{Cano:2021myl}.
Because the operator is odd under parity, its expansion to second order
around a spherically symmetric background contains only products of one
polar and one axial perturbation.
The perturbation equations therefore form a coupled system.
The equation for the master function of each parity contains the master
function of the other, and its source receives a contribution from the
multipoles of the energy-momentum tensor of the \emph{opposite} parity.

The derivation proceeds as in Sec.~\ref{sec:even}.
Since the operator contributes only terms that couple the two parities,
the terms of the equations that do not couple them are those of general
relativity.
As a consequence, the functions $u$, $A$ and $B$ are not corrected, i.e.,
$\dbg{u}{\epso} = 0$ in Eq.~\eqref{eq:solu_gr} and $A = B = 1$ in
Eqs.~\eqref{eq:def_Psi_RW} and~\eqref{eq:def_Psi_ZM}, and the propagation
speed is $\css = 1$.
In terms of $\PsiRW$ and $\PsiZM$, the equations read
\begin{subequations}
\label{eq:sys_odd_RWZM}
\begin{align}
   &\left[\frac{\dd^2}{\dd x^2} + \omega^2  - \fS \, \bar V_{\RW} \right] \PsiRW
   + \epso\frac{\ii\omega}{2}
   \left[\,
    \Umix{ax}{\epso}
    + \Wmix{ax}{\epso} \, \frac{\dd}{\dd x}
   \right] \PsiZM
   \nonumber \\ 
   &\quad
   =
   \fS \, S_{\RW}
   \,,
   \label{eq:sys_odd_RWZM_ax}
   \\[2ex]
   &\left[\frac{\dd^2}{\dd x^2} + \omega^2  - \fS \, \bar V_{\ZM} \right] \PsiZM
   - \epso\frac{2\ii}{\omega}
   \left[\,
   \Umix{pol}{\epso}\,
   + \Wmix{pol}{\epso} \, \frac{\dd}{\dd x}
   \right] \PsiRW
   \nonumber \\
   &\quad
   =
   \fS \, S_{\ZM}
   \,,
   \label{eq:sys_odd_RWZM_pol}
\end{align}
\end{subequations}
with sources
\begin{equation} \label{eq:sys_odd_RWZM_src}
    S_{\ZMRW} = \bar{S}_{\ZMRW} + \epso \, \delta S^{\epso}_{\ZMRW}.
\end{equation}
In Eqs.~\eqref{eq:sys_odd_RWZM}, $\bar{V}_{\RW}$ and $\bar{V}_{\ZM}$ are the
Regge--Wheeler~\eqref{eq:pot_rw} and Zerilli~\eqref{eq:pot_zerilli} potentials,
respectively.
The four functions that couple $\PsiZMRW$ are
\begingroup
\allowdisplaybreaks
\begin{subequations} \label{eq:odd_UWax}
\begin{align}
  \Umix{ax}{\epso} &=
    288 \fS \frac{M^{5}}{r^{5}}
    \left\{
        \frac{1}{\Lambl^{2} r^{2}} \left[ \frac{684 M^{4}}{r^{4}} + (239 \lambl - 102) \frac{3 M^{3}}{r^{3}}
        \right. \right.
        \nn
        & \left. \left.
            + \lambl (76 \lambl - 119) \frac{3 M^{2}}{r^{2}}  + \lambl (23 \lambl^2 - 111 \lambl + 18) \frac{M}{r}
        \right. \right.
        \nn &\left. \left.
        - 5 \lambl^2 (2 \lambl - 1) \right] + \omega^{2} \vphantom{\frac{1}{1}}
    \right\}
  \,, \label{eq:odd_Uax}
  \\[.2em]
  \Wmix{ax}{\epso} &=
-288 \fS \frac{M^{5}}{\Lambl r^{6}} \left[\frac{30 M^{2}}{r^{2}}  + (4 \lambl - 9) \frac{2 M}{r} - 5 \lambl\right],
  \label{eq:odd_Wax}
\end{align}
\end{subequations}
and
\begin{subequations} \label{eq:odd_UWpol}
\begin{align}
  \Umix{pol}{\epso} &=
288 \fS \frac{M^{5}}{r^{5}} \left\{
    \frac{1}{\Lambl^{2} r^{2}} \left[\frac{108 M^{4}}{r^{4}} \right.\right.
    \nonumber\\*
    &\qquad \left. \left. - (4 \lambl + 1) \frac{72 M^{3}}{r^{3}} - (106 \lambl^2 - 261 \lambl - 9) \frac{M^{2}}{r^{2}} 
    \right.\right. \nonumber\\*
    &\qquad \left.\left. + \lambl (12 \lambl^2 + 112 \lambl - 57) \frac{M}{r} - \frac{5}{2} \lambl^2 (2 \lambl + 11)\right] \right.
    \nonumber\\*
    &\qquad \left. - \omega^{2} \vphantom{\frac{1}{1}}\right\}
    \,, \label{eq:odd_Upol}
  \\[.2em]
  \Wmix{pol}{\epso} &=
-288 \fS \frac{M^{5}}{\Lambl^{2} r^{6}} \left[\frac{54 M^{3}}{r^{3}} + (35 \lambl - 3) \frac{3 M^{2}}{r^{2}} \right.
\nonumber\\
  &\qquad \left. + \lambl (34 \lambl - 33) \frac{M}{r} - \frac{25}{2} \lambl^2\right]
  \,. \label{eq:odd_Wpol}
\end{align}
\end{subequations}
\endgroup

\begin{figure}[t]
    \includegraphics[width=\columnwidth]{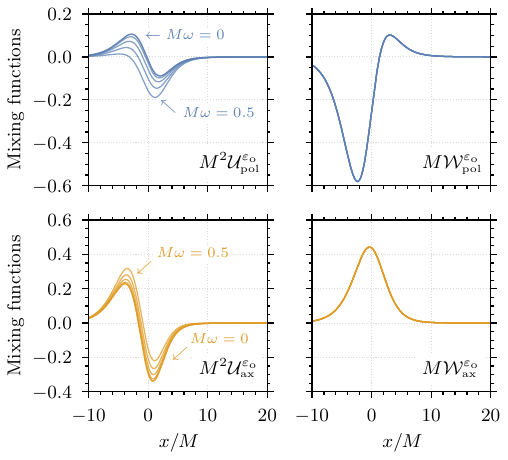}
    \caption{The mixing functions responsible for coupling polar and
    axial perturbations of a Schwarzschild black hole when considering
    the parity-odd cubic operator~\eqref{eq:l6_lamo} as functions of the
    tortoise coordinate $x$. We consider $\ell = 2$, and plot in the top
    row Eqs.~\eqref{eq:odd_Upol} and~\eqref{eq:odd_Wpol} and
    in the bottom row Eqs.~\eqref{eq:odd_Uax} and~\eqref{eq:odd_Wax}.
    The functions $\Umix{ax/pol}{\epso}$
    are plotted using values of $M\omega \in [0,\,0.5]$
    in increments of $0.1$.
    }
    \label{fig:coupling_cubic_odd}
\end{figure}

In Fig.~\ref{fig:coupling_cubic_odd}, we plot Eqs.~\eqref{eq:odd_UWax} and~\eqref{eq:odd_UWpol} as
functions of the tortoise coordinate $x$, for $\ell = 2$. The top row shows
Eqs.~\eqref{eq:odd_Upol} and~\eqref{eq:odd_Wpol} and the bottom row
Eqs.~\eqref{eq:odd_Uax} and~\eqref{eq:odd_Wax}. The functions
$\Umix{ax/pol}{\epso}$ are plotted using values of $M\omega \in [0,\,0.5]$ in
increments of $0.1$. The mixing between axial and polar perturbations
is only significant in the near-horizon region of the black hole.

The functions $\Wmix{ax}{\epso}$ and $\Wmix{pol}{\epso}$ do not depend
on $\omega$, while $\Umix{ax}{\epso}$ and $\Umix{pol}{\epso}$ contain a
term independent of $\omega$ and a term proportional to $\omega^2$.
The remaining dependence on the frequency is displayed in
Eqs.~\eqref{eq:sys_odd_RWZM}.
The factor $\ii\omega/2$ in the axial equation corresponds to a time
derivative, while the factor $2\ii/\omega$ makes the polar equation nonlocal
in time.
Both factors disappear when the equations are written in terms of the CPM
function $\Psiax$ of Eq.~\eqref{eq:RW_to_CPM}, which in vacuum satisfies
$\PsiRW = - \ii \omega \, \Psiax/2$.
The terms that couple the two parities then become
$-\epso\,(\Umix{ax}{\epso}\,\PsiZM + \Wmix{ax}{\epso}\,\dd\PsiZM/\dd x)$
in the axial equation and
$-\epso\,(\Umix{pol}{\epso}\,\Psiax + \Wmix{pol}{\epso}\,\dd\Psiax/\dd x)$
in the polar equation, and the homogeneous system is local in time.
We discuss how this change of master function affects the sources in
Sec.~\ref{sec:shifts_axial} and in Appendix~\ref{app:transformations}.

The source $S_{\ZMRW}$ consists of a general-relativistic part given in
Eqs.~\eqref{eq:S_RW_GR} and~\eqref{eq:S_pol_GR_sum} plus corrections. The
corrections $\delta S^{\epso}_{\ZMRW}$ to the sources are built from the
multipoles of the opposite parity, i.e., $\delta S^{\epso}_{\RW}$ from the
polar multipoles and $\delta S^{\epso}_{\ZM}$ from the axial ones.
In terms of $\{\zeta, \chi_0, \chi_1, \chi_2\}$ and of $\{s_0, s_1\}$,
respectively, the corrections contain up to three and two radial derivatives;
they are provided in the ancillary files.
Moreover, $\delta S^{\epso}_{\ZM}$ contains a factor $1/\omega$, as does
the term that couples the two parities in its equation.

\section{Quartic operators}
\label{sec:quartic}

We now turn to the three quartic operators of Eq.~\eqref{eq:L8}.
We consider them one at a time, with the couplings of the other operators set
to zero.
The derivation proceeds as in Sec.~\ref{sec:cubic}, and we
only report the results.

\subsection{The operator \texorpdfstring{$\Cinv^{2}$}{C\texttwosuperior}}
\label{sec:quartic_eps1}

We consider the term multiplied by $\lamone$ in Eq.~\eqref{eq:L8}:
\begin{equation} \label{eq:L8_c4}
  \lamone  (R_{\mu\nu\rho\sigma} R^{\mu\nu\rho\sigma})^{2} \,.
\end{equation}
For this operator, the equations have the same structure as for the
parity-even cubic operator.
The background is corrected according to
Eqs.~\eqref{eq:q_background} and~\eqref{eq:q_event_horizon}, the
perturbations of the two parities decouple, and the functions $A$, $u$ and
$B$ of Eqs.~\eqref{eq:def_Psi_RW}, \eqref{eq:solu_gr}
and~\eqref{eq:def_Psi_ZM} are determined by the same requirements as in
Sec.~\ref{sec:even}.
We find
\begin{align}
  \dbg{A}{\epsone} &=
\frac{8064 M^{8}}{r^{8}} \left( 1 - \frac{131 M}{63 r} \right)
  \,,
  \label{eq:q_dA_eps1}
  \\
  \dbg{u}{\epsone} &=
\frac{128}{\fS^{2}} \Bigl[\frac{603 M^{11}}{r^{11}} - (67 \lambl + 690) \frac{M^{10}}{r^{10}} \nonumber\\
 &\qquad - (2 \lambl^2 - 4 \lambl - 33) \frac{6 M^{9}}{r^{9}} \nonumber\\
 &\qquad + \lambl (\lambl + 1) \frac{6 M^{8}}{r^{8}}\Bigr]
  \,,
  \label{eq:q_du_eps1}
  \\
  \dbg{B}{\epsone} &=
\frac{128}{\Lambl \fS} \Bigl[\frac{549 M^{11}}{r^{11}} + (47 \lambl - 663) \frac{M^{10}}{r^{10}} \nonumber\\
 &\qquad - (8 \lambl^2 + 39 \lambl - 66) \frac{3 M^{9}}{r^{9}} \nonumber\\
 &\qquad + \lambl (\lambl + 4) \frac{12 M^{8}}{r^{8}}\Bigr]
  \,.
  \label{eq:q_dB_eps1}
\end{align}

\begin{figure}[t]
    \includegraphics[]{"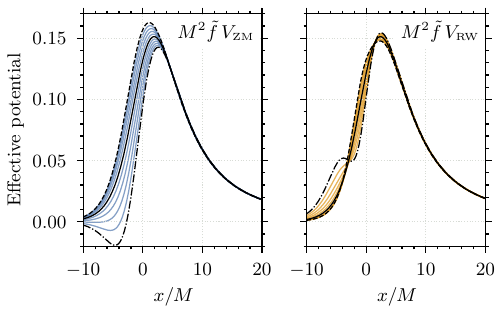"}
    \caption{The effective potentials for the
    operator $\Cinv^{2}$~\eqref{eq:L8_c4} as functions of the tortoise
    coordinate $x$ of Eqs.~\eqref{eq:tortoise_schema} and~\eqref{eq:delta_x_quartic}.
    The left panel shows the modified
    Zerilli potential $M^2 \tilde{f} \, V_{\ZM}$, and the right panel shows the
    modified Regge--Wheeler potential $M^2 \tilde{f} \, V_{\RW}$
    for $\ell = 2$;
    their expressions are given in Eqs.~\eqref{eq:q_V_split}, \eqref{eq:app_dV_eps1_pol},
    and~\eqref{eq:q_dV_eps1_ax}, respectively. In both panels, the black solid
    curve corresponds to $\epsone = 0$, the dashed curve to $\epsone =
    - 0.05$, and the dot-dashed curve to $\epsone = 0.05$. The colored curves
    correspond to $|\epsone| < 0.05$ in increments of 0.01. For sufficiently
    large values of $\epsone$, the potential develops local extrema in addition
    to modifying the value and position of the global maximum.}
    \label{fig:veff_quartic_lamone}
\end{figure}

The master equations are
\begin{subequations}
\label{eq:q_master_eps1}
\begin{align}
  &\left[\frac{\dd^2}{\dd x^2}
  + \frac{\omega^2}{\css} - \ft\,V_{\RW} \right] \PsiRW
  = \ft
    S_{\RW},
  \label{eq:q_master_eps1_ax}
  \\[2ex]
  &\left[\frac{\dd^2}{\dd x^2}
  + \frac{\omega^2}{\css} - \ft\,V_{\ZM}\right]\PsiZM
  = \ft
    S_{\ZM},
  \label{eq:q_master_eps1_pol}
\end{align}
\end{subequations}
with respective effective potentials and sources,
\begin{align}
    V_{\mlab{RW/ZM}} &= \bar V_{\mlab{RW/ZM}} + \epsone\,\dVl{\mlab{RW/ZM}}{\epsone} ,
    \label{eq:q_V_split}
    \\
    S_{\mlab{RW/ZM}} &= \bar S_{\mlab{RW/ZM}} + \epsone\, \delta S_{\mlab{RW/ZM}}^{\epsone} .
    \label{eq:q_src_split}
\end{align}
Perturbations of both parities propagate with the same speed,
\begin{equation}
  \css =
1 + \frac{16128 \epsone \fS M^8}{r^8}
  \,.
  \label{eq:q_cs2}
\end{equation}
The correction to the axial potential is
\begin{align}
  \dVl{\RW}{\epsone} &=
\frac{1}{2 r^{2}} \Bigl[\frac{7937280 M^{10}}{r^{10}} + (1246 \lambl - 52775) \frac{128 M^{9}}{r^{9}} \nonumber\\
 &\qquad - (1162 \lambl - 22181) \frac{64 M^{8}}{r^{8}} - (2 \lambl - 1) \frac{160 M^{7}}{r^{7}} \nonumber\\
 &\qquad - (2 \lambl - 1) \frac{80 M^{6}}{r^{6}} - (2 \lambl - 1) \frac{40 M^{5}}{r^{5}} \nonumber\\
 &\qquad - (2 \lambl - 1) \frac{20 M^{4}}{r^{4}} - (2 \lambl - 1) \frac{10 M^{3}}{r^{3}} \nonumber\\
 &\qquad - (2 \lambl - 1) \frac{5 M^{2}}{r^{2}} - (\lambl + 1) \frac{5 M}{r}\Bigr]
  \,,
  \label{eq:q_dV_eps1_ax}
\end{align}
and the correction $\dVl{\ZM}{\epsone}$ to the polar potential is given
in Eq.~\eqref{eq:app_dV_eps1_pol}.
The corrections $\delta S^{\epsone}_{\RW}$ and
$\delta S^{\epsone}_{\ZM}$ to the sources are built from the multipoles
of their own parity, and contain up to four radial derivatives of them; see
Appendix~\ref{app:unreduced_sources}.

In Fig.~\ref{fig:veff_quartic_lamone}, we show the effective potentials~\eqref{eq:q_V_split}
including the correction to the Zerilli
[Eq.~\eqref{eq:app_dV_eps1_pol}, left panel] and Regge--Wheeler
[Eq.~\eqref{eq:q_dV_eps1_ax}, right panel] potentials as functions of
the tortoise coordinate $x$ of Eqs.~\eqref{eq:tortoise_schema} and~\eqref{eq:delta_x_quartic} for
$\ell = 2$.
In each panel, the black solid curve corresponds to the limit of general
relativity, $\epsone = 0$, the dashed curve to $\epsone = - 0.05$, and the
dot-dashed curve to $\epsone = 0.05$. The colored curves in between correspond to
$|\epsone| < 0.05$ in increments of $0.01$. As with the corrections to
$\bar{V}_{\ZM/\RW}$ by the cubic operator~\eqref{eq:l6_lame}, the corrections
originating from the quartic operator~\eqref{eq:L8_c4} are also restricted to the
near-horizon region. However, Fig.~\ref{fig:veff_quartic_lamone} shows that for
sufficiently large values of $\epsone$, the potential can develop local extrema
in addition to the potential peak already existent for $\epsone = 0$.

\subsection{The operator \texorpdfstring{$\Ctinv^{2}$}{\~{C}\texttwosuperior}}
\label{sec:quartic_eps2}

We consider the term multiplied by $\lamtwo$ in Eq.~\eqref{eq:L8}:
\begin{equation} \label{eq:L8_cct}
  \lamtwo \, (R_{\mu\nu\rho\sigma} \tilde{R}^{\mu\nu\rho\sigma})^{2} \,.
\end{equation}
The invariant $\Ctinv$ vanishes on the background, and at first order in the
perturbations it contains only the axial ones, because it is odd under
parity.
The operator $\Ctinv^{2}$ is therefore quadratic in the axial perturbations.
It corrects neither the background nor the polar equation, which preserves
Eq.~\eqref{eq:zm_gr}.
In the axial sector, we find $A = 1$ and $\css = 1$, and the master equation
\begin{align}
  \left[\frac{\dd^2}{\dd x^2}
  + \omega^2 - \fS \,
  V_{\RW}
  \right]\PsiRW
  = \fS S_{\RW}
  \, , 
  \label{eq:q_master_eps2}
\end{align}
where, similarly to the other cases, 
\begin{align}
V_{\RW} &= \bar V_{\RW} + \epstwo \, \dVl{\RW}{\epstwo} \, ,
\\
S_{\RW} &= \bar S_{\RW} + \epstwo \, \delta S^{\epstwo}_{\RW} \, ,
\end{align}
with
\begin{align}
  \dVl{\RW}{\epstwo} &=
-\frac{2304 \lel M^8 \lambl}{r^{10}}
  \,,
  \label{eq:q_dV_eps2_ax}
  \\
  \delta S^{\epstwo}_{\RW} &=
\frac{2304 \lel M^8}{r^9}
  \, \fS \, s_1 \,.
  \label{eq:q_dS_eps2}
\end{align}
Notice that
$\delta S^{\epstwo}_{\RW} = - \dVl{\RW}{\epstwo} \, r \fS s_1/\lambl$,
where the factor multiplying $\dVl{\RW}{\epstwo}$ is the second term of
Eq.~\eqref{eq:RW_to_CPM}.
Together with Eq.~\eqref{eq:RW_to_CPM}, this implies that the CPM function
$\Psiax$ obeys the homogeneous part of Eq.~\eqref{eq:q_master_eps2} with the
source~\eqref{eq:CPM_source_GR} of general relativity.

\begin{figure}[t]
    \includegraphics[]{"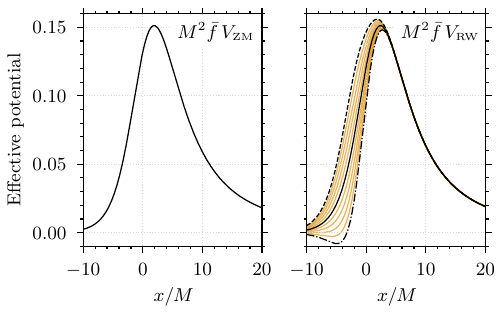"}
    \caption{The effective potentials for the
    operator $\Ctinv^{2}$~\eqref{eq:L8_cct} as functions of the tortoise coordinate $x$.
    Because this operator does not affect the background geometry, $x$ is the same
    as in Schwarzschild.
    The left panel shows the unmodified
    Zerilli potential $M^2 \bar{f} \, \bar{V}_{\ZM}$, while the right panel shows the
    modified Regge--Wheeler potential $M^2 \bar{f} \, V_{\RW}$
    for $\ell = 2$;
    their expressions are given in Eqs.~\eqref{eq:pot_zerilli}
    and~\eqref{eq:q_dV_eps2_ax}, respectively. In both panels, the black solid
    curve corresponds to $\epstwo = 0$, the dashed curve to $\epstwo =
    - 0.05$, and the dot-dashed curve to $\epstwo = 0.05$. The colored curves
    correspond to $|\epstwo| < 0.05$ in increments of 0.01. For sufficiently
    large values of $\epstwo$, the Regge--Wheeler potential develops local minima.}
    \label{fig:veff_quartic_lamtwo}
\end{figure}

Figure~\ref{fig:veff_quartic_lamtwo} shows the unmodified Zerilli
[Eq.~\eqref{eq:pot_zerilli}, left panel] and modified Regge--Wheeler
[Eq.~\eqref{eq:q_dV_eps2_ax}, right panel] potentials as functions of the
tortoise coordinate $x$ for $\ell = 2$. Because the operator~\eqref{eq:L8_cct}
does not affect the background geometry, $x$ has the same form as in Schwarzschild.
In each panel, as in Figs.~\ref{fig:veff_cubic_even}
and~\ref{fig:veff_quartic_lamone}, the black solid curve corresponds to the
limit of general relativity, $\epstwo = 0$, the dashed curve to $\epstwo = -
0.05$, and the dot-dashed curve to $\epstwo = 0.05$. The colored curves in
between correspond to $|\epstwo| < 0.05$ in increments of $0.01$.
Similarly to the corrections of the  operator $\Cinv^{2}$~\eqref{eq:L8_c4} to
the Zerilli potential, the corrections originating from~\eqref{eq:L8_cct} on
the Regge--Wheeler potential lead the potential to develop a minimum in the
near-horizon region between the event horizon and the peak of the potential
when $\epstwo$ is sufficiently large.

\subsection{The operator \texorpdfstring{$\Cinv\Ctinv$}{C\~{C}}}
\label{sec:quartic_eps3}

Finally, we consider the term multiplied by $\lamthree$ in Eq.~\eqref{eq:L8}:
\begin{equation} \label{eq:L8_c3ct}
  \lamthree \, R_{\mu\nu\rho\sigma} R^{\mu\nu\rho\sigma}
  R_{\alpha\beta\gamma\delta} \tilde{R}^{\alpha\beta\gamma\delta} \,.
\end{equation}
This operator violates parity, and its effect on the perturbations is
analogous to that of the parity-odd cubic operator.
The background is the Schwarzschild solution, the functions $u$, $A$ and $B$
are not corrected, the propagation speed is $\css = 1$, and the perturbations
of the two parities are coupled.
The master equations are Eqs.~\eqref{eq:sys_odd_RWZM} with $\epso$ replaced
by $\epsthree$, with the corrections $\delta S^{\epsthree}_{\RW}$ and
$\delta S^{\epsthree}_{\ZM}$ to the sources, and with the functions

\begin{figure}[t]
    \includegraphics[width=\columnwidth]{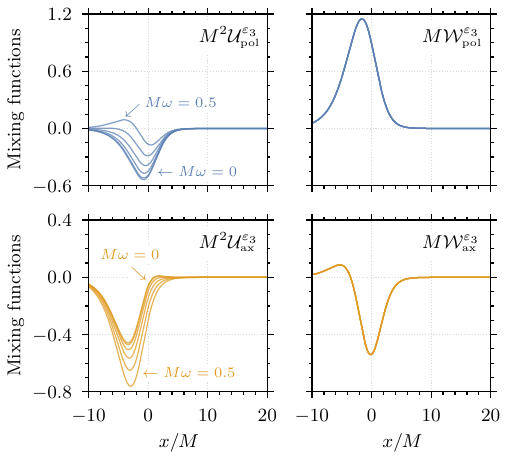}
    \caption{The mixing functions responsible for coupling polar and
    axial perturbations of a Schwarzschild black hole when considering
    the parity-odd quartic operator~\eqref{eq:L8_c3ct} as functions of the
    tortoise coordinate $x$. We consider $\ell = 2$, and plot in the top
    row Eqs.~\eqref{eq:q_eps3_Upol} and~\eqref{eq:q_eps3_Wpol} and in the bottom row Eqs.~\eqref{eq:q_eps3_Uax} and~\eqref{eq:q_eps3_Wax}.
    The functions $\Umix{ax/pol}{\epsthree}$
    are plotted using values of $M\omega \in [0,\,0.5]$
    in increments of $0.1$.}
    \label{fig:coupling_quartic_odd}
\end{figure}

\begin{widetext}
\begin{align}
  \Umix{ax}{\epsthree} &=
-1152 \fS \frac{M^{8}}{r^{8}} \left\{\frac{1}{\Lambl^{2} r^{2}} \left[\frac{1764 M^{4}}{r^{4}} + (746 \lambl - 273) \frac{3 M^{3}}{r^{3}} \right. \right.
  \nonumber\\*
  &\qquad\left.\left. + \lambl (107 \lambl - 238) \frac{6 M^{2}}{r^{2}} + \lambl (46 \lambl^2 - 399 \lambl + 189) \frac{M}{r} 
  + 2 \lambl^2 (\lambl^2 - 7 \lambl + 28)\right] + 7 \omega^{2}\right\}
  \,, \label{eq:q_eps3_Uax}
  \\
  \Wmix{ax}{\epsthree} &=
8064 \fS \frac{M^{8}}{\Lambl r^{9}} \left[\frac{57 M^{2}}{r^{2}} + (17 \lambl - 27) \frac{M}{r} - 8 \lambl\right]
  \,, \label{eq:q_eps3_Wax}
  \\
  \Umix{pol}{\epsthree} &=
384 \fS \frac{M^{8}}{\Lambl^{2} r^{8}} \left\{-\frac{1}{r^{2}} \left[\frac{1134 M^{4}}{r^{4}} + (1034 \lambl - 105) \frac{9 M^{3}}{r^{3}} + (300 \lambl^2 - 964 \lambl + 21) \frac{9 M^{2}}{r^{2}} \right. \right.
  \nonumber\\*
  &\qquad \left.\left. - \lambl (98 \lambl^2 + 981 \lambl - 671) \frac{3 M}{r} + 2 \lambl^2 (3 \lambl^2 + 79 \lambl + 400)\right] + \omega^{2} \left(\frac{189 M^{2}}{r^{2}} + \lambl \frac{162 M}{r} + 35 \lambl^2\right)\right\}
  \,, \label{eq:q_eps3_Upol}
  \\
  \Wmix{pol}{\epsthree} &=
384 \fS \frac{M^{8}}{\Lambl^{2} r^{9}} \left[\frac{567 M^{3}}{r^{3}} - (28 \lambl + 9) \frac{21 M^{2}}{r^{2}} - \lambl (87 \lambl - 121) \frac{3 M}{r} + 8 \lambl^2 (2 \lambl + 21)\right]
  \,. \label{eq:q_eps3_Wpol}
\end{align}
\end{widetext}
As for the parity-odd cubic operator, $\Wmix{ax}{\epsthree}$ and $\Wmix{pol}{\epsthree}$
do not depend on $\omega$, while $\Umix{ax}{\epsthree}$ and
$\Umix{pol}{\epsthree}$ contain a term independent of $\omega$ and a term
proportional to $\omega^2$.
The factors $\ii\omega/2$ and $2\ii/\omega$ of Eqs.~\eqref{eq:sys_odd_RWZM}
disappear when the equations are written in terms of $\Psiax$.
In terms of $\{\zeta, \chi_0, \chi_1, \chi_2\}$ and of $\{s_0, s_1\}$,
respectively, $\delta S^{\epsthree}_{\RW}$ contains up to three radial
derivatives and $\delta S^{\epsthree}_{\ZM}$ up to two.
As for the parity-odd cubic operator, $\delta S^{\epsthree}_{\ZM}$ contains a factor
$1/\omega$.

In Fig.~\ref{fig:coupling_quartic_odd} we show the mixing functions $\Umix{ax/pol}{\epsthree}$ and $\Wmix{ax/pol}{\epsthree}$, plotted against
the tortoise coordinate $x$. The background here is Schwarzschild, so that $x$ is as in general relativity.
The functions are evaluated for $\ell = 2$ and at different $\omega$, when they are frequency dependent.

In vacuum, a further redefinition of the master functions that mixes the two
parities removes the functions $\Wmix{ax}{\epsthree}$ and
$\Wmix{pol}{\epsthree}$ and leaves a single function, independent of
$\omega$, that couples the two equations~\cite{Cardoso:2018ptl}.
We do not perform it here, because in the presence of matter it mixes the
sources of the two equations.

\section{Regularity of the sources at the horizon}
\label{sec:regularity}

In general relativity and in the EFT, we expect the solutions of the master
equations to be regular at the horizon and at infinity.
The horizon is only a coordinate singularity and should not introduce
singularities in the master functions, even in the presence of sources.
Provided that the potentials are regular, this requires that the right-hand
side of the master equations,
$\ft\,(\bar S_{X} + \varepsilon \, \delta S^{\varepsilon}_{X})$,
vanish at the horizon.
It is sufficient that the sources
$\bar S_{X} + \varepsilon \, \delta S^{\varepsilon}_{X}$ be regular
there.\footnote{A source that diverges as $1/\ft$, with the phase
$\exp(-\ii \omega x)$ of matter that crosses the horizon, gives a right-hand
side that approaches a constant times this phase as $x \to - \infty$, which
would make the master function grow linearly in $x$.}
For the operators that violate parity, the terms that couple the two
parities must vanish at the horizon as well.
The functions $\Umix{}{\varepsilon}$ and $\Wmix{}{\varepsilon}$ of Secs.~\ref{sec:odd}
and~\ref{sec:quartic_eps3} do, as $\fS$.

This regularity is not manifest in the expressions of the previous
sections.
Written in terms of the multipoles, the sources have coefficients with
denominators proportional to $\fS$; see, e.g.,
Eq.~\eqref{eq:app_dS_eps1_ax}.
Moreover, the multipoles of Eqs.~\eqref{eq:even_sector_dec}
and~\eqref{eq:odd_sector_dec} are components of $T_{\mu\nu}$ in the
coordinates $(t, r)$, which are singular at the horizon.
It is thus unclear how a given multipole, say $s_1$, behaves there.

In this section, we address these issues in two steps.
First, we define functions that are scalars and linear in $T_{\mu\nu}$,
namely contractions of $T_{\mu\nu}$ with vectors that are regular at the
horizon.
These functions do not depend on the choice of coordinates, and they are
regular at the horizon whenever $T_{\mu\nu}$ is smooth.
Then we rewrite the sources in terms of these scalars.
The sources are then regular if the coefficients of the scalars are.

Besides providing a nontrivial consistency check of our results, this
procedure will become useful in defining well-behaved redefinitions of the
master functions in Sec.~\ref{sec:shifts}.

\subsection{Frame vectors}
\label{sec:frame}

We first define the vector fields that we use to construct the scalars.
The radius $r$ can be defined invariantly through the Kretschmann scalar, which is itself monotonic and regular at the horizon.
We denote by $t^{\mu}$ the static Killing vector, normalized as
$t^{\mu} t_{\mu} \to -1$ at infinity, so that
$\partial_t = t^{\mu} \partial_{\mu}$.
We then define $n^{\mu}$ as the null vector field orthogonal to the two-sphere,
normalized such that $n^{\mu} \nabla_{\mu} r = 1$
and $n \cdot t > 0$.
Here and in the following, $a \cdot b = a^{\mu}\, b_{\mu}$.
It is also convenient to introduce $\xi^\mu = t^{\mu} / (t \cdot n)$.
On the backgrounds of Sec.~\ref{sec:bh_solution} one finds
\begin{equation}
  \kv\cdot\kv = -f \, ,
  \qquad
  n \cdot n = 0
  \, ,\qquad
  \kv\cdot n = 1 \, ,
  \label{eq:frame_norms}
\end{equation}
and the metric function $N$ can be written as $N = t \cdot n$.
The vectors $\kv^\mu$ and $\nv^\mu$ are regular at the future horizon, where
$\kv^\mu$ becomes null.
We write $\nabla_\nv = \nv^{\mu}\nabla_\mu$, and denote by $\nabla_\nv^{\,j}$
the derivative along $\nv$ applied $j$ times.

The other objects we need are the scalar, vector and tensor harmonics,
written as spacetime tensors.
We give their covariant definition in
Appendix~\ref{app:covariant_decomposition}, and here their components.
Suppressing the indices $\ell$ and $m$, we have
\begin{equation}
\begin{aligned}
  Y_\mu &= \delta_\mu^{A}\,Y_A \,, & X_\mu &= \delta_\mu^{A}\,X_A \,,
  \\
  Y_{\mu\nu} &= \delta_\mu^{A}\delta_\nu^{B}\,Y_{AB} \,, & X_{\mu\nu} &= \delta_\mu^{A}\delta_\nu^{B}\,X_{AB} \,,
  \\
  \Pi_{\mu\nu} &= r^2\,\delta_\mu^{A}\delta_\nu^{B}\,\Omega_{AB} \,, & \varepsilon_{\mu\nu} &= r^2\,\delta_\mu^{A}\delta_\nu^{B}\,\varepsilon_{AB}
  \,.
  \label{eq:Ys_covariant}
\end{aligned}
\end{equation}
Here, $Y$ is normalized as $\int\dd\Omega\,|Y|^2 = 1$, with
$\dd\Omega = \sin\theta\,\dd\theta\,\dd\varphi$.
The indices of the objects in Eq.~\eqref{eq:Ys_covariant} are raised with
the metric $g^{\mu\nu}$.

\subsection{Decomposition of the energy-momentum tensor into scalars}
\label{sec:reg_conditions}

The multipoles of Sec.~\ref{sec:decomposition} are not scalars.
To obtain scalars, we project $T_{\mu\nu}$ along the vectors $n^{\mu}$ and
$\xi^{\mu}$ and along the harmonics of Eq.~\eqref{eq:Ys_covariant}, and
integrate over the sphere.
This gives ten functions of $t$ and $r$, in one-to-one correspondence with
the multipoles, which we call \emph{frame scalars}.
The complete list is given in Appendix~\ref{app:covariant_decomposition}.
Here we illustrate the procedure with the axial sector.
We assume that $T_{\mu\nu}$ is a smooth tensor field at the horizon, i.e., that its components and their derivatives in horizon-penetrating coordinates have no singularities at $r = \rh$. Then the
following scalars are regular there:
\begin{subequations}
    \label{eq:axial_scalar_multipole}
    \begin{align}
      s\cdot\kv &= \frac{8 \pi  r^2}{\ell (\ell+1)}\,\int\dd\Omega\; T_{\mu\nu}\,\kv^\mu\,X^{*\nu}
      = \frac{s_0}{N} \,, \label{eq:axial_scalar_multipole_a}\\
      s\cdot\nv &=  \frac{8 \pi  r^2}{\ell (\ell+1)}\,\int\dd\Omega\; T_{\mu\nu}\,\nv^\mu\,X^{*\nu}
      = s_1 - \frac{s_0}{N f} \,, \\
      s_2 &= \frac{8 \pi  r^2}{\ell (\ell+1) \lambl}\,\int\dd\Omega\; T_{\mu\nu}\,X^{*\mu\nu} \,.
    \end{align}
\end{subequations}
The asterisk denotes complex conjugation.
These scalars are regular because they are integrals over the sphere of contractions of $T_{\mu\nu}$ with $\kv^\mu$ and $\nv^\mu$, which are regular at the horizon (Sec.~\ref{sec:frame}), and with the harmonics of Eq.~\eqref{eq:Ys_covariant}, which have only angular components.
The notation reflects that $s\cdot\kv = s_a \kv^a$ and
$s\cdot\nv = s_a \nv^a$, with $s_a$ the multipoles of
Eq.~\eqref{eq:odd_sector_dec}.
Since the integrals are regular, $s_0$ and $s_2$ are regular at the
horizon.
If $s_0$ does not vanish there, then $s_1$ must diverge as $s_0/(N f)$, in
such a way that the second combination stays finite.

The sources also contain derivatives of the multipoles that can be rewritten
as covariant derivatives of the frame scalars.
For a scalar function $F(t, r)$ with the time dependence
$\exp(-\ii \omega t)$, we have
\begin{equation}
  \partial_r F = \nabla_\nv F - \frac{\ii \omega}{f N} F \,,
  \label{eq:der_F_scalar}
\end{equation}
where the right-hand side is built from scalars.
Applying this relation to Eq.~\eqref{eq:axial_scalar_multipole_a} we obtain,
for instance,
\begin{equation}
  s_0' = N \, \nabla_\nv (s\cdot\kv) +  \left(\nabla_\nv N-\frac{\ii \omega}{f}\right) (s\cdot\kv)\,.
  \label{eq:s0_der_scalars}
\end{equation}
Higher derivatives are obtained by iterating these steps.

\subsection{Regularity of the sources}
\label{sec:reg_criterion}

With these relations, the sources of Secs.~\ref{sec:gr}--\ref{sec:quartic}
can be rewritten in terms of the frame scalars and of their derivatives
along $\nv$.
A source is regular at the horizon, for any energy-momentum tensor that is
smooth there, if the coefficients of this expansion are regular at the
horizon.
For the operators that correct the background, the frame scalars are those
of the corrected background, and we apply the criterion to the complete
source $\bar S_{X} + \varepsilon \, \delta S^{\varepsilon}_{X}$.
We find that the sources of all the master equations of
Secs.~\ref{sec:gr}--\ref{sec:quartic} are regular at the horizon.
For the polar equations of the two operators that violate parity, this also
uses that $\Umix{pol}{\varepsilon}$ and $\Wmix{pol}{\varepsilon}$ vanish at the
horizon, as the factor $\fS$ in Eqs.~\eqref{eq:odd_UWpol}, \eqref{eq:q_eps3_Upol}
and~\eqref{eq:q_eps3_Wpol} shows.

As a nontrivial example, we consider the polar equation~\eqref{eq:sys_odd_RWZM_pol} for the parity-odd cubic operator, which is sourced by the axial
multipoles.
Since this operator does not correct the background, $N = 1$ and
$f = \fS$, and the correction to the source reads
\begin{widetext}
\begin{align}
  \delta S^{\epso}_{\ZM} &=
\frac{96 M^{5}}{\Lambl^{2} r^{4}} \left\{-\frac{6 \ii}{\lambl r^{2} \omega} \left[\frac{216 M^{4}}{r^{4}} - (13 \lambl + 24) \frac{6 M^{3}}{r^{3}} - (19 \lambl^2 - 45 \lambl - 9) \frac{2 M^{2}}{r^{2}} + \lambl (12 \lambl^2 + 53 \lambl - 24) \frac{M}{r} \right. \right.
  \nonumber\\*
  &\qquad\left.\left. - 5 \lambl^2 (\lambl + 3) \vphantom{\frac{1}{1}}\right] + \frac{1}{r} \left[\frac{387 M^{2}}{r^{2}} + (26 \lambl - 27) \frac{6 M}{r} - \lambl (\lambl + 70)\right] + \frac{3 \ii \omega}{\lambl} \left(\frac{9 M^{2}}{r^{2}} + \lambl \frac{2 M}{r} - \lambl^2\right)\right\}\,(s\cdot\kv) \nonumber\\
  & + \frac{144 M^{5}}{\lambl r^{3}} \left\{-\frac{4 \ii \fS}{\Lambl^{2} r^{3} \omega} \left[\frac{108 M^{4}}{r^{4}} - (16 \lambl + 7) \frac{18 M^{3}}{r^{3}} - (53 \lambl^2 - 78 \lambl - 9) \frac{2 M^{2}}{r^{2}} \right.\right.
  \nonumber\\*
  &\qquad \left.\left. + \lambl (2 \lambl^2 + 13 \lambl - 4) \frac{6 M}{r} - 5 \lambl^2 (\lambl + 3)\right] + \frac{2 \fS}{\Lambl^{2} r^{2}} \left[\frac{108 M^{3}}{r^{3}} + (35 \lambl - 3) \frac{6 M^{2}}{r^{2}} + \lambl (34 \lambl - 33) \frac{2 M}{r} - 25 \lambl^2\right] \right.
  \nonumber\\
  &\qquad \left. - \frac{2 \ii \omega}{\Lambl r} \left[\frac{3 M^{2}}{r^{2}} + (5 \lambl - 3) \frac{M}{r} - 3 \lambl\right] + \omega^{2}\right\}\,(s\cdot\nv) + \frac{48 M^{5}}{\Lambl r^{3}} \left\{\frac{6 \ii \fS}{\Lambl \lambl r^{2} \omega} \left[\frac{108 M^{3}}{r^{3}} + (35 \lambl - 3) \frac{6 M^{2}}{r^{2}} \right.\right.
  \nonumber\\*
  &\qquad \left.\left. + \lambl (34 \lambl - 33) \frac{2 M}{r} - 25 \lambl^2\right] - \frac{4}{\Lambl r} \left[\frac{33 M^{2}}{r^{2}} + (13 \lambl - 15) \frac{M}{r} - 6 \lambl\right] + \frac{\ii \omega}{\lambl} \Bigl(\frac{9 M}{r} + 7 \lambl\Bigr)\right\}\,\nabla_\nv (s\cdot\kv) \nonumber\\
  & + \frac{144 \ii \fS M^{5}}{\lambl r^{3}} \left\{\frac{2 \fS}{\Lambl^{2} r^{2} \omega} \left[\frac{108 M^{3}}{r^{3}} + (35 \lambl - 3) \frac{6 M^{2}}{r^{2}} + \lambl (34 \lambl - 33) \frac{2 M}{r} - 25 \lambl^2\right] + \omega\right\}\,\nabla_\nv (s\cdot\nv) 
  \nonumber\\*
  &
  - \frac{96 \fS M^{5}}{\Lambl r^{3}}\,\nabla_\nv\nabla_\nv (s\cdot\kv)
  \,.
  \label{eq:odd_dS_ZM_scalars}
\end{align}
\end{widetext}
All the coefficients are regular at the horizon, because the factors of
$\fS$ in the denominators have canceled.
Some of them contain the factor $1/\omega$ mentioned in
Sec.~\ref{sec:odd_system_RWZM}, which does not affect their behavior at the
horizon.

A second, simpler example is the operator $\Ctinv^{2}$.
From Eqs.~\eqref{eq:q_dS_eps2} and~\eqref{eq:axial_scalar_multipole}, we
have
\begin{equation}
  \delta S^{\epstwo}_{\RW}
   =
\frac{2304 \lel M^8}{r^9}
     \left[\fS\,(s\cdot\nv) + (s\cdot\kv)\right] \,.
  \label{eq:q_dS_eps2_scalars}
\end{equation}
The coefficients of the frame scalars are again regular.

The regularity of the sources can also be read off from
Appendix~\ref{app:final_sources}: the sources given there, and the
transformations given in the ancillary files, have coefficients that are
regular at the horizon, and a regular transformation changes a source by a
regular amount, as we show in Appendix~\ref{app:transformations}.

\section{Transformations of the master functions}
\label{sec:shifts}

The master equations of Secs.~\ref{sec:gr}--\ref{sec:quartic} are of second
order in the master functions, but their sources contain up to four radial
derivatives of the energy-momentum tensor.
In this section, we use the freedom in the definition of the master
functions to lower this order, in a way that is consistent with regularity
of the source terms.
We first describe the general properties of these transformations and the
requirements we impose (in Sec.~\ref{sec:shifts_general}), and then how we can make the equations local in time (in
Sec.~\ref{sec:shifts_axial}).
We then give the form of the transformations in Sec.~\ref{sec:shifts_maps}
and the form of the sources in Sec.~\ref{sec:shifts_sources}.
The construction of the transformations, and the technical explanation for why it leads to sources of
first order, is left to Appendix~\ref{app:transformations}.

\subsection{General properties}
\label{sec:shifts_general}
A master function can be shifted by terms linear in the energy-momentum
tensor.
Indeed, if we write
\begin{equation}
  \Psi = \tilde\Psi + \varepsilon\,\Sigma \,,
  \label{eq:shift_general}
\end{equation}
with $\Sigma$ linear in $T_{\mu\nu}$, the function $\tilde\Psi$ obeys the
same homogeneous equation as $\Psi$, and the correction $\delta S$ to the source
of general relativity becomes
\begin{equation}
  \delta \tilde S = \delta S - \frac{1}{\fS}\,\Dgr\,\Sigma \,,
  \qquad
  \Dgr = \frac{\dd^2}{\dd x^2} + \omega^2 - \fS\,\bar V_{\mlab{RW/ZM}} \,,
  \label{eq:shift_source}
\end{equation}
where $\bar V_{\mlab{RW/ZM}}$ is the Regge--Wheeler or the Zerilli potential, according
to the parity.
The differential operator $\Dgr$ of general relativity is sufficient here,
because $\Sigma$ is
already multiplied by $\varepsilon$.
The potentials, the propagation speed and the functions that couple the two
parities are not affected by the transformation.
Moreover, $\Sigma$ vanishes outside matter, where
$\tilde\Psi = \Psi$.

A transformation of this type is a standard tool in black-hole perturbation
theory.
It relates the Regge--Wheeler and the CPM functions in the presence of
matter, Eq.~\eqref{eq:RW_to_CPM}.
In a similar spirit, Tashiro and Ezawa~\cite{Tashiro:1981ae} for the
Teukolsky equation, and Shibata and Nakamura~\cite{Shibata:1992zs} for the
Zerilli equation, moved part of the source into the master function to
improve the convergence of the integral over the source for a particle
falling from infinity; see also Ref.~\cite{Silva:2023cer}.
Their transformations do not remove the derivatives of individual
multipoles, and differ from the ones we construct below.
For the same problem, Sasaki and Nakamura~\cite{Sasaki:1981sx} transformed
the equation instead, while Poisson~\cite{Poisson:1996ya} regularized the
integral without changing the master function.
In those works the difficulty is the behavior of the source at infinity,
whereas here it is the derivative order of the source and its behavior at
the horizon.

We restrict the function $\Sigma$ by three requirements.
First, $\Sigma$ must be regular at the horizon: $\PsiRW$ and $\PsiZM$ are
regular there, and a singular $\Sigma$ would make the new master function
singular.
By the results of Sec.~\ref{sec:regularity}, this means that $\Sigma$ is a
linear combination of frame scalars and of their derivatives along $\nv$,
with regular coefficients.
Second, the coefficients of $\Sigma$ must be polynomials in $\omega$, so
that both the transformation and the resulting source are local in time.
Third, we impose that the source keeps the structure of the sources of general
relativity.
This concerns one second derivative of the energy-momentum tensor, which
cannot be removed by a regular transformation, already in general relativity,
and which we rewrite as a first derivative by means of the conservation
equations, as in general relativity; see Sec.~\ref{sec:shifts_maps}.

\subsection{Locality in time}
\label{sec:shifts_axial}

In the axial sector it is convenient to include a time derivative acting on $\tilde \Psi$ in Eq.~\eqref{eq:shift_general}, since the final master function satisfies the same homogeneous equations.
In general relativity, this transformation relates the Regge--Wheeler and the CPM functions as in Eq.~\eqref{eq:RW_to_CPM}.
With this time derivative, and with the freedom in $\Sigma_{\rm ax}$, we find that no negative power
of $\omega$ is left in the equations.
For the operators that violate parity, the factors $\ii\omega/2$ and
$2\ii/\omega$ of Eqs.~\eqref{eq:sys_odd_RWZM} disappear, and the terms that
couple the two parities become those of Eqs.~\eqref{eq:final_system}.
For all the operators, the sources are polynomial in $\omega$.
Hence, the equations for $\Psiax$ and $\Psipol$ are local in time. See
Appendix~\ref{app:transformations} for details.

\subsection{Form of the transformations}
\label{sec:shifts_maps}

Combining the above, we consider the transformations
\begin{align}
  \PsiRW &= - \frac{\ii\omega}{2}\,\Psiax
  + \frac{r}{\lambl}\,(s\cdot\rhov) + \varepsilon\,\Sigma_{\rm ax} \,,
  \label{eq:map_ax}
  \\
  \PsiZM &= \Psipol + \varepsilon\,\Sigma_{\rm pol} \,,
  \label{eq:map_pol}
\end{align}
with
\begin{equation}
  \Sigma = \sum_{Z}\,\sum_{j=0}^{2}\, a_{Z,j}(r,\omega)\,\nabla_\nv^{\,j}Z \,.
  \label{eq:Sigma_general}
\end{equation}
In Eq.~\eqref{eq:map_ax},
\begin{align}
  \rhov^{\mu} &= \nabla^{\mu} r = \kv^{\mu} + f\,\nv^{\mu} \,,
  \nn
  s\cdot\rhov &= (s\cdot\kv) + f\,(s\cdot\nv) = f\,s_1 \,,
  \label{eq:rho_def}
\end{align}
with the corrected $f$; for $\varepsilon = 0$, Eq.~\eqref{eq:map_ax} is
Eq.~\eqref{eq:RW_to_CPM}, which defines the CPM function.
In Eq.~\eqref{eq:Sigma_general}, $Z$ runs over the frame scalars that are
independent after using the conservation equations of Sec.~\ref{sec:conservation}.
In the axial sector, these are $(s\cdot\kv)$ and $(s\cdot\nv)$, with $s_2$
eliminated by Eq.~\eqref{eq:cons_axial}.
In the polar sector, they are $\zeta$, $\chi(\kv,\kv)$, $\chi(\kv,\nv)$ and
$\chi(\nv,\nv)$, where the last three are the projections of the multipoles
$\chi_{ab}$ on the frame vectors; see
Appendix~\ref{app:covariant_decomposition}.
The multipoles $\sigma_0$, $\sigma_1$ and $\sigma_2$ are eliminated by
Eqs.~\eqref{eq:cons_R}--\eqref{eq:cons_Theta}.
For the operators that preserve parity, $\Sigma_{\rm ax}$ is built from the
axial frame scalars and $\Sigma_{\rm pol}$ from the polar ones; for the two
operators that violate parity it is the other way around.
The coefficients $a_{Z,j}$ are regular at the horizon and polynomial in
$\omega$.
The sum stops at $j = 2$ because the sources contain at most four derivatives
along $\nv$, and $\Dgr$ adds two.

We tune the coefficients $a_{Z,j}$ in order to
remove the derivatives of order two and higher from the
sources. This is possible, with one exception.
In the sources built from the polar multipoles, the term
$c\,\nabla_\nv^2\chi(\kv,\kv)$ cannot be removed by a regular transformation,
because its coefficient $c$ does not vanish at the horizon; this happens
already in general relativity.
We rewrite it by means of the radial conservation
equation~\eqref{eq:cons_R}, in terms of the first derivative of
$\sigma\cdot\rhov = f\,\sigma_1$, a frame scalar that is regular at the
horizon; see Appendix~\ref{app:covariant_decomposition}.
The second derivatives that this rewriting introduces are removed by properly choosing the coefficients of $\Sigma$.
The construction is detailed in Appendix~\ref{app:transformations}.

\subsection{The sources}
\label{sec:shifts_sources}

In terms of $\Psiax$ and $\Psipol$, the sources $S_{\rm ax}$ and
$S_{\rm pol}$, including their parts in general relativity, take the form
\begin{equation}
  S = \kappa\,\nabla_\nv(\sigma\cdot\rhov)
  + \sum_{Z}\bigl(p_Z\,\nabla_\nv Z + q_Z\,Z\bigr) \,,
  \label{eq:source_normal_form}
\end{equation}
with $Z$ running over the independent frame scalars of
Sec.~\ref{sec:shifts_maps}.
The first term is the one that replaces $c\,\nabla_\nv^2\chi(\kv,\kv)$.
It is present only when the source is built from the polar multipoles, and
$\kappa = 0$ otherwise.
Together with $\sigma\cdot\rhov$, which enters only through its first
derivative, the polar frame scalars form an overcomplete set, related by
Eq.~\eqref{eq:cons_R}.
The coefficients $\kappa$, $p_Z$ and $q_Z$ are regular at the horizon and
polynomial in $\omega$, and all the frame scalars are computed on the corrected
background.
In general relativity, the axial source~\eqref{eq:CPM_source_GR} is given in
terms of the frame scalars in Eq.~\eqref{eq:final_S_GR_ax}, and the polar
source $\bar S_{\rm pol} = \bar S_{\ZM}$ has $\kappa = -2r/\lambl$.

At $\mathcal{O}(\varepsilon)$ in the polar equations, we write
$\kappa = -2r/\lambl + \varepsilon\,\kappa_1$, and we find that
$\kappa_1$ is nonzero for the couplings $\epse$ and $\epsone$.
For the axial equations instead, $\kappa = \varepsilon\,\kappa_1$  with $\kappa_1$
nonzero for $\epso$ and $\epsthree$, since for these two operators the axial
equation is also sourced by the polar multipoles.

We find that a transformation with the properties above exists for all the
operators considered herein,
and that it brings every source to first
order in the derivatives along $\nv$.
The sources are given in the next section and in
Appendix~\ref{app:final_sources}, together with two examples for the functions
$\Sigma_{\rm pol}$; the other functions $\Sigma$ are provided
in the ancillary files.

\begin{table*}[t]
\renewcommand{\arraystretch}{1.45}
\newlength{\headergap}\setlength{\headergap}{2.0pt}
\newcommand{\headerband}{\noalign{\vskip -\headergap\begingroup\color{gray!8}%
  \hrule height \dimexpr\ht\csname @arstrutbox\endcsname+\dp\csname @arstrutbox\endcsname+\headergap\relax\endgroup
  \vskip -\dimexpr\ht\csname @arstrutbox\endcsname+\dp\csname @arstrutbox\endcsname\relax}}
\newcommand{\grouprule}{\noalign{\begingroup\color{gray!25}\hrule height 0.4pt\endgroup}}
\begin{ruledtabular}
\begin{tabular}{lcccccccccc}
\headerband
Coupling & $\PsiRW$, $\PsiZM$
 & $\dbg{N}{\varepsilon}$, $\dbg{f}{\varepsilon}$
 & $\dbg{A}{\varepsilon}$, $\dbg{u}{\varepsilon}$, $\dbg{B}{\varepsilon}$
 & $\rh$ & $\css$ & $\dVl{\rm ax}{\varepsilon}$ & $\dVl{\rm pol}{\varepsilon}$
 & $\Umix{}{\varepsilon}$, $\Wmix{}{\varepsilon}$
 & $\delta S^{\varepsilon}_{\rm ax}$ & $\delta S^{\varepsilon}_{\rm pol}$ \\
\hline
GR
 & \eqref{eq:rw_gr}, \eqref{eq:zm_gr}
 & $0$ & $0$
 & $2M$ & $1$ & $0$ & $0$ & $0$ & $0$ & $0$ \\
\grouprule
$\epse$
 & \eqref{eq:master_even_axial_RW}, \eqref{eq:master_even_polar_ZM}
 & \eqref{eq:metric_Nf}
 & \eqref{eq:delta_A_ax}, \eqref{eq:delta_u}, \eqref{eq:delta_B}
 & \eqref{eq:event_horizon} & \eqref{eq:sound_speed}
 & \eqref{eq:dV_even_axial} & \eqref{eq:dV_even_polar} & $0$
 & \eqref{eq:fin_dS_lame_ax} & \eqref{eq:fin_dS_lame_pol} \\
$\epso$
 & \eqref{eq:sys_odd_RWZM}
 & $0$ & $0$
 & $2M$ & $1$ & $0$ & $0$
 & \eqref{eq:odd_Uax}--\eqref{eq:odd_Wpol}
 & \eqref{eq:fin_dS_lamo_ax} & \eqref{eq:fin_dS_lamo_pol} \\
\grouprule
$\epsone$
 & \eqref{eq:q_master_eps1}
 & \eqref{eq:q_background}
 & \eqref{eq:q_dA_eps1}--\eqref{eq:q_dB_eps1}
 & \eqref{eq:q_event_horizon} & \eqref{eq:q_cs2}
 & \eqref{eq:q_dV_eps1_ax} & \eqref{eq:app_dV_eps1_pol} & $0$
 & \eqref{eq:fin_dS_eps1_ax} & \eqref{eq:fin_dS_eps1_pol} \\
$\epstwo$
 & \eqref{eq:q_master_eps2}, \eqref{eq:zm_gr}
 & $0$ & $0$
 & $2M$ & $1$ & \eqref{eq:q_dV_eps2_ax} & $0$ & $0$
 & $0$ & $0$ \\
$\epsthree$
 & Sec.~\ref{sec:quartic_eps3}
 & $0$ & $0$
 & $2M$ & $1$ & $0$ & $0$
 & \eqref{eq:q_eps3_Uax}--\eqref{eq:q_eps3_Wpol}
 & \eqref{eq:fin_dS_eps3_ax} & \eqref{eq:fin_dS_eps3_pol} \\
\end{tabular}
\end{ruledtabular}
\caption{Quantities that enter the master
equations~\eqref{eq:final_system}, for general relativity (first row) and
for each operator of the EFT. The entries are equation numbers, or their
value. The second column gives
the master equations for $\PsiRW$ and $\PsiZM$; the corrections to the
potentials are $\dVl{\rm ax}{\varepsilon} = \dVl{\RW}{\varepsilon}$ and
$\dVl{\rm pol}{\varepsilon} = \dVl{\ZM}{\varepsilon}$.
The sources $\bar S_{\rm ax}$ and
$\bar S_{\rm pol}$ are given in
Eqs.~\eqref{eq:final_S_GR_ax} and~\eqref{eq:fin_S_GR_pol}; for the operators
that correct the background they contain terms of $\mathcal O(\varepsilon)$. The functions
$\Sigma_{\rm ax}$ and $\Sigma_{\rm pol}$ of Eqs.~\eqref{eq:map_ax}
and~\eqref{eq:map_pol} are provided in the ancillary files; two short ones
are given in Eqs.~\eqref{eq:final_map_lamo_pol}
and~\eqref{eq:final_map_eps3_pol}.}
\label{tab:final_summary}
\end{table*}

\section{Final form of the master equations}
\label{sec:final}

In this section, we collect the master equations for $\Psiax$ and
$\Psipol$, and compare our results with previous works.
As usual, the coupling $\varepsilon$ indicates one of the five EFT couplings under consideration.
The master functions $\Psiax$ and $\Psipol$ are defined by the
transformations~\eqref{eq:map_ax} and~\eqref{eq:map_pol},
while $\PsiRW$ and
$\PsiZM$ are built from the metric perturbations as in
Eqs.~\eqref{eq:def_Psi_RW} and~\eqref{eq:def_Psi_ZM}.
The axial and polar master functions satisfy:
\begin{subequations}
\label{eq:final_system}
\begin{align}
   &\left[ \frac{\dd^2}{\dd x^2}
   +  \frac{\omega^2}{\css} - \ft\,V_{\rm ax}\right] \Psiax
   - \varepsilon
   \left[\,
   \Umix{ax}{\varepsilon}
   + \Wmix{ax}{\varepsilon} \, \frac{\dd}{\dd x}
   \right] \Psipol
   \nonumber \\[2ex]
   &\quad =
   \ft
   S_{\rm ax}
   \,,
   \label{eq:final_ax}
   \\[2ex]
   &\left[ \frac{\dd^2}{\dd x^2}
   + \frac{\omega^2}{\css} - \ft\,V_{\rm pol}\right] \Psipol
   - \varepsilon
  \left[\,
    \Umix{pol}{\varepsilon}
    + \Wmix{pol}{\varepsilon} \, \frac{\dd}{\dd x}
    \right]\, \Psiax
   \nonumber \\[2ex]
   &\quad =
   \ft
   S_{\rm pol}
   \,,
   \label{eq:final_pol}
\end{align}
\end{subequations}
where $x$ is the tortoise coordinate of Eq.~\eqref{eq:def_tortoise}, $\ft$ is the function of Eq.~\eqref{eq:f_tilde}, with $\rh$
 the location of the horizon, and
\begin{equation}
  V_{\rm ax/pol} = \bar V_{\rm ax/pol} + \varepsilon\,\dVl{\rm ax/pol}{\varepsilon} ,
  \label{eq:final_V}
\end{equation}
where $\bar V_{\rm ax}$ and $\bar V_{\rm pol}$ are the Regge--Wheeler and
Zerilli potentials given in Eqs.~\eqref{eq:pot_rw}
and~\eqref{eq:pot_zerilli}.
The potentials $V$ do not change after the transformation. Explicitly, $V_{\rm ax} = V_{\RW}$ and $V_{\rm pol} = V_{\ZM}$, and for the corrections
$\dVl{\rm ax}{\varepsilon} = \dVl{\RW}{\varepsilon} $, $\dVl{\rm pol}{\varepsilon} = \dVl{\ZM}{\varepsilon}$.
Similarly, we write the sources as
\begin{equation}
  S_{\rm ax/pol} = \bar S_{\rm ax/pol} + \varepsilon\,\delta S^{\varepsilon}_{\rm ax/pol} \,.
  \label{eq:final_S_split}
\end{equation}
The function $\bar S_{\rm ax}$ is given by
\begin{equation}
  \bar S_{\rm ax} = -\frac{2 r}{\lambl}
  \Bigl[ \nabla_\nv (s\cdot\kv) + \ii\omega\,(s\cdot\nv) \Bigr] \,,
  \label{eq:final_S_GR_ax}
\end{equation}
while $\bar S_{\rm pol}$ is given in
Eq.~\eqref{eq:fin_S_GR_pol}.
The frame scalars and
the covariant derivative in $\bar S_{\rm ax/pol}$ are built with the corrected functions
$N$ and $f$, and therefore $\bar S_{\rm ax/pol}$ contain terms of
$\mathcal{O}(\varepsilon)$.
In order to maintain the covariant decomposition into scalar objects, we do not expand $\bar S_{\rm ax/pol}$ in $\varepsilon$. The corrections
$\delta S^{\varepsilon}_X$ contain the remaining $\varepsilon$ corrections.
The corrections $\delta S^{\varepsilon}_{\rm ax}$ and
$\delta S^{\varepsilon}_{\rm pol}$ are given in
Appendix~\ref{app:final_sources}.
In the RW/ZM formulation instead, $\bar S_{\RW}$ and
$\bar S_{\ZM}$ are written in terms of the multipoles with $\fS$, and all the
corrections are in $\delta S^{\varepsilon}$; see
Appendix~\ref{app:unreduced_sources}.

Table~\ref{tab:final_summary} summarizes, for each operator, where the
functions entering Eqs.~\eqref{eq:final_system} are given.
It also links to the corrections to the metric functions $N$ and $f$ and to the functions $A$, $u$ and $B$, used in the definition of
$\PsiRW$ and $\PsiZM$ in
Eqs.~\eqref{eq:def_Psi_RW}, \eqref{eq:def_H012}
and~\eqref{eq:def_Psi_ZM}.

Finally, to test our calculations, we compare the master equations for $\PsiRW$ and
$\PsiZM$ of Secs.~\ref{sec:cubic} and~\ref{sec:quartic} with previous results in
the literature.
In vacuum, the master equations were derived, for example, in
Refs.~\cite{Silva:2024ffz,Silva:2026td} for the parity-even cubic operator,
in Ref.~\cite{Cano:2021myl} for the parity-odd one, and in
Refs.~\cite{Cardoso:2018ptl,Cano:2021myl} for the quartic operators.
Reference~\cite{Cano:2026hlv} derived the equations in the presence
of matter for the parity-preserving operators with a different choice of master functions.
Once the different notations and definitions are taken into account, we find
agreement with all these references, up to two
typos.\footnote{The polar coefficients of Ref.~\cite{Silva:2024ffz} must be
divided by four, as reported in Ref.~\cite{Silva:2026td}; see also Ref.~\cite{Cao:2025qws}.
The overall sign of
$\Wmix{pol}{\epso}$ is a typo in Ref.~\cite{Cano:2021myl}; we thank
Pablo~A.~Cano for clarifying this latter point.}

To our knowledge, the master equations in the presence of matter for the two
operators that violate parity are new, as are, for all the operators, the
transformations of Sec.~\ref{sec:shifts}
and the final form of
Eqs.~\eqref{eq:final_system}.

\section{Conclusions and future directions}
\label{sec:conclusions}

In this paper we have derived the master equations, in the presence of
matter, for the metric perturbations of a nonrotating black hole in the EFT
of gravity, for all the independent operators of dimensions six and eight: the two
cubic and the three quartic ones.
The sources are written in terms of frame scalars of the energy-momentum
tensor, which are regular at the horizon.
For every operator, a transformation of the master functions, regular at the
horizon and local in time, brings the equations for $\Psiax$ and $\Psipol$
to a form in which the source contains at most one radial derivative of the
energy-momentum tensor. The final results are summarized in
Table~\ref{tab:final_summary}.
Since the source contains no higher derivatives and its coefficients are
polynomial in frequency, this form can facilitate the numerical
integration of the master equations both in the frequency and time domain.
These results can be used to address several open questions in the
modeling of gravitational waves beyond general relativity.
We mention a few open directions below, together with some considerations.

First, one can tackle the problem of a particle plunging into a black hole
in order to obtain realistic time-domain waveforms.
With the equations derived here, the energy radiated to
infinity through gravitational waves and the time-domain waveforms can be
obtained with methods similar to those we developed in Ref.~\cite{Silva:2023cer}
in general relativity.
Such a calculation fixes the relative excitation of the axial and polar
quasinormal modes, and therefore the imprint of the loss of isospectrality
on the waveform.
For a particle plunging from rest at infinity, the radiation in general
relativity is dominated by the polar perturbations~\cite{Silva:2023cer}, and
for small couplings this remains true in the EFT.
The ringdown is then in the regime in which a deviation from general
relativity was found to be easiest to identify~\cite{Silva:2026td}.
Work in this direction is underway~\cite{Tambalo:2027prep}.

Second, one can include systematically the finite-size operators of the smaller
body by using the Mathisson--Papapetrou--Dixon equations; see
Ref.~\cite{Scheopner:2026sok} for a review.
If the small body is itself a black hole of the EFT, its point-particle action contains
tidal and
spin-induced quadrupole operators, corrected by the EFT couplings.
The tidal response, for instance, is at least of the same order in the couplings as the corrections to
the background of the larger black hole, and should be included in the problem~\cite{Cardoso:2018ptl,AccettulliHuber:2020dal}.
Including these operators corrects the trajectory and the energy-momentum
tensor of the smaller body, affecting for instance the fluxes at infinity, which
were computed in Ref.~\cite{Cano:2026hlv} for the parity-preserving operators with a minimally coupled particle on a
circular orbit. The master equations instead remain the ones we derived in this work.

Of course, as discussed in Sec.~\ref{sec:constraints}, for small mass ratios
the EFT effects are suppressed: requiring $\varepsilon \lesssim 1$ on the
smaller black hole makes the coupling of the larger one smaller by $q^4$ or
by $q^6$ respectively for the cubic and quartic operators.
In general relativity, however, the expansion in the mass ratio remains
accurate also for comparable masses: second-order self-force waveforms for
quasicircular inspirals agree well with those of numerical
relativity~\cite{Wardell:2021fyy}.
This motivates computing the EFT corrections to the adiabatic evolution,
and combining them with
the post-adiabatic terms of general relativity that need the
self-force at second order~\cite{Barack:2018yvs,Wardell:2021fyy}.

Work in these and other directions is needed.

\begin{acknowledgments}
We thank Pablo A.~Cano for clarifications on Ref.~\cite{Cano:2021myl} and
David Pere\~{n}iguez for a conversation that motivated Appendix~\ref{app:order_reduction}.
Some of our calculations were done with the {\sc xAct} suite of {\sc Mathematica} packages~\cite{Mart_n_Garc_a_2008,xAct}. Claude (Anthropic) was used for symbolic checks of our results and for typesetting some of the equations.
K.Y. acknowledges support from NSF Grant~PHY-2309066 and~PHY-2339969.
\end{acknowledgments}
\newpage

\appendix
\onecolumngrid
\makeatletter
\addtocontents{toc}{\protect\let\protect\l@subsection\protect\@gobbletwo}
\addtocontents{toc}{\protect\let\protect\l@subsubsection\protect\@gobbletwo}
\makeatother

\section{Tortoise coordinates}
\label{app:tortoise}

In this appendix, we present the tortoise coordinates, $x$, defined in
Eq.~\eqref{eq:def_tortoise} for the black-hole solutions in both cubic and
quartic EFTs. We recall that $\dd x / \dd r = 1 / (N f)$.
Using Eqs.~\eqref{eq:resum_gtt_grr} and~\eqref{eq:q_resum_gtt_grr}, we find
that $Nf$ has the form:
\begin{equation} \label{eq:nf_cubic}
    N f = \ft
    \left[
        1 - \varepsilon_\ee
        \left(
            \frac{5 M}{8 r}
            +\frac{5 M^2}{4r^2}
            +\frac{5 M^3}{2 r^3}
            +\frac{5 M^4}{r^4}
            +\frac{10 M^5}{r^5}
            -\frac{88 M^6}{r^6}
        \right)
    \right],
\end{equation}
in the cubic EFT case, and
\begin{equation} \label{eq:nf_quartic}
    N f = \ft
    \left[
        1 - \varepsilon_{1}
        \left(
            \frac{5 M}{4 r}
            +\frac{5 M^2}{2 r^2}
            +\frac{5 M^3}{r^3}
            +\frac{10 M^4}{r^4}
            +\frac{20M^5}{r^5}
            +\frac{40 M^6}{r^6}
            +\frac{80 M^7}{r^7}
            +\frac{160 M^8}{r^8}
            -\frac{2496 M^9}{r^9}
        \right)
    \right],
\end{equation}
in the quartic EFT case.

Next, we integrate Eq.~\eqref{eq:def_tortoise} for both cases. We found, by
suitably choosing the integration constant, that $x$ can be written in the
schematic form
\begin{equation} \label{eq:tortoise_schema}
    x = r + \rh \log(r / \rh - 1)
        + \varepsilon_{\ee,\,1} \, \delta x(r),
\end{equation}
where
\begin{align} \label{eq:delta_x_cubic}
    \delta x &= M \left[
            \frac{5}{8} \log\left(\frac{r}{\rh}-1\right)
            + \left(
                  \frac{5 M}{4 \rh}
                + \frac{5M^2}{2 \rh^2}
                + \frac{5 M^3}{\rh^3}
                + \frac{10 M^4}{\rh^4}
                - \frac{88 M^5}{\rh^5}
            \right)
            \log\left(1-\frac{\rh}{r}\right)
        \right.
        \nn
        &\quad \left.
              + \frac{5 M^2}{2 r \, \rh}
            + \frac{5 M^3}{2 r^2 \, \rh}
            + \frac{5M^3}{r \, \rh^2}
            + \frac{10 M^4}{3 r^3 \, \rh}
            + \frac{5M^4}{r^2 \, \rh^2}
            + \frac{10 M^4}{r \, \rh^3}
            - \frac{22 M^5}{r^4 \, \rh}
            - \frac{88 M^5}{3 r^3 \, \rh^2}
            - \frac{44 M^5}{r^2 \, \rh^3}
            - \frac{88 M^5}{r \, \rh^4}
        \right],
\end{align}
and
\begin{align} \label{eq:delta_x_quartic}
    \delta x &= M \left[
        \frac{5}{4}\log\left(\frac{r}{\rh}-1\right)
        +
        \left(
              \frac{5 M}{2 \rh}
            + \frac{5 M^2}{\rh^2}
            + \frac{10 M^3}{\rh^3}
            + \frac{20 M^4}{\rh^4}
            + \frac{40 M^5}{\rh^5}
            + \frac{80 M^6}{\rh^6}
            + \frac{160 M^7}{\rh^7}
            - \frac{2496 M^8}{\rh^8}
        \right)
        \log\left( 1 - \frac{\rh}{r}\right)
    \right.
    \nn
    &\quad \left.
        + \frac{5 M^2}{r \, \rh}
        + \frac{5 M^3}{r^2 \, \rh}
        + \frac{10 M^3}{r \, \rh^2}
        + \frac{10 M^5}{r^4 \, \rh}
        + \frac{40 M^5}{3 r^3 \, \rh^2}
        + \frac{20 M^5}{r^2 \, \rh^3}
        + \frac{40 M^5}{r \, \rh^4}
        + \frac{20 M^4}{3 r^3 \, \rh}
        + \frac{10 M^4}{r^2 \, \rh^2}
        + \frac{20 M^4}{r \, \rh^3}
    \right.
    \nn
    &\quad \left.
        + \frac{16 M^6}{r^5 \, \rh}
        + \frac{20 M^6}{r^4 \, \rh^2}
        + \frac{80 M^6}{3 r^3 \, \rh^3}
        + \frac{40 M^6}{r^2 \, \rh^4}
        + \frac{80 M^6}{r \, \rh^5}
        + \frac{80 M^7}{3 r^6 \, \rh}
        + \frac{32 M^7}{r^5 \, \rh^2}
        + \frac{40 M^7}{r^4 \, \rh^3}
        + \frac{160 M^7}{3 r^3 \, \rh^4}
        + \frac{80 M^7}{r^2 \, \rh^5}
        + \frac{160 M^7}{r \, \rh^6}
    \right.
    \nn
    &\quad \left.
        - \frac{2496 M^8}{7 r^7 \rh}
        - \frac{416 M^8}{r^6 \rh^2}
        - \frac{2496 M^8}{5 r^5 \rh^3}
        - \frac{624 M^8}{r^4 \rh^4}
        - \frac{832 M^8}{r^3 \rh^5}
        - \frac{1248 M^8}{r^2 \rh^6}
        - \frac{2496 M^8}{r \rh^7}
    \right],
\end{align}
in the cubic and quartic EFTs, respectively.

By analyzing the foregoing equations, we find that $x \to \infty$ as $r \to \infty$. However, for
$x$ to be a bona fide tortoise coordinate, we would expect, too, that $x \to
-\infty$ as $r \to \rh$.
This only occurs below a maximum positive value for $\varepsilon_\ee$ and
$\varepsilon_1$. Specifically, we found:
\begin{equation} \label{eq:eps_max_tort}
    \epse \lesssim 0.60,
    \quad \textrm{and} \quad
    \epsone \lesssim 0.19.
\end{equation}

\section{Order reduction and the perturbative expansion}
\label{app:order_reduction}

Higher-derivative operators appear at every order of the EFT
expansion~\eqref{eq:action_schematic}.
If treated exactly, the resulting field equations would propagate spurious
degrees of freedom, which within the EFT have masses at the cutoff and are
never excited~\cite{Creminelli:2005qk}.
Therefore, the equations must be solved perturbatively in the couplings.
In this appendix, we show that the order reduction used in the main text is
equivalent to solving the equations order by order, both in the presence of
a source and for the quasinormal-mode eigenvalue problem.

Consider a linear system of the form
\begin{equation}
\label{eq:eom_generic}
    \Dgr\, \Psi + \varepsilon \, F[\Psi] = S_{0} + \varepsilon S_{1} \, ,
\end{equation}
where $\Dgr$ is the second-order operator of general
relativity, $\varepsilon$ stands for any of the couplings, and $F[\Psi]$ is
a linear differential operator of arbitrary finite order, with coefficients
that depend on $r$, which contains the EFT corrections.
Expanding
$\Psi = \Psi_{0} + \varepsilon \Psi_{1} + \mathcal{O}(\varepsilon^{2})$, we
obtain
\begin{subequations}
\begin{align}
    \mathcal{O}(\varepsilon^{0}): \quad & \Dgr\, \Psi_{0} = S_{0} \, , \label{eq:pt_0} \\
    \mathcal{O}(\varepsilon^{1}): \quad & \Dgr\, \Psi_{1} = S_{1} - F[\Psi_{0}] \, . \label{eq:pt_1}
\end{align}
\end{subequations}
Because the operator acting on the unknown function is $\Dgr$
at every order, the expansion never excites the spurious modes.
This applies in particular to the terms that couple the two parities for the
operators that violate parity.
They are part of $F$, and at each order they act on the solution of the
previous one.

The order reduction instead defines
\begin{equation}
    F_{\text{or}}[\Psi] = F[\Psi] \Big|_{\Dgr \, \Psi = S_0} \, ,
\end{equation}
i.e., inside $F$, which is multiplied by $\varepsilon$, every derivative of
$\Psi$ beyond the first is repeatedly traded for lower derivatives and
sources using the zeroth-order equation, after which
\begin{equation}
\label{eq:eom_reduced}
    \Dgr\Psi + \varepsilon F_{\text{or}}[\Psi] = S_{0} + \varepsilon S_{1}
\end{equation}
is manifestly of second order.
We now expand the solution of Eq.~\eqref{eq:eom_reduced} as
$\Psi = \Psi_{0}^{\text{or}} + \varepsilon \Psi_{1}^{\text{or}}$.
At $\mathcal{O}(\varepsilon^0)$, $\Psi_{0}^{\text{or}} = \Psi_{0}$.
At $\mathcal{O}(\varepsilon)$, one needs $F_{\text{or}}[\Psi_{0}]$.
Since $\Psi_0$ satisfies the zeroth-order equation, the substitution that
defines $F_{\rm or}$ leaves $F[\Psi_0]$ unchanged, and
\begin{equation}
    F_{\text{or}}[\Psi_0] = F[\Psi_0] \, .
\end{equation}
The two $\mathcal{O}(\varepsilon)$ equations therefore coincide.

The same argument covers the eigenvalue problem. With
$S_0 = S_1 = 0$ and $\omega$-dependent operators, expanding
$\Psi = \Psi_{0} + \varepsilon\Psi_{1}$ and $\omega = \omega_{0} +
\varepsilon\omega_{1}$ gives, at first order,
\begin{equation}
    \Dgr(\omega_0)\, \Psi_{1}
    + \omega_1 \left[ \pd_\omega \Dgr(\omega_0) \right] \Psi_0
    + F(\omega_0)[\Psi_{0}] = 0 \, ,
    \label{eq:qnm_pt_1}
\end{equation}
and the order-reduced version differs only through
$F_{\text{or}}(\omega_0)[\Psi_0]$, which equals $F(\omega_0)[\Psi_0]$
because $\Dgr(\omega_0)\Psi_0 = 0$.
The order reduction therefore reproduces the frequency shifts and the
solutions with sources of the perturbative expansion, without introducing
spurious modes.

\section{Covariant decomposition of the energy-momentum tensor}
\label{app:covariant_decomposition}

In this appendix, we collect the definitions used in
Sec.~\ref{sec:regularity}: the tensor harmonics as tensors on spacetime, the
frame scalars of $T_{\mu\nu}$, their relation to the multipoles of
Sec.~\ref{sec:decomposition}, and the relations between the radial
derivatives of the multipoles and the derivatives of the frame scalars along
$\nv^\mu$.

\subsection{Harmonics}

On the unit sphere, we denote by $\Omega_{AB}$ the metric, by $D_A$ the
covariant derivative and by $\varepsilon_{AB}$ the Levi-Civita tensor, and
we raise the indices with $\Omega^{AB}$.
Our conventions are
\begin{equation}
\dd\Omega = \sin\theta\,\dd\theta\,\dd\varphi \,,\qquad \int\dd\Omega\;|Y|^2 = 1 \,,\qquad \varepsilon_{\theta\varphi} = \sin\theta \,.
  \label{eq:app_sphere_conventions}
\end{equation}
The tensor harmonics built on $Y = Y^{\lm}$ are
\begin{equation}
\begin{aligned}
  Y_A &= D_A Y \,, & Y_{AB} &= \left[D_A D_B + \tfrac{1}{2}\ell(\ell+1)\,\Omega_{AB}\right] Y \,, \\
  X_A &= -\varepsilon_A{}^{B} D_B Y \,, & X_{AB} &= -\tfrac{1}{2}\left(\varepsilon_A{}^{C} D_B + \varepsilon_B{}^{C} D_A\right) D_C Y \,.
\end{aligned}
  \label{eq:app_harmonics}
\end{equation}
These are the harmonics of Ref.~\cite{Martel:2005ir}.
With the frame vectors $\xi^{\mu}$ and $n^{\mu}$, introduced in Sec.~\ref{sec:frame}, we define a projector $\Pi_{\mu\nu}$, an area form
$\varepsilon_{\mu\nu}$ and an induced derivative $D_\mu$ as
\begin{equation}
\begin{aligned}
  \Pi_{\mu\nu} &= g_{\mu\nu} - \kv_\mu\nv_\nu - \nv_\mu\kv_\nu - f\,\nv_\mu\nv_\nu \,, \\
  \varepsilon_{\mu\nu} &= \epsilon_{\mu\nu\alpha\beta}\,\kv^\alpha\nv^\beta \,, \\
  D_\mu V_\nu &\equiv \Pi_\mu{}^{\alpha}\Pi_\nu{}^{\beta}\,\nabla_\alpha V_\beta \qquad \bigl(V_\mu\kv^\mu = V_\mu\nv^\mu = 0\bigr) \,, \\
  \nabla_\kv Y &= \nabla_\nv Y = 0 \,, \qquad \Pi^{\mu\nu}\nabla_\mu\nabla_\nu Y = -\frac{\ell(\ell+1)}{r^2}\,Y \,,
\end{aligned}
  \label{eq:app_sphere_tensors}
\end{equation}
where $\epsilon_{\mu\nu\alpha\beta}$ is the Levi-Civita tensor of spacetime,
with $\epsilon_{tr\theta\varphi} = \sqrt{-g}$; the second line then gives the
orientation of Eq.~\eqref{eq:app_sphere_conventions}.
The last line fixes $Y$ as a scalar on spacetime.
With every index raised by $g^{\mu\nu}$, the harmonics are the spacetime
tensors
\begin{equation}
\begin{aligned}
  Y_\mu &= \nabla_\mu Y \,, & Y_{\mu\nu} &= \Pi_\mu{}^{\alpha}\Pi_\nu{}^{\beta}\,\nabla_\alpha\nabla_\beta Y + \frac{\ell(\ell+1)}{2r^2}\,\Pi_{\mu\nu}\,Y \,, \\
  X_\mu &= -\varepsilon_\mu{}^{\nu}\,\nabla_\nu Y \,, & X_{\mu\nu} &= -\tfrac{1}{2}\bigl(\varepsilon_\mu{}^{\alpha}\Pi_\nu{}^{\beta} + \varepsilon_\nu{}^{\alpha}\Pi_\mu{}^{\beta}\bigr)\nabla_\alpha\nabla_\beta Y \,,
\end{aligned}
  \label{eq:app_harmonics_covariant}
\end{equation}
whose components are those of Eq.~\eqref{eq:Ys_covariant}.
Their norms,
\begin{equation}
\begin{aligned}
  \int\dd\Omega\; Y_\mu\,Y^{*\mu} = \int\dd\Omega\; X_\mu\,X^{*\mu} &= \frac{\ell (\ell+1)}{r^2} \,, \\
  \int\dd\Omega\; \Pi_{\mu\nu}\Pi^{\mu\nu}\,|Y|^2 &= 2 \,, \\
  \int\dd\Omega\; Y_{\mu\nu}\,Y^{*\mu\nu} = \int\dd\Omega\; X_{\mu\nu}\,X^{*\mu\nu} &= \frac{(\ell-1) \ell (\ell+1) (\ell+2)}{2 r^4} \,,
\end{aligned}
  \label{eq:app_harmonic_norms}
\end{equation}
fix the factors in front of the integrals below.
Here and in the following, an asterisk indicates complex conjugation.
Harmonics of different type are orthogonal.

\subsection{Frame scalars}

In terms of the frame vectors, the decomposition of
Sec.~\ref{sec:decomposition} reads
\begin{equation}
\begin{aligned}
  8\pi\,T_{\mu\nu}\,u^\mu v^\nu &= \chi(u,v)\,Y \,, \\
  8\pi\,T_{\mu\nu}\,u^\mu\,\Pi^{\nu}{}_{\alpha} &= (\sigma\cdot u)\,Y_\alpha + (s\cdot u)\,X_\alpha \,, \\
  8\pi\,\Pi_\mu{}^{\alpha}\Pi_\nu{}^{\beta}\,T_{\alpha\beta} &= \zeta\,\Pi_{\mu\nu}\,Y + r^2\bigl(\sigma_2\,Y_{\mu\nu} + s_2\,X_{\mu\nu}\bigr) \,,
\end{aligned}
  \label{eq:app_T_decomposition}
\end{equation}
where $u, v \in \{\kv,\nv\}$ and a sum over $\ell$ and $m$ is understood.
The frame scalars are obtained by projecting on the harmonics and
integrating over the sphere.
Together with their expressions in terms of the multipoles, they are
\begin{equation}
\begin{aligned}
    \chi(\kv,\kv) &= 8 \pi\,\int\dd\Omega\; T_{\mu\nu}\,\kv^\mu\kv^\nu\,Y^{*} = f \chi_0 \,, & \chi(\kv,\nv) &= 8 \pi\,\int\dd\Omega\; T_{\mu\nu}\,\kv^\mu\nv^\nu\,Y^{*} = \frac{\chi_1}{N} - \chi_0 \,, \\
    \chi(\nv,\nv) &= 8 \pi\,\int\dd\Omega\; T_{\mu\nu}\,\nv^\mu\nv^\nu\,Y^{*} = \frac{1}{f}\Bigl(\chi_0 + \chi_2 - \frac{2 \chi_1}{N}\Bigr) \,, & \zeta &= 4 \pi\,\int\dd\Omega\; T_{\mu\nu}\,\Pi^{\mu\nu}\,Y^{*} \,, \\
    (\sigma\cdot\kv) &= \frac{8 \pi  r^2}{\ell (\ell+1)}\,\int\dd\Omega\; T_{\mu\nu}\,\kv^\mu\,Y^{*\nu} = \frac{\sigma_0}{N} \,, & (s\cdot\kv) &= \frac{8 \pi  r^2}{\ell (\ell+1)}\,\int\dd\Omega\; T_{\mu\nu}\,\kv^\mu\,X^{*\nu} = \frac{s_0}{N} \,, \\
    (\sigma\cdot\nv) &= \frac{8 \pi  r^2}{\ell (\ell+1)}\,\int\dd\Omega\; T_{\mu\nu}\,\nv^\mu\,Y^{*\nu} = \sigma_1 - \frac{\sigma_0}{N f} \,, & (s\cdot\nv) &= \frac{8 \pi  r^2}{\ell (\ell+1)}\,\int\dd\Omega\; T_{\mu\nu}\,\nv^\mu\,X^{*\nu} = s_1 - \frac{s_0}{N f} \,, \\
    \sigma_2 &= \frac{8 \pi  r^2}{\ell (\ell+1) \lambl}\,\int\dd\Omega\; T_{\mu\nu}\,Y^{*\mu\nu} \,, & s_2 &= \frac{8 \pi  r^2}{\ell (\ell+1) \lambl}\,\int\dd\Omega\; T_{\mu\nu}\,X^{*\mu\nu} \,.
\end{aligned}
  \label{eq:app_frame_scalars}
\end{equation}
The multipoles $\zeta$, $\sigma_2$ and $s_2$ are scalars already.
The inverse relations are
\begin{equation}
\begin{gathered}
  \chi_0 = \frac{\chi(\kv,\kv)}{f} \,, \qquad \chi_1 = \frac{N \chi(\kv,\kv)}{f} + N \chi(\kv,\nv) \,, \qquad \chi_2 = \frac{\chi(\kv,\kv)}{f} + 2 \chi(\kv,\nv) + f \chi(\nv,\nv) \,, \\
  \sigma_0 = N (\sigma\cdot\kv) \,, \qquad \sigma_1 = \frac{(\sigma\cdot\kv)}{f} + (\sigma\cdot\nv) \,, \qquad s_0 = N (s\cdot\kv) \,, \qquad s_1 = \frac{(s\cdot\kv)}{f} + (s\cdot\nv) \,.
\end{gathered}
  \label{eq:app_multipoles_from_scalars}
\end{equation}
They show that $\chi_0$, $\chi_1$, $\chi_2$, $\sigma_1$ and $s_1$ can each
diverge as $1/f$ at the horizon while the matter is smooth.
The combinations that appear in Sec.~\ref{sec:shifts} are the projections on
$\rhov^\mu = \nabla^\mu r = \kv^\mu + f\,\nv^\mu$, namely
$s\cdot\rhov = f\,s_1$ and $\sigma\cdot\rhov = f\,\sigma_1$.

\subsection{Derivatives}

In the coordinates of Eq.~\eqref{eq:line_element}, the frame vectors, the
Killing vector and the function $N$ are given by
\begin{equation}
\begin{gathered}
  \kv^\mu\partial_\mu = \frac{\partial_t}{N} \,, \qquad \nv^\mu\partial_\mu = \partial_r-\frac{\partial_t}{N f} \,, \qquad \rhov^\mu\partial_\mu = f \partial_r \,, \qquad t^\mu\partial_\mu = \partial_t \,, \\
  t^\mu = N \kv^\mu \,, \qquad t\cdot\nv = N \,, \qquad t\cdot\kv = -N f \,, \qquad t\cdot t = -N^2 f \,, \\
  \nabla_\nv N = N' \,, \qquad \tfrac{r}{2}\,R_{\mu\nu}\nv^\mu\nv^\nu = \frac{N'}{N} \,.
\end{gathered}
  \label{eq:app_frame_lapse}
\end{equation}
The last relation shows that $N$ is constant whenever
$R_{\mu\nu}\nv^\mu\nv^\nu$ vanishes, as in general relativity.
The derivatives of a scalar $F(t,r)$ with respect to the coordinates are
then
\begin{equation}
\begin{gathered}
  \partial_t F = N \nabla_\kv F \,, \qquad \partial_r F = \nabla_\nv F + \frac{\nabla_\kv F}{f} \,, \qquad \nabla_\kv F = -\frac{\ii \omega F}{N} \,,
\end{gathered}
  \label{eq:app_derivative_seeds}
\end{equation}
where the last relation holds for the time dependence
$\exp(-\ii\omega t)$.
Applied to Eq.~\eqref{eq:app_multipoles_from_scalars}, these relations give
the first radial derivatives of the multipoles,
\begin{equation}
\begin{gathered}
  \begin{aligned}
    \chi_0' &= \frac{\nabla_\nv \chi(\kv,\kv)}{f} - \frac{\chi(\kv,\kv) (\ii \omega+N f')}{N f^2} \,, \\
    \chi_1' &= \frac{N \nabla_\nv \chi(\kv,\kv)}{f} + N \nabla_\nv \chi(\kv,\nv) + \frac{\chi(\kv,\kv) (-\ii \omega-N f'+f N')}{f^2} + \chi(\kv,\nv) \left(N'-\frac{\ii \omega}{f}\right) \,, \\
    \chi_2' &= \frac{\nabla_\nv \chi(\kv,\kv)}{f} + 2 \nabla_\nv \chi(\kv,\nv) + f \nabla_\nv \chi(\nv,\nv) + \chi(\nv,\nv) \left(f'-\frac{\ii \omega}{N}\right) - \frac{\chi(\kv,\kv) (\ii \omega+N f')}{N f^2} - \frac{2 \ii \omega \chi(\kv,\nv)}{N f} \,, \\
    \sigma_0' &= N \nabla_\nv (\sigma\cdot\kv) + (\sigma\cdot\kv) \left(N'-\frac{\ii \omega}{f}\right) \,, \\
    \sigma_1' &= \frac{\nabla_\nv (\sigma\cdot\kv)}{f} + \nabla_\nv (\sigma\cdot\nv) - \frac{(\sigma\cdot\kv) (\ii \omega+N f')}{N f^2} - \frac{\ii \omega (\sigma\cdot\nv)}{N f} \,, \\
    s_0' &= N \nabla_\nv (s\cdot\kv) + (s\cdot\kv) \left(N'-\frac{\ii \omega}{f}\right) \,, \\
    s_1' &= \frac{\nabla_\nv (s\cdot\kv)}{f} + \nabla_\nv (s\cdot\nv) - \frac{(s\cdot\kv) (\ii \omega+N f')}{N f^2} - \frac{\ii \omega (s\cdot\nv)}{N f} \,,
  \end{aligned} \\
  \zeta' = \nabla_\nv \zeta - \frac{\ii \omega \zeta}{N f} \,, \qquad \sigma_2' = \nabla_\nv \sigma_2 - \frac{\ii \omega \sigma_2}{N f} \,, \qquad s_2' = \nabla_\nv s_2 - \frac{\ii \omega s_2}{N f} \,.
\end{gathered}
  \label{eq:app_derivative_map}
\end{equation}
Higher derivatives are obtained by iterating.

\section{Energy-momentum tensor of a point particle}
\label{app:point_particle}

As an application of the decomposition of
Appendix~\ref{app:covariant_decomposition}, we give here the frame scalars
and the multipoles of a point particle of mass $\mpart$.
We leave the worldline $x^\mu_{\rm p}(\tau)$ arbitrary, with $\tau$ the
proper time, and we consider the general background of
Eq.~\eqref{eq:line_element}.
For a black-hole companion, the point-particle action must be supplemented by its
tidal response, which in the EFT is of the same order in the couplings as
the corrections to the background, and of the same or lower post-Newtonian
order~\cite{Cardoso:2018ptl,AccettulliHuber:2020dal}.
This analysis goes beyond the scope of this appendix, and we leave it for future work.

The energy-momentum tensor of the particle is
\begin{align}
  T^{\mu\nu}
  &= \mpart \int \dd\tau \; u^\mu u^\nu \,
     \frac{\delta^{(4)}\bigl(x - x_{\rm p}(\tau)\bigr)}{\sqrt{-g}}
= \frac{\mpart\, u^\mu u^\nu}{N r^2\, \ut}\;
     \delta\bigl(r - \rp(t)\bigr)\, \delta_\Omega \,,
  \label{eq:pp_T}
\end{align}
where $u^\mu = \dd x^\mu_{\rm p}/\dd\tau$. In the second equality the integral
was done with the $\delta$ function in $t$.
The trajectory is described by the functions $\rp(t)$, $\thp(t)$ and
$\phip(t)$.
We used $\sqrt{-g} = N r^2 \sin\theta$ and wrote
$\delta_\Omega = \delta(\theta - \thp)\,\delta(\varphi - \phip)/\sin\theta$
for the $\delta$ function on the unit sphere since it satisfies
$\int\dd\Omega\,\delta_\Omega = 1$. The components of the four-velocity are
\begin{equation}
  u^\mu = \ut\,\bigl(1,\ \dot r_{\rm p},\ \dot\theta_{\rm p},\
  \dot\varphi_{\rm p}\bigr) \,,
  \label{eq:pp_u}
\end{equation}
with $\ut$ fixed by $u^\mu u_\mu = -1$.

Because the tensor~\eqref{eq:pp_T} is localized on the sphere, the integrals
of Eq.~\eqref{eq:app_frame_scalars} reduce to the value of the integrand at
the position of the particle. With $a, b \in \{\kv,\nv\}$ and
$u\cdot a = u^\mu a_\mu$ one finds
\begin{equation}
\begin{aligned}
  \chi(a,b) &= \Delta_{\rm p}\,(u\cdot a)\,(u\cdot b)\;Y^{*} \,, &
  \zeta &= \Delta_{\rm p}\,\frac{r^2}{2}\;\Omega_{AB}\,u^A u^B\;Y^{*} \,, \\
  (\sigma\cdot a) &= \Delta_{\rm p}\,\frac{r^2}{\lel}\,(u\cdot a)\;
      u^A Y^{*}_A \,, & (s\cdot a) &= \Delta_{\rm p}\,\frac{r^2}{\lel}\,(u\cdot a)\;
      u^A X^{*}_A \,, \\
  \sigma_2 &= \Delta_{\rm p}\,\frac{2 r^2}{(\ell-1)\,\lel\,(\ell+2)}\;
      u^A u^B\, Y^{*}_{AB} \,, & s_2 &=\Delta_{\rm p}\,\frac{2 r^2}{(\ell-1)\,\lel\,(\ell+2)}\;
      u^A u^B\, X^{*}_{AB} \,,
\end{aligned}
\label{eq:pp_scalars_general}
\end{equation}
where $u^A = (u^\theta, u^\varphi)$, the harmonics are those of
Eq.~\eqref{eq:app_harmonics} evaluated at $(\thp(t),\phip(t))$, and
\begin{equation}
  \Delta_{\rm p} = \frac{8\pi\,\mpart}{N r^2\,\ut}\;
  \delta\bigl(r - \rp(t)\bigr) \,.
  \label{eq:pp_Delta}
\end{equation}
The explicit form of the contractions $(u \cdot a)$ is
\begin{equation}
\begin{aligned}
  u\cdot\kv &= -N f \ut \,, & u\cdot\nv &= N \ut+\frac{\ur}{f} \,.
\end{aligned}
  \label{eq:pp_contractions}
\end{equation}

\section{Sources for the Regge--Wheeler and Zerilli--Moncrief functions}
\label{app:unreduced_sources}

The corrections $\delta S^{\varepsilon}_{\RW}$ and
$\delta S^{\varepsilon}_{\ZM}$ of
Secs.~\ref{sec:cubic} and~\ref{sec:quartic} are the sources of the master
equations for $\PsiRW$ and $\PsiZM$, before the transformations of Sec.~\ref{sec:shifts}.
They are long, and we display only one of them below.
The complete set is provided in the ancillary files.

For the two operators that correct the background, the corrections require
a clarification.
The multipoles are not independent since the conservation equations of
Sec.~\ref{sec:conservation} relate them.
Thus, a source can be written in terms of different subsets of multipoles,
e.g., $\{s_1, s_2\}$ or $\{s_0, s_1\}$ in the axial sector, obtained from
one another by using a conservation equation.
On the corrected backgrounds these conservation equations contain the full
$N$ and $f$, and hence terms of $\mathcal{O}(\varepsilon)$.
The correction $\delta S^{\varepsilon}$ is therefore defined only once the
set of multipoles is specified.
The total source $\bar S + \varepsilon \, \delta S^{\varepsilon}$ is the
same for every choice.
We define the corrections as follows.
For the parity-even cubic operator, $\delta S^{\epse}_{\RW}$ is the
correction to the $\bar S_{\RW}$ of Eq.~\eqref{eq:S_RW_GR}, written in
terms of $\{s_1, s_2\}$.
In the polar sector, $\delta S^{\epse}_{\ZM}$ and
$\delta S^{\epsone}_{\ZM}$ are the corrections to $\bar S_{\ZM}$
written in terms of $\{\zeta,\chi_0,\chi_1,\chi_2\}$, i.e., to
Eqs.~\eqref{eq:S_pol_GR_sigma1}--\eqref{eq:S_pol_GR_chi2} with $\sigma_1$
eliminated by Eq.~\eqref{eq:cons_R} on the Schwarzschild background.
For the operator $\Cinv^{2}$, $\delta S^{\epsone}_{\RW}$ is the
correction to $\bar S_{\RW}$ written in terms of $\{s_0, s_1\}$,
\begin{align}
  \bar S_{\RW} &=
-\frac{2}{\lambl r} \left[\frac{6 M^{2}}{r^{2}} - (\lambl + 3) \frac{2 M}{r} + (\lambl + 1)\right]\,s_1 + \frac{\ii \omega r}{\lambl}\,s_0' + \frac{2 \fS}{\lambl} \left(\frac{M}{r} + 1\right)\,s_1' + \frac{\fS^{2} r}{\lambl}\,s_1''
  \,,
  \label{eq:app_Sbar_RW_s0s1}
\end{align}
which is Eq.~\eqref{eq:S_RW_GR} with $s_2$ eliminated by
Eq.~\eqref{eq:cons_axial} on the Schwarzschild background.
For the operators that do not correct the background this issue does not
arise.

The corrections contain up to four radial derivatives of the multipoles.
For the two operators that violate parity, the corrections
$\delta S^{\epso}_{\ZM}$ and $\delta S^{\epsthree}_{\ZM}$ contain a
factor $1/\omega$, like the terms that couple the two parities in
Eq.~\eqref{eq:sys_odd_RWZM_pol}; this factor cancels in the final equations,
as shown in Appendix~\ref{app:transformations}.
As an example, we display the correction to the source of the axial
equation~\eqref{eq:q_master_eps1_ax} for the operator $\Cinv^{2}$,
\begin{align}
  \delta S^{\epsone}_{\RW} &=
\frac{768 \ii M^{8} \omega}{\fS^{2} \lambl r^{6}} \Biggl[\frac{1}{r^{2}} \Bigl(\frac{720 M^{3}}{r^{3}} - (5 \lambl + 232) \frac{4 M^{2}}{r^{2}} + (22 \lambl + 381) \frac{M}{r} - 6 (\lambl + 8)\Bigr) - \omega^{2} \Bigl(\frac{5 M}{r} - 3\Bigr)\Biggr]\,s_0 \nonumber\\*
  & - \frac{M}{2 \lambl r^{2}} \Biggl[\frac{198144 M^{10}}{r^{10}} - (2440 \lambl + 2559) \frac{256 M^{9}}{r^{9}} - (48 \lambl^2 - 4044 \lambl - 2585) \frac{128 M^{8}}{r^{8}} \nonumber\\*
  &\qquad + (48 \lambl^2 - 1608 \lambl - 499) \frac{64 M^{7}}{r^{7}} + \frac{160 M^{6}}{r^{6}} + \frac{80 M^{5}}{r^{5}} + \frac{40 M^{4}}{r^{4}} + \frac{20 M^{3}}{r^{3}} + \frac{10 M^{2}}{r^{2}} + \frac{20 M}{r} - 5 (\lambl + 1) \nonumber\\
  &\qquad + \frac{1536 M^{7} \omega^{2}}{r^{5}} \Bigl(\frac{8 M}{r} - (\lambl + 7)\Bigr)\Biggr]\,s_1 - \frac{\ii M \omega}{4 \fS \lambl} \Biggl[\frac{477696 M^{9}}{r^{9}} + (12 \lambl - 937) \frac{512 M^{8}}{r^{8}} - (2 \lambl - 79) \frac{1536 M^{7}}{r^{7}} + 5 \nonumber\\
  &\qquad + \frac{1536 M^{7} \omega^{2}}{r^{5}}\Biggr]\,s_0' + \frac{M}{2 \lambl r} \Biggl[\frac{122880 M^{10}}{r^{10}} - (92 \lambl + 931) \frac{1536 M^{9}}{r^{9}} \nonumber\\*
  &\qquad + (41 \lambl + 388) \frac{3072 M^{8}}{r^{8}} - (6 \lambl + 55) \frac{4608 M^{7}}{r^{7}} - \frac{5 M}{r} - 5 - \frac{3072 M^{7} \omega^{2}}{r^{5}} \Bigl(\frac{3 M}{r} - 1\Bigr)\Biggr]\,s_1' \nonumber\\
  & + \frac{6144 \ii \fS M^{8} \omega}{\lambl r^{6}}\,s_0'' - \frac{\fS M}{4 \lambl} \Biggl[\frac{867840 M^{9}}{r^{9}} + (8 \lambl - 347) \frac{1536 M^{8}}{r^{8}} - (4 \lambl - 41) \frac{1536 M^{7}}{r^{7}} + 5 + \frac{1536 M^{7} \omega^{2}}{r^{5}}\Biggr]\,s_1'' \nonumber\\*
  & - \frac{384 \ii \fS M^{8} \omega}{\lambl r^{5}}\,s_0^{(3)} - \frac{5376 \fS^{2} M^{8}}{\lambl r^{6}} \Bigl[\frac{3 M}{r} - 1\Bigr]\,s_1^{(3)} - \frac{384 \fS^{3} M^{8}}{\lambl r^{5}}\,s_1^{(4)}
  \,.
  \label{eq:app_dS_eps1_ax}
\end{align}
Its coefficients have denominators proportional to powers of $\fS$, which
cancel when the source is written in terms of the frame scalars of
Sec.~\ref{sec:regularity}.

\section{Construction of the transformations of the master functions}
\label{app:transformations}

In this appendix, we detail how the transformations of
Sec.~\ref{sec:shifts} are constructed.
We first show how a transformation of the master function acts on the
source.
We then discuss the condition of locality in the axial sector, the cancellation
of the factors $1/\omega$ in the polar equations of the  operators that violate parity, and
the use of the conservation equations.
Finally, we summarize the steps of the procedure, explaining why they lead
to a first-order source.
We will need that the transformation
$\Psi = \tilde\Psi + \varepsilon\,\Sigma$ changes the source by
$-\Dgr\Sigma/\fS$ (recall Eq.~\eqref{eq:shift_source} and that $\Dgr$ is the second-order operator of general relativity).

\subsection{Action on the source}

Let us consider a term in $\Sigma$ of the form $a\,\nabla_\nv^{\,j} Z$,
where $Z$ is a frame scalar and $a$ is a function of $r$.
On Schwarzschild, Eq.~\eqref{eq:der_F_scalar} gives
$\dd/\dd x = \fS\,\nabla_\nv - \ii\omega$ on scalars, and thus
\begin{align}
  \frac{1}{\fS}\,\Dgr\bigl[a\,\nabla_\nv^{\,j} Z\bigr]
  &= \fS\,a\,\nabla_\nv^{\,j+2}Z
  + \bigl(2 \fS a' + \fS' a - 2\ii\omega\, a\bigr)\nabla_\nv^{\,j+1}Z
  + \bigl[(\fS a')' - 2\ii\omega\, a' - \bar V_{\mlab{RW/ZM}}\, a\bigr]\nabla_\nv^{\,j}Z \,.
  \label{eq:L_on_scalars}
\end{align}
This identity has two consequences.
First, if $a$ is regular, the source changes by a regular amount, since the
factor $1/\fS$ of Eq.~\eqref{eq:shift_source} cancels.
Second, consider the term with the highest derivative in the source,
$c_k\,\nabla_\nv^{k}Z$ with $k\geqslant 2$.
It is removed only by choosing $a = c_k/\fS$ for the term
$a\, \nabla_\nv^{k-2}Z$ of $\Sigma$. This choice is regular only if
$c_k$ vanishes at the horizon.
In other words, every derivative of order two or higher can in principle be removed from
a source, but in general only with a function $\Sigma$, and hence a master
function, that is singular at the horizon.

\subsection{Locality in the axial sector}

We start by writing the transformation~\eqref{eq:map_ax} as
\begin{equation}
  \PsiRW = - \frac{\ii\omega}{2}\,\Psiax + \hat\Sigma_{\rm ax} \,,
  \qquad
  \hat\Sigma_{\rm ax} = \frac{r}{\lambl}\,(s\cdot\rhov)
  + \varepsilon\,\Sigma_{\rm ax} \,,
  \label{eq:RW_ax_general}
\end{equation}
where $\hat\Sigma_{\rm ax}$ is to be determined.
Inserting this expression in the equation for $\PsiRW$, we find that
$\Psiax$ obeys the same homogeneous equation, with the source
\begin{equation}
  \ft\,S_{\rm ax}
  = \frac{2\ii}{\omega}\,\Bigl[\ft\,S_{\RW}
  - \Dop\,\hat\Sigma_{\rm ax}\Bigr] \,,
  \label{eq:S_ax_from_RW}
\end{equation}
where $\Dop = \dd^2/\dd x^2 + \omega^2/\css - \ft\,V_{\RW}$ is the operator on the
left-hand side of the equation for $\PsiRW$, which reduces to $\Dgr$ in
general relativity.
Since $S_{\RW}$ and $\hat\Sigma_{\rm ax}$ are polynomials in $\omega$, the
source $S_{\rm ax}$ is local in time only if the term in square brackets
vanishes at $\omega = 0$, i.e., if it is proportional to $\omega$, so that
the overall factor $1/\omega$ cancels.
Only the part of $\hat\Sigma_{\rm ax}$ independent of $\omega$ enters this
condition, and we now show that it can be chosen to achieve the cancellation.

Let us first consider general relativity, where $\Dop = \Dgr$ and the term in
square brackets is $\fS\,\bar S_{\RW} - \Dgr\,\hat\Sigma_{\rm ax}$.
We write it in terms of the independent frame scalars $Z$ of
Eq.~\eqref{eq:Sigma_general} and of their derivatives along $\nv$.
Consider a term $a\,\nabla_\nv^{\,j}Z$ of $\hat\Sigma_{\rm ax}$.
Then, by Eq.~\eqref{eq:L_on_scalars},
$\Dgr\,\hat\Sigma_{\rm ax} \supset \fS^2\,a\,\nabla_\nv^{\,j+2}Z$, plus terms
with $j + 1$ and $j$ derivatives, where $\supset$ means ``contains the term.''
Hence, if $\fS\,\bar S_{\RW} \supset c\,\nabla_\nv^{\,j+2}Z$ at
$\omega = 0$, then we can remove this term by choosing $a = c/\fS^2$.
We proceed from the highest derivative downwards, since each choice also
changes the terms with fewer derivatives.
In this way, we remove all the terms with two or more derivatives, and all
the coefficients $a$ are fixed.
In the end we are left with the terms with one and with no derivatives, from
$\bar S_{\RW}$ and from the remainders of $\Dgr\,\hat\Sigma_{\rm ax}$, and
with no freedom to remove them.
We find that their sum cancels.
Indeed, in general relativity, once $s_2$ is eliminated by
Eq.~\eqref{eq:cons_axial}, $\bar S_{\RW}$ contains at most two derivatives at
$\omega = 0$, the procedure above gives
$\hat\Sigma_{\rm ax} = (r/\lambl)\,(s\cdot\rhov)$ and the square brackets
vanish at $\omega = 0$.
This is the transformation that defines the CPM function.

At $\mathcal{O}(\varepsilon)$, the same argument applies to $\Sigma_{\rm ax}$.
In addition to the terms of general relativity we now have $\Dgr$ acting upon
$\varepsilon\,\Sigma_{\rm ax}$.
At $\omega = 0$, the square brackets in Eq.~\eqref{eq:S_ax_from_RW} contain up
to four derivatives of the frame scalars.
As before, we remove the terms with two or more derivatives by properly
choosing the coefficients of the part of $\Sigma_{\rm ax}$ independent of
$\omega$.
After this, we obtained again that, for all the operators, the terms with one
and with no derivatives cancel as in general relativity.
Moreover, we find that the coefficients obtained in this way are regular at
the horizon.

\subsection{The factor \texorpdfstring{$1/\omega$}{1/omega} in the polar equations}

Let us now turn to the operators that violate parity.
In the polar equation~\eqref{eq:sys_odd_RWZM_pol} (and analogously for $\epsthree$), the term that couples the two
parities is
$-\varepsilon\,(2\ii/\omega)\,(\Umix{pol}{\varepsilon}\,\PsiRW
+ \Wmix{pol}{\varepsilon}\,\dd\PsiRW/\dd x)$.
At $\mathcal{O}(\varepsilon)$, only the part of Eq.~\eqref{eq:map_ax} of
general relativity, $-\ii\omega\,\Psiax/2 + (r/\lambl)\,(s\cdot\rhov)$, contributes to it, and the
term becomes
\begin{equation}
  -\varepsilon\left(\Umix{pol}{\varepsilon}\,\Psiax
  + \Wmix{pol}{\varepsilon}\,\frac{\dd\Psiax}{\dd x}\right)
  - \varepsilon\,\frac{2\ii}{\omega}\,
  \left\{\Umix{pol}{\varepsilon}\,\frac{r}{\lambl}\,(s\cdot\rhov)
  + \Wmix{pol}{\varepsilon}\,\frac{\dd}{\dd x}\left[\frac{r}{\lambl}\,(s\cdot\rhov)\right]\right\} \,.
  \label{eq:coupling_polar_shift}
\end{equation}
The first term is the one appearing in Eqs.~\eqref{eq:final_system}, which
is local in time.
The second term now contributes to the source.
We find that its part proportional to $1/\omega$ cancels that of
$\delta S^{\varepsilon}_{\ZM}$, for both operators.
Therefore, the source is local in time already before the
transformation~\eqref{eq:map_pol}, and we find that $\Sigma_{\rm pol}$ is
independent of $\omega$; see Eqs.~\eqref{eq:final_map_lamo_pol}
and~\eqref{eq:final_map_eps3_pol}.

As an example, consider the parity-odd cubic operator.
Adding this term to the source of Eq.~\eqref{eq:odd_dS_ZM_scalars}, and
transforming with the function $\Sigma_{\rm pol}$ of
Eq.~\eqref{eq:final_map_lamo_pol}, which removes its second derivative, we
obtain the source of Eq.~\eqref{eq:fin_dS_lamo_pol}.

\subsection{Use of the conservation equations}
\label{app:tr_conservation}

Once the derivatives of order three and higher are removed (step~2 in
Appendix~\ref{app:tr_steps}), the source built from the polar frame scalars is of
second order.
Among its second derivatives, only $c\,\nabla_\nv^2\chi(\kv,\kv)$ has a
coefficient that does not vanish at the horizon, so that it cannot be removed
by a regular transformation.
We rewrite it with the derivative along $\nv^\mu$ of the radial conservation
equation~\eqref{eq:cons_R},
\begin{align}
  \nabla_\nv^2\chi(\kv,\kv)
  &= \frac{\lel}{r^2}\,\nabla_\nv(\sigma\cdot\rhov)
  - 2 f\,\nabla_\nv^2\chi(\kv,\nv)
  - f^2\,\nabla_\nv^2\chi(\nv,\nv) + \dots \,,
  \label{eq:chi_xixi_trade}
\end{align}
where the dots stand for terms with at most first derivatives.
In this way, we trade $\nabla_\nv^2\chi(\kv,\kv)$ for the first derivative
$\nabla_\nv(\sigma\cdot\rhov)$.
This introduces second derivatives of $\chi(\kv,\nv)$ and $\chi(\nv,\nv)$,
multiplied by $f$ and $f^2$, which combine with those already in the source.
The coefficients of all these second derivatives vanish at the horizon, and
we remove them with terms of $\Sigma$ without derivatives, of the form
$a\,Z$ (step~3 in Appendix~\ref{app:tr_steps}).

Equation~\eqref{eq:chi_xixi_trade} has this form because the radial
conservation equation~\eqref{eq:cons_R} is algebraic in
$\sigma\cdot\rhov = f\,\sigma_1$.

We remark that this rewriting is not fully unique.
For instance, one could split the coefficient $c$ as $c = \hat c + f \, \bar c$, with both $\hat c$ and $\bar c$ different from zero at $\rh$.
The contribution $f \, \bar c$ could be removed by $\Sigma$, while we could trade the remaining $\hat c$ piece with Eq.~\eqref{eq:chi_xixi_trade}; any such splitting gives a
regular source of first order.
We decide to rewrite the full contribution $c$, as done in general relativity.
This prescription fixes the functions $\Sigma$ and the sources.

\subsection{Steps of the construction}
\label{app:tr_steps}

We can now summarize the construction.
The functions $\Sigma$ of Eqs.~\eqref{eq:map_ax} and~\eqref{eq:map_pol} are
determined in the following steps:
\begin{enumerate}
\item In the axial equations, we fix the part of $\Sigma_{\rm ax}$
  independent of $\omega$ by the condition of locality.
\item We remove the derivatives of order two and higher of the axial frame
  scalars, and those of order three and higher of the polar ones, starting
  from the highest.
  Their coefficients vanish at the horizon, so that the terms of $\Sigma$
  that remove them, fixed by Eq.~\eqref{eq:L_on_scalars}, are regular.
  Each removal lowers the highest derivative in the source.
\item For the polar frame scalars, we rewrite the term
  $c\,\nabla_\nv^2\chi(\kv,\kv)$, whose coefficient does not vanish at the
  horizon, with Eq.~\eqref{eq:chi_xixi_trade}.
  The second derivatives that this introduces combine with those already in
  the source. The coefficients of what remains vanish at the horizon, and
  we remove these terms as in step~2, with terms of $\Sigma$ without
  derivatives.
\end{enumerate}
Starting from the sources of Secs.~\ref{sec:cubic} and~\ref{sec:quartic}, which
contain up to four radial derivatives of the multipoles, we find that the procedure leads to a source of first order for every operator.
The reason is that, at the horizon $r = \rh$, the only coefficient of a
derivative of order two or higher that does not vanish is that of
$c\,\nabla_\nv^2\chi(\kv,\kv)$, as in general relativity.

We performed the following check for the procedure.
We inserted the transformations~\eqref{eq:map_ax}
and~\eqref{eq:map_pol} in the master equations of
Secs.~\ref{sec:gr}--\ref{sec:quartic}, with the corrections to the sources of
Appendix~\ref{app:unreduced_sources}. In doing so, we recovered the sources of
Appendix~\ref{app:final_sources}.

\section{Coefficients in the effective potentials}
\label{app:coeffs}

In this appendix, we list the corrections to the effective potentials that
are too long to be shown in the main text: the coefficients $v^{\,(\pm)}_{i\ell}$ of
Eqs.~\eqref{eq:dV_even_axial} and~\eqref{eq:dV_even_polar} for the
parity-even cubic operator, and the correction to the polar potential for
the quartic operator $\Cinv^{2}$.

For the parity-even cubic operator, the coefficients of axial parity are
\begingroup
\allowdisplaybreaks
\begin{align}
    \label{eq:v_odd_coeffs}
    v^{\mn}_{1 \ell} &=
-\frac{5 \lel}{8}
    , &
    v^{\mn}_{2 \ell} &=
-\frac{5}{4} (\lel-3)
    , &
    v^{\mn}_{3 \ell} &=
-\frac{5}{2} (\lel-3)
    ,
    \nn
    v^{\mn}_{4 \ell} &=
-5 (\lel-3)
    , &
    v^{\mn}_{5 \ell} &=
1430 \lel-8610
    , &
    v^{\mn}_{6 \ell} &=
41460-3332 \lel
    ,
    \nn
    v^{\mn}_{7 \ell} &=
-48192
    ,
\end{align}
\endgroup
and those of polar parity are
\begingroup
\allowdisplaybreaks
\begin{align}
    \label{eq:v_even}
    v^{\ps}_{1 \ell}  &=
-\frac{5 \lambl^2 (\lambl+1)}{4}
    , \qquad
    v^{\ps}_{2 \ell}  =
-\frac{5 \lambl^2 (2 \lambl+5)}{4}
    ,
    \nn
    v^{\ps}_{3 \ell}  &=
-\frac{5 \lambl \left(4 \lambl^2+10 \lambl+9\right)}{4}
    , \qquad
    v^{\ps}_{4 \ell}  =
-\frac{5 (2 \lambl+3) \left(4 \lambl^2+4 \lambl+3\right)}{4}
    ,
    \nn
    v^{\ps}_{5 \ell}  &=
-\frac{5}{2 \Lambl} \left[3 (2 \lambl + 3)(4 \lambl^2 + 4 \lambl + 3) \frac{M}{r} + \lambl (584 \lambl^3 - 1132 \lambl^2 + 18 \lambl + 9)\right]
    ,
    \nn
    v^{\ps}_{6 \ell}  &=
\frac{1}{\Lambl} \left[3 (176 \lambl^3 + 116 \lambl^2 - 90 \lambl - 45) \frac{M}{r} + \lambl (3416 \lambl^3 - 29692 \lambl^2 + 12006 \lambl - 45)\right]
    ,
    \nn
    v^{\ps}_{7 \ell}  &=
\frac{6}{\Lambl} \left[3 (88 \lambl^2 - 30 \lambl - 15) \frac{M}{r} + \lambl (8908 \lambl^2 - 21510 \lambl + 2145)\right]
    ,
    \nn
    v^{\ps}_{8 \ell}  &=
\frac{36}{\Lambl} \left[3 (44 \lambl - 5) \frac{M}{r} + \lambl (6482 \lambl - 5531)\right]
    , \qquad
    v^{\ps}_{9 \ell}  =
\frac{72}{\Lambl} \left(66 \frac{M}{r} + 5429 \lambl - 1323\right)
    , \qquad
    v^{\ps}_{10 \ell} =
\frac{219888}{\Lambl}
    \, .
\end{align}
\endgroup

For the operator $\Cinv^{2}$, the correction to the polar potential in
Eq.~\eqref{eq:q_V_split} is
\begin{align}
  \dVl{\ZM}{\epsone} &=
-\frac{1}{2 \Lambl^{3} r^{2}} \left[7112448 \frac{M^{13}}{r^{13}} + 5760 (3112 \lambl - 537) \frac{M^{12}}{r^{12}} + 576 (17680 \lambl^2 - 22496 \lambl + 15) \frac{M^{11}}{r^{11}}
\right. \nonumber\\
 &\qquad \left. + 288 (4928 \lambl^3 - 29648 \lambl^2 + 8104 \lambl + 15) \frac{M^{10}}{r^{10}}
 \right. \nonumber\\
 &\qquad \left. - 16 (4784 \lambl^4 + 83744 \lambl^3 - 121440 \lambl^2 - 360 \lambl - 135) \frac{M^{9}}{r^{9}} \right. 
 \nonumber\\
 &\qquad \left. + 8 (1152 \lambl^5 + 10448 \lambl^4 + 51008 \lambl^3 + 480 \lambl^2 + 360 \lambl + 135) \frac{M^{8}}{r^{8}} \right.
 \nonumber\\
 &\qquad \left. + 20 (2 \lambl + 3)^{2}(4 \lambl^2 + 4 \lambl + 3) \frac{M^{7}}{r^{7}} + 10 (2 \lambl + 3)^{2}(4 \lambl^2 + 4 \lambl + 3) \frac{M^{6}}{r^{6}} \right.
 \nonumber\\
 &\qquad \left. + 5 (2 \lambl + 3)^{2}(4 \lambl^2 + 4 \lambl + 3) \frac{M^{5}}{r^{5}} + 20 \lambl (2 \lambl^3 + 8 \lambl^2 + 12 \lambl + 9) \frac{M^{4}}{r^{4}} + 20 \lambl^2 (\lambl^2 + 4 \lambl + 6) \frac{M^{3}}{r^{3}} \right.
 \nonumber\\
 &\qquad \left. + 5 \lambl^2 (2 \lambl^2 + 8 \lambl + 3) \frac{M^{2}}{r^{2}} + 5 \lambl^3 (\lambl + 1) \frac{M}{r}\right]
  \,.
  \label{eq:app_dV_eps1_pol}
\end{align}

\raggedbottom
\section{Sources of the final equations}
\label{app:final_sources}

In this appendix, we give the sources of the final
equations~\eqref{eq:final_system} for each operator.
The functions $\Sigma_{\rm ax}$ and $\Sigma_{\rm pol}$ of
Eqs.~\eqref{eq:map_ax} and~\eqref{eq:map_pol} are lengthy and are provided in
the ancillary files, apart from the polar ones of the two operators that
violate parity, which we give below.
The sources are written in terms of the frame scalars of
Sec.~\ref{sec:reg_conditions} and
Appendix~\ref{app:covariant_decomposition} and of their derivatives along
$\nv$, all built with the functions $f$ and $N$ of the corrected background.
We recall that $\rhov^\mu = \kv^\mu + f\,\nv^\mu$ and that
$\sigma\cdot\rhov = f\,\sigma_1$.

\subsection{General relativity}

The source of the axial equation is given in Eq.~\eqref{eq:final_S_GR_ax},
and that of the polar equation is
\begin{align}
  \bar S_{\rm pol} &=
\frac{r}{\lambl (\lambl + 1)} \Biggl[\frac{\fS}{\Lambl} \Bigl(\frac{6 M^{2}}{r^{2}} + (\lambl - 12) \frac{M}{r} + \lambl (\lambl - 1)\Bigr) - \frac{3 \ii \omega r}{\Lambl} \Bigl(\frac{5 M^{2}}{r^{2}} + (\lambl - 4) \frac{M}{r} - \lambl\Bigr) + \omega^{2} r^{2}\Biggr]\,\chi(\nv,\nv) \nonumber\\*
  & + \frac{2 r}{\lambl (\lambl + 1)} \Biggl[\frac{1}{\Lambl} \Bigl(\frac{18 M^{2}}{r^{2}} + (\lambl - 4) \frac{3 M}{r} + \lambl (\lambl - 1)\Bigr) + 2 \ii \omega r\Biggr]\,\chi(\kv,\nv) - \frac{6 M}{\Lambl^{2} \lambl (\lambl + 1)} \Bigl[\frac{6 M}{r} + \lambl\Bigr]\,\chi(\kv,\kv) \nonumber\\
  & - \frac{2 r}{\lambl (\lambl + 1)} \Biggl[\frac{1}{\Lambl} \Bigl(\frac{12 M^{2}}{r^{2}} + (5 \lambl - 3) \frac{M}{r} + \lambl^2\Bigr) + \ii \omega r\Biggr]\,\zeta + \frac{\fS r^{2}}{\lambl (\lambl + 1)} \Biggl[-\frac{\fS}{\Lambl} \Bigl(\frac{6 M}{r} + \lambl\Bigr) + \ii \omega r\Biggr]\,\nabla_\nv \chi(\nv,\nv) \nonumber\\*
  & - \frac{2 r}{\lambl}\,\nabla_\nv (\sigma\cdot\rhov) + \frac{r^{2}}{\lambl (\lambl + 1)} \Biggl[-\frac{2 \fS}{\Lambl} \Bigl(\frac{6 M}{r} + \lambl\Bigr) + \ii \omega r\Biggr]\,\nabla_\nv \chi(\kv,\nv) - \frac{6 M r}{\Lambl \lambl (\lambl + 1)}\,\nabla_\nv \chi(\kv,\kv)
  \,.
  \label{eq:fin_S_GR_pol}
\end{align}

\subsection{Cubic operators}

\subsubsection{The parity-even operator}

The corrections to the sources are
\begin{align}
  \delta S^{\epse}_{\rm ax} &=
\frac{\ii M \omega}{4 \lambl} \left[\frac{832 M^{5}}{r^{5}} - \frac{1072 M^{4}}{r^{4}} + \frac{40 M^{3}}{r^{3}} + \frac{20 M^{2}}{r^{2}} + \frac{10 M}{r} + 5\right]\,(s\cdot\nv) + \frac{144 M^{5}}{\lambl r^{4}} \left\{ \frac{1}{r} \left[\frac{55 M}{r} + 4 (\lambl - 5)\right] \right. \nonumber\\*
  &\qquad \left. - 4 \ii \omega \vphantom{\frac{1}{1}}\right\}\,(s\cdot\kv) 
  - \frac{M}{4 \lambl} \left[\frac{2912 M^{5}}{r^{5}} - \frac{1232 M^{4}}{r^{4}} - \frac{40 M^{3}}{r^{3}} - \frac{20 M^{2}}{r^{2}} - \frac{10 M}{r} - 5\right]\,\nabla_\nv (s\cdot\kv)
  \,,
  \label{eq:fin_dS_lame_ax}
\end{align}
\begin{align}
  \delta S^{\epse}_{\rm pol} &=
\frac{M}{8 \lambl (\lambl + 1)} \Biggl[\frac{1}{\Lambl^{2}} \Bigl(\frac{2529792 M^{9}}{r^{9}} + (1408 \lambl - 1983) \frac{1152 M^{8}}{r^{8}} + (730 \lambl^2 - 3445 \lambl + 1521) \frac{384 M^{7}}{r^{7}} \nonumber\\*
  &\qquad + (416 \lambl^3 - 5356 \lambl^2 + 8325 \lambl - 1296) \frac{32 M^{6}}{r^{6}} - \lambl (31 \lambl^2 - 21 \lambl + 36) \frac{192 M^{5}}{r^{5}} \nonumber\\*
  &\qquad - \lambl^2 (\lambl - 31) \frac{192 M^{4}}{r^{4}} - \frac{90 M^{3}}{r^{3}} - (\lambl - 4) \frac{45 M^{2}}{r^{2}} - \lambl (4 \lambl - 15) \frac{5 M}{r} - 5 \lambl^2 (\lambl - 1)\Bigr) - \frac{3 \ii \omega r}{\Lambl^{2}} \Bigl(\frac{147552 M^{8}}{r^{8}} \nonumber\\*
  &\qquad + (7844 \lambl - 7983) \frac{16 M^{7}}{r^{7}} + (4052 \lambl^2 - 13068 \lambl + 2637) \frac{8 M^{6}}{r^{6}} + (480 \lambl^3 - 6196 \lambl^2 + 4284 \lambl + 45) \frac{4 M^{5}}{r^{5}} \nonumber\\*
  &\qquad - (480 \lambl^3 - 1844 \lambl^2 - 60 \lambl - 45) \frac{2 M^{4}}{r^{4}} + (2 \lambl + 3)^{2} \frac{5 M^{3}}{r^{3}} + (\lambl^2 + 3 \lambl + 6) \frac{10 M^{2}}{r^{2}} + \lambl (\lambl + 7) \frac{5 M}{r} + 5 \lambl^2\Bigr) \nonumber\\
  &\qquad + \omega^{2} r^{2} \Bigl(\frac{2336 M^{5}}{r^{5}} - \frac{80 M^{4}}{r^{4}} - \frac{40 M^{3}}{r^{3}} - \frac{20 M^{2}}{r^{2}} - \frac{10 M}{r} - 5\Bigr)\Biggr]\,\chi(\nv,\nv) \nonumber\\
  & + \frac{M}{4 \Lambl^{2} \lambl (\lambl + 1)} \Biggl[-\frac{388800 M^{8}}{r^{8}} - (663 \lambl - 737) \frac{288 M^{7}}{r^{7}} - (304 \lambl^2 - 1127 \lambl + 849) \frac{48 M^{6}}{r^{6}} \nonumber\\*
  &\qquad - (308 \lambl^3 + 2536 \lambl^2 + 849 \lambl - 45) \frac{8 M^{5}}{r^{5}} - (68 \lambl^3 - 1448 \lambl^2 - 15 \lambl - 45) \frac{4 M^{4}}{r^{4}} - (\lambl - 1)(2 \lambl + 3)^{2} \frac{10 M^{3}}{r^{3}} \nonumber\\*
  &\qquad - (4 \lambl^3 + 8 \lambl^2 - 3 \lambl - 36) \frac{5 M^{2}}{r^{2}} - \lambl (2 \lambl^2 + 4 \lambl - 15) \frac{5 M}{r} - 5 \lambl^2 (\lambl - 1) + 2 \ii \omega r \Bigl(\frac{97488 M^{7}}{r^{7}} \nonumber\\*
  &\qquad + (1522 \lambl - 555) \frac{48 M^{6}}{r^{6}} + (1954 \lambl^2 - 2328 \lambl - 45) \frac{8 M^{5}}{r^{5}} + (144 \lambl^3 - 860 \lambl^2 - 60 \lambl - 45) \frac{4 M^{4}}{r^{4}} \nonumber\\*
  &\qquad - (2 \lambl + 3)^{2} \frac{10 M^{3}}{r^{3}} - (2 \lambl + 3)^{2} \frac{5 M^{2}}{r^{2}} - \lambl (\lambl + 3) \frac{10 M}{r} - 5 \lambl^2\Bigr)\Biggr]\,\chi(\kv,\nv) \nonumber\\
  & - \frac{3 M^{2}}{4 \Lambl^{2} \lambl (\lambl + 1) r} \Biggl[\frac{1}{\Lambl} \Bigl(\frac{78336 M^{7}}{r^{7}} + (276 \lambl + 67) \frac{288 M^{6}}{r^{6}} + (1316 \lambl^2 + 603 \lambl - 45) \frac{16 M^{5}}{r^{5}} \nonumber\\*
  &\qquad - (192 \lambl^3 + 58 \lambl^2 + 45 \lambl + 45) \frac{8 M^{4}}{r^{4}} - (160 \lambl^4 + 32 \lambl^3 + 10 \lambl^2 + 45 \lambl + 45) \frac{4 M^{3}}{r^{3}} - (\lambl + 3)(2 \lambl + 3) \frac{10 M^{2}}{r^{2}} \nonumber\\*
  &\qquad - \lambl (2 \lambl + 9) \frac{5 M}{r} - 5 \lambl^2\Bigr) + \frac{64 \ii M^{3} \omega}{r^{2}} \Bigl(\frac{108 M^{2}}{r^{2}} + \lambl \frac{57 M}{r} + 8 \lambl^2\Bigr)\Biggr]\,\chi(\kv,\kv) - \frac{M}{4 \lambl (\lambl + 1)} \Biggl[\frac{1}{\Lambl^{2}} \Bigl(\frac{171648 M^{8}}{r^{8}} \nonumber\\*
  &\qquad + (661 \lambl - 371) \frac{288 M^{7}}{r^{7}} + (4100 \lambl^2 - 7575 \lambl + 603) \frac{16 M^{6}}{r^{6}} + (796 \lambl^3 - 4952 \lambl^2 + 1695 \lambl - 45) \frac{8 M^{5}}{r^{5}} \nonumber\\*
  &\qquad - (740 \lambl^3 - 976 \lambl^2 + 105 \lambl + 45) \frac{4 M^{4}}{r^{4}} - (\lambl + 1)(2 \lambl + 3)^{2} \frac{10 M^{3}}{r^{3}} - (4 \lambl^3 + 16 \lambl^2 + 21 \lambl - 9) \frac{5 M^{2}}{r^{2}} \nonumber\\*
  &\qquad - \lambl (2 \lambl^2 + 8 \lambl - 3) \frac{5 M}{r} - 5 \lambl^3\Bigr) + \ii \omega r \Bigl(\frac{1472 M^{5}}{r^{5}} - \frac{80 M^{4}}{r^{4}} - \frac{40 M^{3}}{r^{3}} - \frac{20 M^{2}}{r^{2}} - \frac{10 M}{r} - 5\Bigr)\Biggr]\,\zeta \nonumber\\
  & + \frac{M r}{8 \Lambl \lambl (\lambl + 1)} \Biggl[\frac{\fS}{\Lambl} \Bigl(\frac{622080 M^{8}}{r^{8}} + (856 \lambl - 843) \frac{576 M^{7}}{r^{7}} + (1210 \lambl^2 - 3981 \lambl + 864) \frac{96 M^{6}}{r^{6}} \nonumber\\*
  &\qquad + \lambl (10 \lambl^2 - 149 \lambl + 114) \frac{576 M^{5}}{r^{5}} - \lambl^2 (15 \lambl - 71) \frac{192 M^{4}}{r^{4}} + \frac{90 M^{2}}{r^{2}} + \lambl \frac{45 M}{r} + 5 \lambl^2\Bigr) \nonumber\\
  &\qquad - \ii \omega r \Bigl(\frac{4416 M^{7}}{r^{7}} + (22 \lambl + 117) \frac{32 M^{6}}{r^{6}} + (7 \lambl - 12) \frac{288 M^{5}}{r^{5}} - \lambl \frac{1344 M^{4}}{r^{4}} + \frac{15 M}{r} + 5 \lambl\Bigr)\Biggr]\,\nabla_\nv \chi(\nv,\nv) \nonumber\\
  & + \frac{M}{4 \Lambl \lambl} \Bigl[\frac{5088 M^{6}}{r^{6}} + (130 \lambl - 201) \frac{16 M^{5}}{r^{5}} \nonumber\\*
  &\qquad - (158 \lambl - 15) \frac{8 M^{4}}{r^{4}} + (2 \lambl + 3) \frac{20 M^{3}}{r^{3}} + (2 \lambl + 3) \frac{10 M^{2}}{r^{2}} + (2 \lambl + 3) \frac{5 M}{r} + 5 \lambl\Bigr]\,\nabla_\nv (\sigma\cdot\rhov) \nonumber\\
  & + \frac{M r}{8 \Lambl \lambl (\lambl + 1)} \Biggl[\frac{2}{\Lambl} \Bigl(\frac{565632 M^{8}}{r^{8}} + (269 \lambl - 263) \frac{1728 M^{7}}{r^{7}} + (3532 \lambl^2 - 11457 \lambl + 2592) \frac{32 M^{6}}{r^{6}} \nonumber\\*
  &\qquad + \lambl (5 \lambl^2 - 73 \lambl + 57) \frac{1152 M^{5}}{r^{5}} - \lambl^2 (15 \lambl - 71) \frac{192 M^{4}}{r^{4}} + \frac{90 M^{2}}{r^{2}} + \lambl \frac{45 M}{r} + 5 \lambl^2\Bigr) \nonumber\\
  &\qquad - \ii \omega r \Bigl(\frac{16320 M^{6}}{r^{6}} + (412 \lambl - 633) \frac{16 M^{5}}{r^{5}} - (494 \lambl - 15) \frac{8 M^{4}}{r^{4}} + (2 \lambl + 3) \frac{20 M^{3}}{r^{3}} + (2 \lambl + 3) \frac{10 M^{2}}{r^{2}} \nonumber\\*
  &\qquad + (2 \lambl + 3) \frac{5 M}{r} + 5 \lambl\Bigr)\Biggr]\,\nabla_\nv \chi(\kv,\nv) + \frac{3 M^{2}}{4 \Lambl \lambl (\lambl + 1)} \Biggl[-\frac{1}{\Lambl} \Bigl(\frac{40704 M^{6}}{r^{6}} + (2252 \lambl - 879) \frac{16 M^{5}}{r^{5}} \nonumber\\*
  &\qquad + (1212 \lambl^2 - 1378 \lambl - 15) \frac{8 M^{4}}{r^{4}} + (144 \lambl^3 - 592 \lambl^2 - 10 \lambl - 15) \frac{4 M^{3}}{r^{3}} - (2 \lambl + 3) \frac{10 M^{2}}{r^{2}} \nonumber\\*
  &\qquad - (2 \lambl + 3) \frac{5 M}{r} - 5 \lambl\Bigr) + \frac{64 \ii M^{3} \omega}{r^{2}} \Bigl(\frac{18 M}{r} + 7 \lambl\Bigr)\Biggr]\,\nabla_\nv \chi(\kv,\kv) - \frac{48 \fS^{2} M^{5}}{\Lambl \lambl (\lambl + 1) r^{3}} \Bigl[\frac{18 M}{r} + 7 \lambl\Bigr]\,\nabla_\nv \zeta
  \,.
  \label{eq:fin_dS_lame_pol}
\end{align}

\subsubsection{The parity-odd operator}

The corrections to the two sources are
\begin{align}
  \delta S^{\epso}_{\rm ax} &=
-\frac{72 M^{5}}{\lambl (\lambl + 1) r} \Biggl[\frac{2 \fS}{\Lambl r^{3}} \Bigl(\frac{162 M^{3}}{r^{3}} + (61 \lambl + 108) \frac{M^{2}}{r^{2}} - (3 \lambl^2 - 34 \lambl + 78) \frac{M}{r} + 2 \lambl (3 \lambl - 10)\Bigr) \nonumber\\*
  &\qquad + \frac{2 \ii \omega}{\Lambl r^{2}} \Bigl(\frac{333 M^{3}}{r^{3}} + (127 \lambl - 282) \frac{M^{2}}{r^{2}} + (8 \lambl^2 - 98 \lambl + 57) \frac{M}{r} - \lambl (4 \lambl - 17)\Bigr) + \frac{\omega^{2}}{r} \Bigl(\frac{11 M}{r} - 6\Bigr) \nonumber\\
  &\qquad + \ii \omega^{3}\Biggr]\,\chi(\nv,\nv) + \frac{144 M^{5}}{\lambl (\lambl + 1) r^{2}} \Biggl[\frac{2}{\Lambl r^{2}} \Bigl(\frac{144 M^{3}}{r^{3}} + (17 \lambl - 80) \frac{3 M^{2}}{r^{2}} + (9 \lambl^2 - 74 \lambl + 78) \frac{M}{r} - 2 \lambl (3 \lambl - 10)\Bigr) \nonumber\\
  &\qquad + \frac{\ii \omega}{r} \Bigl(\frac{52 M}{r} + 3 (\lambl - 5)\Bigr) + 6 \omega^{2}\Biggr]\,\chi(\kv,\nv) \nonumber\\
  & + \frac{288 M^{5}}{\Lambl \lambl (\lambl + 1) r^{3}} \Biggl[-\frac{1}{\Lambl r} \Bigl(\frac{261 M^{3}}{r^{3}} + (38 \lambl - 39) \frac{3 M^{2}}{r^{2}} + \lambl (8 \lambl - 51) \frac{M}{r} - \lambl^2 (\lambl + 5)\Bigr) + \ii \omega \Bigl(\frac{6 M}{r} + \lambl\Bigr)\Biggr]\,\chi(\kv,\kv) \nonumber\\
  & + \frac{144 M^{5}}{(\lambl + 1) r^{2}} \Biggl[-\frac{2}{\Lambl \lambl r^{2}} \Bigl(\frac{192 M^{3}}{r^{3}} + (101 \lambl - 159) \frac{M^{2}}{r^{2}} + (5 \lambl^2 - 22 \lambl + 11) \frac{3 M}{r} - \lambl (7 \lambl - 9)\Bigr) + \frac{\ii \omega}{r} - \frac{\omega^{2}}{\lambl}\Biggr]\,\zeta \nonumber\\
  & - \frac{72 \fS M^{5}}{\lambl (\lambl + 1) r^{2}} \Biggl[\frac{2 \fS}{\Lambl r} \Bigl(\frac{153 M^{2}}{r^{2}} + (28 \lambl - 33) \frac{2 M}{r} + \lambl (3 \lambl - 20)\Bigr) + \ii \omega \Bigl(\frac{15 M}{r} - 8\Bigr)\Biggr]\,\nabla_\nv \chi(\nv,\nv) \nonumber\\
  & - \frac{144 M^{5}}{\lambl r^{3}} \Biggl[\frac{2 \fS}{r} + \ii \omega\Biggr]\,\nabla_\nv (\sigma\cdot\rhov) + \frac{72 M^{5}}{\lambl (\lambl + 1) r} \Biggl[-\frac{4 \fS}{\Lambl r^{2}} \Bigl(\frac{153 M^{2}}{r^{2}} + (28 \lambl - 33) \frac{2 M}{r} + \lambl (3 \lambl - 20)\Bigr) \nonumber\\
  &\qquad + \frac{20 \ii \fS \omega}{r} - \omega^{2}\Biggr]\,\nabla_\nv \chi(\kv,\nv) + \frac{288 M^{5}}{\lambl (\lambl + 1) r^{2}} \Biggl[-\frac{1}{\Lambl r} \Bigl(\frac{75 M^{2}}{r^{2}} + (29 \lambl - 33) \frac{M}{r} + 2 \lambl (\lambl - 5)\Bigr) + 3 \ii \omega\Biggr]\,\nabla_\nv \chi(\kv,\kv) \nonumber\\*
  & + \frac{144 \fS M^{5}}{\lambl (\lambl + 1) r^{2}} \Biggl[\frac{1}{r} \Bigl(\frac{4 M}{r} - (\lambl + 3)\Bigr) - \ii \omega\Biggr]\,\nabla_\nv \zeta
  \,,
  \label{eq:fin_dS_lamo_ax}
\end{align}
\begin{align}
  \delta S^{\epso}_{\rm pol} &=
\frac{144 M^{5} \omega}{\lambl r^{3}} \Biggl[\frac{2 \ii}{\Lambl r} \Bigl(\frac{9 M^{2}}{r^{2}} - (\lambl + 3) \frac{M}{r} + \lambl\Bigr) + \omega\Biggr]\,(s\cdot\nv) \nonumber\\*
  & - \frac{288 M^{5}}{\lambl r^{4}} \Biggl[\frac{1}{\Lambl^{2} r} \Bigl(\frac{108 M^{3}}{r^{3}} + (11 \lambl - 2) \frac{9 M^{2}}{r^{2}} + \lambl (13 \lambl - 9) \frac{2 M}{r} + \lambl^2 (\lambl - 5)\Bigr) + \ii \omega\Biggr]\,(s\cdot\kv) \nonumber\\*
  & + \frac{144 \ii \fS M^{5} \omega}{\lambl r^{3}}\,\nabla_\nv (s\cdot\nv) + \frac{144 M^{5}}{r^{3}} \Biggl[\frac{4 \fS}{\Lambl r} + \frac{\ii \omega}{\lambl}\Biggr]\,\nabla_\nv (s\cdot\kv)
  \,.
  \label{eq:fin_dS_lamo_pol}
\end{align}
The polar master function is transformed with
\begin{equation}
  \Sigma_{\rm pol} =
-\frac{96 M^5}{\Lambl r^3}\,(s\cdot\kv)
  \,.
  \label{eq:final_map_lamo_pol}
\end{equation}

\subsection{Quartic operators}

\subsubsection{The operator \texorpdfstring{$\Cinv^{2}$}{C\texttwosuperior}}
For the operator $\Cinv^{2}$, the corrections to the sources are
\begin{align}
  \delta S^{\epsone}_{\rm ax} &=
-\frac{\ii M \omega}{2 \lambl} \Bigl[\frac{69888 M^{8}}{r^{8}} - \frac{32896 M^{7}}{r^{7}} - \frac{320 M^{6}}{r^{6}} - \frac{160 M^{5}}{r^{5}} - \frac{80 M^{4}}{r^{4}} - \frac{40 M^{3}}{r^{3}} - \frac{20 M^{2}}{r^{2}} - \frac{10 M}{r} - 5\Bigr]\,(s\cdot\nv) \nonumber\\*
  & + \frac{4608 M^{8}}{\lambl r^{7}} \Biggl[-\frac{2}{r} \Bigl(\frac{71 M}{r} - 28\Bigr) + 7 \ii \omega\Biggr]\,(s\cdot\kv) + \frac{M}{2 \lambl} \Bigl[\frac{66304 M^{8}}{r^{8}} \nonumber\\*
  &\qquad - \frac{31616 M^{7}}{r^{7}} + \frac{320 M^{6}}{r^{6}} + \frac{160 M^{5}}{r^{5}} + \frac{80 M^{4}}{r^{4}} + \frac{40 M^{3}}{r^{3}} + \frac{20 M^{2}}{r^{2}} + \frac{10 M}{r} + 5\Bigr]\,\nabla_\nv (s\cdot\kv)
  \,,
  \label{eq:fin_dS_eps1_ax}
\end{align}
\begin{align}
  \delta S^{\epsone}_{\rm pol} &=
\frac{M}{4 \lambl (\lambl + 1)} \Biggl[-\frac{1}{\Lambl^{2}} \Bigl(\frac{33103872 M^{12}}{r^{12}} + (7589 \lambl - 14511) \frac{3072 M^{11}}{r^{11}} + (4841 \lambl^2 - 27696 \lambl + 18288) \frac{1024 M^{10}}{r^{10}} \nonumber\\*
  &\qquad + (672 \lambl^3 - 10177 \lambl^2 + 20145 \lambl - 4536) \frac{512 M^{9}}{r^{9}} - \lambl (24 \lambl^3 + 725 \lambl^2 - 2735 \lambl + 1890) \frac{512 M^{8}}{r^{8}} \nonumber\\*
  &\qquad + \lambl^2 (\lambl^2 + 16 \lambl - 3) \frac{6144 M^{7}}{r^{7}} + \frac{90 M^{3}}{r^{3}} + (\lambl - 4) \frac{45 M^{2}}{r^{2}} + \lambl (4 \lambl - 15) \frac{5 M}{r} + 5 \lambl^2 (\lambl - 1)\Bigr) \nonumber\\
  &\qquad + \frac{3 \ii \omega r}{\Lambl^{2}} \Bigl(\frac{1936128 M^{11}}{r^{11}} + (12484 \lambl - 12165) \frac{128 M^{10}}{r^{10}} + (5132 \lambl^2 - 20676 \lambl + 5139) \frac{64 M^{9}}{r^{9}} \nonumber\\*
  &\qquad - (8740 \lambl^2 - 8868 \lambl + 45) \frac{32 M^{8}}{r^{8}} + (764 \lambl^2 - 12 \lambl - 9) \frac{80 M^{7}}{r^{7}} - (2 \lambl + 3)^{2} \frac{40 M^{6}}{r^{6}} \nonumber\\*
  &\qquad - (2 \lambl + 3)^{2} \frac{20 M^{5}}{r^{5}} - (2 \lambl + 3)^{2} \frac{10 M^{4}}{r^{4}} - (2 \lambl + 3)^{2} \frac{5 M^{3}}{r^{3}} - (\lambl^2 + 3 \lambl + 6) \frac{10 M^{2}}{r^{2}} - \lambl (\lambl + 7) \frac{5 M}{r} - 5 \lambl^2\Bigr) \nonumber\\
  &\qquad + \omega^{2} r^{2} \Bigl(\frac{12544 M^{8}}{r^{8}} - \frac{640 M^{7}}{r^{7}} - \frac{320 M^{6}}{r^{6}} - \frac{160 M^{5}}{r^{5}} - \frac{80 M^{4}}{r^{4}} - \frac{40 M^{3}}{r^{3}} - \frac{20 M^{2}}{r^{2}} - \frac{10 M}{r} - 5\Bigr)\Biggr]\,\chi(\nv,\nv) \nonumber\\
  & + \frac{M}{2 \lambl (\lambl + 1)} \Biggl[\frac{1}{\Lambl^{2}} \Bigl(\frac{18372096 M^{11}}{r^{11}} + (4825 \lambl - 6107) \frac{2304 M^{10}}{r^{10}} + (5240 \lambl^2 - 19943 \lambl + 6063) \frac{384 M^{9}}{r^{9}} \nonumber\\*
  &\qquad + (2420 \lambl^3 - 17312 \lambl^2 + 15135 \lambl + 45) \frac{64 M^{8}}{r^{8}} - (192 \lambl^4 + 3092 \lambl^3 - 536 \lambl^2 - 15 \lambl - 45) \frac{32 M^{7}}{r^{7}} \nonumber\\*
  &\qquad - (\lambl - 1)(2 \lambl + 3)^{2} \frac{80 M^{6}}{r^{6}} - (\lambl - 1)(2 \lambl + 3)^{2} \frac{40 M^{5}}{r^{5}} - (\lambl - 1)(2 \lambl + 3)^{2} \frac{20 M^{4}}{r^{4}} \nonumber\\*
  &\qquad - (\lambl - 1)(2 \lambl + 3)^{2} \frac{10 M^{3}}{r^{3}} - (4 \lambl^3 + 8 \lambl^2 - 3 \lambl - 36) \frac{5 M^{2}}{r^{2}} - \lambl (2 \lambl^2 + 4 \lambl - 15) \frac{5 M}{r} - 5 \lambl^2 (\lambl - 1)\Bigr) \nonumber\\
  &\qquad - 2 \ii \omega r \Bigl(\frac{98304 M^{8}}{r^{8}} - \frac{50048 M^{7}}{r^{7}} + \frac{320 M^{6}}{r^{6}} + \frac{160 M^{5}}{r^{5}} + \frac{80 M^{4}}{r^{4}} + \frac{40 M^{3}}{r^{3}} + \frac{20 M^{2}}{r^{2}} + \frac{10 M}{r} + 5\Bigr)\Biggr]\,\chi(\kv,\nv) \nonumber\\
  & + \frac{3 M^{2}}{2 \Lambl \lambl (\lambl + 1) r} \Biggl[-\frac{1}{\Lambl^{2}} \Bigl(\frac{4529664 M^{10}}{r^{10}} + (1695 \lambl - 509) \frac{2304 M^{9}}{r^{9}} + (3338 \lambl^2 - 2283 \lambl - 15) \frac{384 M^{8}}{r^{8}} \nonumber\\*
  &\qquad + (3336 \lambl^3 - 3466 \lambl^2 - 45 \lambl - 45) \frac{64 M^{7}}{r^{7}} + (432 \lambl^4 - 816 \lambl^3 - 10 \lambl^2 - 45 \lambl - 45) \frac{32 M^{6}}{r^{6}} \nonumber\\*
  &\qquad - (\lambl + 3)(2 \lambl + 3) \frac{80 M^{5}}{r^{5}} - (\lambl + 3)(2 \lambl + 3) \frac{40 M^{4}}{r^{4}} - (\lambl + 3)(2 \lambl + 3) \frac{20 M^{3}}{r^{3}} \nonumber\\*
  &\qquad - (\lambl + 3)(2 \lambl + 3) \frac{10 M^{2}}{r^{2}} - \lambl (2 \lambl + 9) \frac{5 M}{r} - 5 \lambl^2\Bigr) + \frac{4608 \ii M^{6} \omega}{r^{5}} \Bigl(\frac{10 M}{r} + \lambl\Bigr)\Biggr]\,\chi(\kv,\kv) \nonumber\\
  & - \frac{M}{2 \lambl (\lambl + 1)} \Biggl[\frac{1}{\Lambl^{2}} \Bigl(\frac{1714176 M^{11}}{r^{11}} + (323 \lambl - 981) \frac{768 M^{10}}{r^{10}} - (452 \lambl^2 - 777 \lambl + 231) \frac{384 M^{9}}{r^{9}} \nonumber\\*
  &\qquad - (316 \lambl^3 - 3232 \lambl^2 + 3993 \lambl + 45) \frac{64 M^{8}}{r^{8}} - (96 \lambl^4 + 116 \lambl^3 + 2672 \lambl^2 + 105 \lambl + 45) \frac{32 M^{7}}{r^{7}} \nonumber\\*
  &\qquad - (\lambl + 1)(2 \lambl + 3)^{2} \frac{80 M^{6}}{r^{6}} - (\lambl + 1)(2 \lambl + 3)^{2} \frac{40 M^{5}}{r^{5}} - (\lambl + 1)(2 \lambl + 3)^{2} \frac{20 M^{4}}{r^{4}} \nonumber\\*
  &\qquad - (\lambl + 1)(2 \lambl + 3)^{2} \frac{10 M^{3}}{r^{3}} - (4 \lambl^3 + 16 \lambl^2 + 21 \lambl - 9) \frac{5 M^{2}}{r^{2}} - \lambl (2 \lambl^2 + 8 \lambl - 3) \frac{5 M}{r} - 5 \lambl^3\Bigr) \nonumber\\
  &\qquad + \ii \omega r \Bigl(\frac{5376 M^{8}}{r^{8}} - \frac{640 M^{7}}{r^{7}} - \frac{320 M^{6}}{r^{6}} - \frac{160 M^{5}}{r^{5}} - \frac{80 M^{4}}{r^{4}} - \frac{40 M^{3}}{r^{3}} - \frac{20 M^{2}}{r^{2}} - \frac{10 M}{r} - 5\Bigr)\Biggr]\,\zeta \nonumber\\
  & - \frac{M r}{4 \lambl (\lambl + 1)} \Biggl[\frac{\fS}{\Lambl^{2}} \Bigl(\frac{2810880 M^{11}}{r^{11}} + (1859 \lambl - 2382) \frac{1536 M^{10}}{r^{10}} + (1313 \lambl^2 - 6501 \lambl + 2268) \frac{512 M^{9}}{r^{9}} \nonumber\\*
  &\qquad - \lambl (1441 \lambl - 1890) \frac{512 M^{8}}{r^{8}} + \lambl^2 \frac{202752 M^{7}}{r^{7}} - \frac{90 M^{2}}{r^{2}} - \lambl \frac{45 M}{r} - 5 \lambl^2\Bigr) + \ii \omega r \Bigl(\frac{81920 M^{9}}{r^{9}} \nonumber\\*
  &\qquad - \frac{61952 M^{8}}{r^{8}} + \frac{9216 M^{7}}{r^{7}} + 5\Bigr)\Biggr]\,\nabla_\nv \chi(\nv,\nv) - \frac{M}{2 \lambl} \Bigl[\frac{16640 M^{8}}{r^{8}} - \frac{9856 M^{7}}{r^{7}} - \frac{320 M^{6}}{r^{6}} - \frac{160 M^{5}}{r^{5}} - \frac{80 M^{4}}{r^{4}} \nonumber\\*
  &\qquad - \frac{40 M^{3}}{r^{3}} - \frac{20 M^{2}}{r^{2}} - \frac{10 M}{r} - 5\Bigr]\,\nabla_\nv (\sigma\cdot\rhov) + \frac{M r}{4 \lambl (\lambl + 1)} \Biggl[-\frac{2}{\Lambl^{2}} \Bigl(\frac{3428352 M^{11}}{r^{11}} + (1030 \lambl - 1299) \frac{3072 M^{10}}{r^{10}} \nonumber\\*
  &\qquad + (460 \lambl^2 - 2275 \lambl + 756) \frac{1536 M^{9}}{r^{9}} - \lambl (211 \lambl - 270) \frac{3584 M^{8}}{r^{8}} + \lambl^2 \frac{202752 M^{7}}{r^{7}} - \frac{90 M^{2}}{r^{2}} - \lambl \frac{45 M}{r} - 5 \lambl^2\Bigr) \nonumber\\
  &\qquad + \ii \omega r \Bigl(\frac{60672 M^{8}}{r^{8}} - \frac{28288 M^{7}}{r^{7}} - \frac{320 M^{6}}{r^{6}} - \frac{160 M^{5}}{r^{5}} - \frac{80 M^{4}}{r^{4}} - \frac{40 M^{3}}{r^{3}} - \frac{20 M^{2}}{r^{2}} - \frac{10 M}{r} - 5\Bigr)\Biggr]\,\nabla_\nv \chi(\kv,\nv) \nonumber\\
  & + \frac{3 M^{2}}{2 \lambl (\lambl + 1)} \Biggl[\frac{1}{\Lambl^{2}} \Bigl(\frac{323328 M^{9}}{r^{9}} + (730 \lambl - 499) \frac{384 M^{8}}{r^{8}} + (984 \lambl^2 - 2510 \lambl + 15) \frac{64 M^{7}}{r^{7}} \nonumber\\*
  &\qquad - (1104 \lambl^2 - 10 \lambl - 15) \frac{32 M^{6}}{r^{6}} + (2 \lambl + 3) \frac{80 M^{5}}{r^{5}} + (2 \lambl + 3) \frac{40 M^{4}}{r^{4}} + (2 \lambl + 3) \frac{20 M^{3}}{r^{3}} \nonumber\\*
  &\qquad + (2 \lambl + 3) \frac{10 M^{2}}{r^{2}} + (2 \lambl + 3) \frac{5 M}{r} + 5 \lambl\Bigr) - \frac{3072 \ii M^{6} \omega}{r^{5}}\Biggr]\,\nabla_\nv \chi(\kv,\kv) + \frac{4608 \fS^{2} M^{8}}{\lambl (\lambl + 1) r^{6}}\,\nabla_\nv \zeta
  \,.
  \label{eq:fin_dS_eps1_pol}
\end{align}

\subsubsection{The operator \texorpdfstring{$\Ctinv^{2}$}{\~{C}\texttwosuperior}}
For the operator $\Ctinv^{2}$, $\Sigma_{\rm ax} = 0$ and
$\delta S^{\epstwo}_{\rm ax} = 0$.

\subsubsection{The operator \texorpdfstring{$\Cinv\Ctinv$}{C\~{C}}}
For the operator $\Cinv\Ctinv$, the corrections to the two sources are
\begin{align}
  \delta S^{\epsthree}_{\rm ax} &=
\frac{384 M^{8}}{\lambl (\lambl + 1) r^{4}} \Biggl[\frac{\fS}{\Lambl r^{3}} \Bigl(\frac{2970 M^{3}}{r^{3}} + (365 \lambl + 126) \frac{3 M^{2}}{r^{2}} - (3 \lambl^2 + 5 \lambl + 88) \frac{9 M}{r} - \lambl (2 \lambl^2 - 13 \lambl + 201)\Bigr) \nonumber\\*
  &\qquad + \frac{3 \ii \omega}{\Lambl r^{2}} \Bigl(\frac{1674 M^{3}}{r^{3}} + (137 \lambl - 375) \frac{4 M^{2}}{r^{2}} + (6 \lambl^2 - 481 \lambl + 330) \frac{M}{r} - \lambl (3 \lambl - 103)\Bigr) \nonumber\\
  &\qquad + \frac{3 \omega^{2}}{r} \Bigl(\frac{23 M}{r} - 12\Bigr) + 3 \ii \omega^{3}\Biggr]\,\chi(\nv,\nv) \nonumber\\
  & - \frac{768 M^{8}}{\lambl (\lambl + 1) r^{5}} \Biggl[\frac{1}{\Lambl r^{2}} \Bigl(\frac{918 M^{3}}{r^{3}} + (15 \lambl - 238) \frac{9 M^{2}}{r^{2}} + (11 \lambl^2 - 167 \lambl + 264) \frac{3 M}{r} + \lambl (2 \lambl^2 - 13 \lambl + 201)\Bigr) \nonumber\\
  &\qquad + \frac{3 \ii \omega}{r} \Bigl(\frac{136 M}{r} + (\lambl - 51)\Bigr) + 36 \omega^{2}\Biggr]\,\chi(\kv,\nv) + \frac{1152 M^{8}}{\Lambl \lambl (\lambl + 1) r^{6}} \Biggl[\frac{1}{\Lambl r} \Bigl(\frac{1692 M^{3}}{r^{3}} + (167 \lambl - 264) \frac{3 M^{2}}{r^{2}} \nonumber\\*
  &\qquad - \lambl (17 \lambl + 138) \frac{2 M}{r} - \lambl^2 (9 \lambl + 11)\Bigr) - \ii \omega \Bigl(\frac{24 M}{r} + \lambl\Bigr)\Biggr]\,\chi(\kv,\kv) + \frac{768 M^{8}}{(\lambl + 1) r^{5}} \Biggl[\frac{1}{\Lambl \lambl r^{2}} \Bigl(\frac{2772 M^{3}}{r^{3}} \nonumber\\*
  &\qquad + (94 \lambl - 201) \frac{12 M^{2}}{r^{2}} + (33 \lambl^2 - 284 \lambl + 174) \frac{3 M}{r} + \lambl (\lambl^2 - 44 \lambl + 153)\Bigr) - \frac{3 \ii \omega}{r} + \frac{3 \omega^{2}}{\lambl}\Biggr]\,\zeta \nonumber\\
  & + \frac{1152 \fS M^{8}}{\lambl (\lambl + 1) r^{5}} \Biggl[\frac{\fS}{\Lambl r} \Bigl(\frac{648 M^{2}}{r^{2}} + (205 \lambl - 294) \frac{M}{r} + \lambl (\lambl - 91)\Bigr) + \ii \omega \Bigl(\frac{27 M}{r} - 14\Bigr)\Biggr]\,\nabla_\nv \chi(\nv,\nv) \nonumber\\
  & + \frac{2304 M^{8}}{\lambl r^{6}} \Biggl[\frac{2 \fS}{r} + \ii \omega\Biggr]\,\nabla_\nv (\sigma\cdot\rhov) + \frac{1152 M^{8}}{\lambl (\lambl + 1) r^{4}} \Biggl[\frac{2 \fS}{\Lambl r^{2}} \Bigl(\frac{648 M^{2}}{r^{2}} + (205 \lambl - 294) \frac{M}{r} + \lambl (\lambl - 91)\Bigr) - \frac{32 \ii \fS \omega}{r} \nonumber\\
  &\qquad + \omega^{2}\Biggr]\,\nabla_\nv \chi(\kv,\nv) + \frac{1152 M^{8}}{\lambl (\lambl + 1) r^{5}} \Biggl[\frac{1}{\Lambl r} \Bigl(\frac{642 M^{2}}{r^{2}} + (103 \lambl - 147) \frac{2 M}{r} + \lambl (2 \lambl - 91)\Bigr) - 18 \ii \omega\Biggr]\,\nabla_\nv \chi(\kv,\kv) \nonumber\\*
  & + \frac{2304 \fS M^{8}}{\lambl (\lambl + 1) r^{5}} \Biggl[-\frac{1}{r} \Bigl(\frac{4 M}{r} - (\lambl + 3)\Bigr) + \ii \omega\Biggr]\,\nabla_\nv \zeta
  \,,
  \label{eq:fin_dS_eps3_ax}
\end{align}
\begin{align}
  \delta S^{\epsthree}_{\rm pol} &=
-\frac{768 M^{8} \omega}{\Lambl \lambl r^{6}} \Biggl[\frac{\ii}{\Lambl r} \Bigl(\frac{324 M^{3}}{r^{3}} + (113 \lambl - 45) \frac{3 M^{2}}{r^{2}} + \lambl (26 \lambl - 51) \frac{3 M}{r} - \lambl^2 (\lambl + 38)\Bigr) + \omega \Bigl(\frac{9 M}{r} + 4 \lambl\Bigr)\Biggr]\,(s\cdot\nv) \nonumber\\*
  & + \frac{768 M^{8}}{\Lambl^{2} \lambl r^{7}} \Biggl[\frac{1}{r} \Bigl(\frac{567 M^{3}}{r^{3}} + (10 \lambl - 7) \frac{27 M^{2}}{r^{2}} - \lambl (\lambl + 33) \frac{3 M}{r} - 8 \lambl^2 (\lambl + 1)\Bigr) \nonumber\\
  &\qquad + 3 \ii \omega \Bigl(\frac{45 M^{2}}{r^{2}} + \lambl \frac{40 M}{r} + 9 \lambl^2\Bigr)\Biggr]\,(s\cdot\kv) \nonumber\\*
  & - \frac{768 \ii \fS M^{8} \omega}{\Lambl \lambl r^{6}} \Bigl[\frac{9 M}{r} + 4 \lambl\Bigr]\,\nabla_\nv (s\cdot\nv) - \frac{768 M^{8}}{\Lambl r^{6}} \Biggl[\frac{1}{r} \Bigl(\frac{19 M}{r} - (\lambl + 11)\Bigr) + \frac{\ii \omega}{\lambl} \Bigl(\frac{9 M}{r} + 4 \lambl\Bigr)\Biggr]\,\nabla_\nv (s\cdot\kv)
  \,.
  \label{eq:fin_dS_eps3_pol}
\end{align}
The polar master function is transformed with
\begin{equation}
  \Sigma_{\rm pol} =
-\frac{768 M^8}{\Lambl r^6}\,(s\cdot\kv)
  \,.
  \label{eq:final_map_eps3_pol}
\end{equation}

\clearpage
\twocolumngrid

\bibliography{references}

@unpublished{Tambalo:2027prep,
   author  = "Tambalo, Giovanni and Silva, Hector O. and Glampedakis, Kostas and Yagi, Kent",
   year    = "in preparation",
}

@article{Allahyari:2025bvf,
    author = "Allahyari, Alireza and Ma, Liang and Mukohyama, Shinji and Pang, Yi",
    title = "{Constraining cubic curvature corrections to general relativity with quasi-periodic oscillations}",
    eprint = "2506.22548",
    archivePrefix = "arXiv",
    primaryClass = "gr-qc",
    reportNumber = "YITP-25-92, IPMU25-0031",
    doi = "10.1088/1475-7516/2025/11/011",
    journal = "JCAP",
    volume = "11",
    pages = "011",
    year = "2025"
}

@article{Cano:2019ore,
    author = "Cano, Pablo A. and Ruip{\'e}rez, Alejandro",
    title = "{Leading higher-derivative corrections to Kerr geometry}",
    eprint = "1901.01315",
    archivePrefix = "arXiv",
    primaryClass = "gr-qc",
    reportNumber = "IFT-UAM/CSIC-19-2",
    doi = "10.1007/JHEP05(2019)189",
    journal = "JHEP",
    volume = "05",
    pages = "189",
    year = "2019",
    note = "[Erratum: JHEP 03, 187 (2020)]"
}

@article{Cano:2021myl,
    author = "Cano, Pablo A. and Fransen, Kwinten and Hertog, Thomas and Maenaut, Simon",
    title = "{Gravitational ringing of rotating black holes in higher-derivative gravity}",
    eprint = "2110.11378",
    archivePrefix = "arXiv",
    primaryClass = "gr-qc",
    doi = "10.1103/PhysRevD.105.024064",
    journal = "Phys. Rev. D",
    volume = "105",
    number = "2",
    pages = "024064",
    year = "2022"
}

@article{Cano:2023jbk,
    author = "Cano, Pablo A. and Fransen, Kwinten and Hertog, Thomas and Maenaut, Simon",
    title = "{Quasinormal modes of rotating black holes in higher-derivative gravity}",
    eprint = "2307.07431",
    archivePrefix = "arXiv",
    primaryClass = "gr-qc",
    doi = "10.1103/PhysRevD.108.124032",
    journal = "Phys. Rev. D",
    volume = "108",
    number = "12",
    pages = "124032",
    year = "2023"
}

@article{Cano:2023tmv,
    author = "Cano, Pablo A. and Fransen, Kwinten and Hertog, Thomas and Maenaut, Simon",
    title = "{Universal Teukolsky equations and black hole perturbations in higher-derivative gravity}",
    eprint = "2304.02663",
    archivePrefix = "arXiv",
    primaryClass = "gr-qc",
    doi = "10.1103/PhysRevD.108.024040",
    journal = "Phys. Rev. D",
    volume = "108",
    number = "2",
    pages = "024040",
    year = "2023"
}

@article{Cano:2026hlv,
    author = "Cano, Pablo A. and Fucito, Francesco and Morales, Jose F. and Ruip{\'e}rez, Alejandro",
    title = "{Gravitational waveforms from binaries in higher-derivative gravity}",
    eprint = "2606.07070",
    archivePrefix = "arXiv",
    primaryClass = "gr-qc",
    doi = "10.1103/c6w8-zxbt",
    journal = "Phys. Rev. D",
    volume = "114",
    number = "10",
    pages = "104048",
    year = "2026"
}

@article{Cardoso:2018ptl,
    author = "Cardoso, Vitor and Kimura, Masashi and Maselli, Andrea and Senatore, Leonardo",
    title = "{Black Holes in an Effective Field Theory Extension of General Relativity}",
    eprint = "1808.08962",
    archivePrefix = "arXiv",
    primaryClass = "gr-qc",
    doi = "10.1103/PhysRevLett.121.251105",
    journal = "Phys. Rev. Lett.",
    volume = "121",
    number = "25",
    pages = "251105",
    year = "2018",
    note = "[Erratum: Phys.Rev.Lett. 131, 109903 (2023)]"
}

@article{Chandrasekhar:1975zza,
    author = "Chandrasekhar, S. and Detweiler, Steven L.",
    title = "{The quasi-normal modes of the Schwarzschild black hole}",
    doi = "10.1098/rspa.1975.0112",
    journal = "Proc. Roy. Soc. Lond. A",
    volume = "344",
    pages = "441--452",
    year = "1975"
}

@article{Creminelli:2005qk,
    author = "Creminelli, Paolo and Nicolis, Alberto and Papucci, Michele and Trincherini, Enrico",
    title = "{Ghosts in massive gravity}",
    eprint = "hep-th/0505147",
    archivePrefix = "arXiv",
    reportNumber = "HUTP-05-A0020, HD-THEP-05-09, UCB-PTH-05-14, LBNL-57558",
    doi = "10.1088/1126-6708/2005/09/003",
    journal = "JHEP",
    volume = "09",
    pages = "003",
    year = "2005"
}

@article{Cunningham:1978zfa,
    author = "Cunningham, C. T. and Price, R. H. and Moncrief, V.",
    title = "{Radiation from collapsing relativistic stars. I - Linearized odd-parity radiation}",
    doi = "10.1086/156413",
    journal = "Astrophys. J.",
    volume = "224",
    pages = "643",
    year = "1978"
}

@article{deRham:2020ejn,
    author = "de Rham, Claudia and Francfort, J{\'e}r{\'e}mie and Zhang, Jun",
    title = "{Black Hole Gravitational Waves in the Effective Field Theory of Gravity}",
    eprint = "2005.13923",
    archivePrefix = "arXiv",
    primaryClass = "hep-th",
    reportNumber = "Imperial/TP/2020/CdR/02",
    doi = "10.1103/PhysRevD.102.024079",
    journal = "Phys. Rev. D",
    volume = "102",
    number = "2",
    pages = "024079",
    year = "2020"
}

@article{Endlich:2017tqa,
    author = "Endlich, Solomon and Gorbenko, Victor and Huang, Junwu and Senatore, Leonardo",
    title = "{An effective formalism for testing extensions to General Relativity with gravitational waves}",
    eprint = "1704.01590",
    archivePrefix = "arXiv",
    primaryClass = "gr-qc",
    doi = "10.1007/JHEP09(2017)122",
    journal = "JHEP",
    volume = "09",
    pages = "122",
    year = "2017"
}

@article{Hui:2020xxx,
    author = "Hui, Lam and Joyce, Austin and Penco, Riccardo and Santoni, Luca and Solomon, Adam R.",
    title = "{Static response and Love numbers of Schwarzschild black holes}",
    eprint = "2010.00593",
    archivePrefix = "arXiv",
    primaryClass = "hep-th",
    doi = "10.1088/1475-7516/2021/04/052",
    journal = "JCAP",
    volume = "04",
    pages = "052",
    year = "2021"
}

@article{Liu:2024atc,
    author = "Liu, Haoyang and Yunes, Nicol{\'a}s",
    title = "{Robust and improved constraints on higher-curvature gravitational effective-field-theory with the GW170608 event}",
    eprint = "2407.08929",
    archivePrefix = "arXiv",
    primaryClass = "gr-qc",
    doi = "10.1103/PhysRevD.111.084049",
    journal = "Phys. Rev. D",
    volume = "111",
    number = "8",
    pages = "084049",
    year = "2025"
}

@article{Maenaut:2024oci,
    author = "Maenaut, Simon and Carullo, Gregorio and Cano, Pablo A. and Liu, Anna and Cardoso, Vitor and Hertog, Thomas and Li, Tjonnie G. F.",
    title = "{Ringdown analysis of rotating black holes in effective field theory extensions of general relativity}",
    eprint = "2411.17893",
    archivePrefix = "arXiv",
    primaryClass = "gr-qc",
    reportNumber = "LIGO-P2400551",
    doi = "10.1103/k3hv-cqfn",
    journal = "Phys. Rev. D",
    volume = "113",
    number = "4",
    pages = "044039",
    year = "2026"
}

@article{Martel:2005ir,
    author = "Martel, Karl and Poisson, Eric",
    title = "{Gravitational perturbations of the Schwarzschild spacetime: A Practical covariant and gauge-invariant formalism}",
    eprint = "gr-qc/0502028",
    archivePrefix = "arXiv",
    doi = "10.1103/PhysRevD.71.104003",
    journal = "Phys. Rev. D",
    volume = "71",
    pages = "104003",
    year = "2005"
}

@article{Moncrief:1974am,
    author = "Moncrief, V.",
    title = "{Gravitational perturbations of spherically symmetric systems. I. The exterior problem.}",
    doi = "10.1016/0003-4916(74)90173-0",
    journal = "Annals Phys.",
    volume = "88",
    pages = "323--342",
    year = "1974"
}

@article{Nagar:2005ea,
    author = "Nagar, Alessandro and Rezzolla, Luciano",
    title = "{Gauge-invariant non-spherical metric perturbations of Schwarzschild black-hole spacetimes}",
    eprint = "gr-qc/0502064",
    archivePrefix = "arXiv",
    doi = "10.1088/0264-9381/22/16/R01",
    journal = "Class. Quant. Grav.",
    volume = "22",
    pages = "R167",
    year = "2005",
    note = "[Erratum: Class.Quant.Grav. 23, 4297 (2006)]"
}

@article{Poisson:1996ya,
    author = "Poisson, Eric",
    title = "{Gravitational radiation from infall into a black hole: Regularization of the Teukolsky equation}",
    eprint = "gr-qc/9606078",
    archivePrefix = "arXiv",
    doi = "10.1103/PhysRevD.55.639",
    journal = "Phys. Rev. D",
    volume = "55",
    pages = "639--649",
    year = "1997"
}

@article{Regge:1957td,
    author = "Regge, Tullio and Wheeler, John A.",
    title = "{Stability of a Schwarzschild singularity}",
    doi = "10.1103/PhysRev.108.1063",
    journal = "Phys. Rev.",
    volume = "108",
    pages = "1063--1069",
    year = "1957"
}

@article{Ripley:2017kqg,
    author = "Ripley, Justin L. and Yagi, Kent",
    title = "{Black hole perturbation under a 2 + 2 decomposition in the action}",
    eprint = "1705.03068",
    archivePrefix = "arXiv",
    primaryClass = "gr-qc",
    doi = "10.1103/PhysRevD.97.024009",
    journal = "Phys. Rev. D",
    volume = "97",
    number = "2",
    pages = "024009",
    year = "2018"
}

@article{Sasaki:1981sx,
    author = "Sasaki, Misao and Nakamura, Takashi",
    title = "{Gravitational Radiation From a Kerr Black Hole. 1. Formulation and a Method for Numerical Analysis}",
    reportNumber = "RIFP-461",
    doi = "10.1143/PTP.67.1788",
    journal = "Prog. Theor. Phys.",
    volume = "67",
    pages = "1788",
    year = "1982"
}

@article{Sennett:2019bpc,
    author = "Sennett, Noah and Brito, Richard and Buonanno, Alessandra and Gorbenko, Victor and Senatore, Leonardo",
    title = "{Gravitational-Wave Constraints on an Effective Field-Theory Extension of General Relativity}",
    eprint = "1912.09917",
    archivePrefix = "arXiv",
    primaryClass = "gr-qc",
    doi = "10.1103/PhysRevD.102.044056",
    journal = "Phys. Rev. D",
    volume = "102",
    number = "4",
    pages = "044056",
    year = "2020"
}

@article{Shibata:1992zs,
    author = "Shibata, Masaru and Nakamura, Takashi",
    title = "{Metric perturbations induced by a particle falling into a Schwarzschild black hole 1: Formulation}",
    reportNumber = "YITP-K-967, KUNS-1116",
    doi = "10.1143/PTP.87.1139",
    journal = "Prog. Theor. Phys.",
    volume = "87",
    pages = "1139--1158",
    year = "1992"
}

@article{Silva:2022srr,
    author = "Silva, Hector O. and Ghosh, Abhirup and Buonanno, Alessandra",
    title = "{Black-hole ringdown as a probe of higher-curvature gravity theories}",
    eprint = "2205.05132",
    archivePrefix = "arXiv",
    primaryClass = "gr-qc",
    doi = "10.1103/PhysRevD.107.044030",
    journal = "Phys. Rev. D",
    volume = "107",
    number = "4",
    pages = "044030",
    year = "2023"
}

@article{Silva:2023cer,
    author = "Silva, Hector O. and Tambalo, Giovanni and Glampedakis, Kostas and Yagi, Kent",
    title = "{Gravitational radiation from a particle plunging into a Schwarzschild black hole: Frequency-domain and semirelativistic analyses}",
    eprint = "2308.14823",
    archivePrefix = "arXiv",
    primaryClass = "gr-qc",
    doi = "10.1103/PhysRevD.109.024036",
    journal = "Phys. Rev. D",
    volume = "109",
    number = "2",
    pages = "024036",
    year = "2024"
}

@article{Silva:2024ffz,
    author = "Silva, Hector O. and Tambalo, Giovanni and Glampedakis, Kostas and Yagi, Kent and Steinhoff, Jan",
    title = "{Quasinormal modes and their excitation beyond general relativity}",
    eprint = "2404.11110",
    archivePrefix = "arXiv",
    primaryClass = "gr-qc",
    doi = "10.1103/PhysRevD.110.024042",
    journal = "Phys. Rev. D",
    volume = "110",
    number = "2",
    pages = "024042",
    year = "2024"
}

@article{Silva:2026td,
    author = "Silva, Hector O. and Tambalo, Giovanni and Glampedakis, Kostas and Yagi, Kent",
    title = "{Quasinormal modes and their excitation beyond general relativity. II. Isospectrality loss in gravitational waveforms}",
    eprint = "2601.13411",
    archivePrefix = "arXiv",
    primaryClass = "gr-qc",
    doi = "10.1103/lgfg-lvjn",
    journal = "Phys. Rev. D",
    volume = "113",
    number = "8",
    pages = "084012",
    year = "2026"
}

@article{Tashiro:1981ae,
    author = "Tashiro, Y. and Ezawa, H.",
    title = "{Gravitational Radiation of a Particle Falling Towards a Black Hole. I. The Case of Nonrotating Black Hole}",
    doi = "10.1143/PTP.66.1612",
    journal = "Prog. Theor. Phys.",
    volume = "66",
    pages = "1612--1626",
    year = "1981"
}

@article{Tomikawa:2021pca,
    author = "Tomikawa, Keitaro and Kobayashi, Tsutomu",
    title = "{Perturbations and quasinormal modes of black holes with time-dependent scalar hair in shift-symmetric scalar-tensor theories}",
    eprint = "2101.03790",
    archivePrefix = "arXiv",
    primaryClass = "gr-qc",
    reportNumber = "RUP-21-3",
    doi = "10.1103/PhysRevD.103.084041",
    journal = "Phys. Rev. D",
    volume = "103",
    number = "8",
    pages = "084041",
    year = "2021"
}

@article{Zerilli:1970se,
    author = "Zerilli, Frank J.",
    title = "{Effective potential for even parity Regge-Wheeler gravitational perturbation equations}",
    doi = "10.1103/PhysRevLett.24.737",
    journal = "Phys. Rev. Lett.",
    volume = "24",
    pages = "737--738",
    year = "1970"
}

@article{Zerilli:1970wzz,
    author = "Zerilli, F. J.",
    title = "{Gravitational field of a particle falling in a schwarzschild geometry analyzed in tensor harmonics}",
    doi = "10.1103/PhysRevD.2.2141",
    journal = "Phys. Rev. D",
    volume = "2",
    pages = "2141--2160",
    year = "1970"
}

@article{Camanho:2014apa,
	archiveprefix = {arXiv},
	author = {Camanho, Xian O. and Edelstein, Jose D. and Maldacena, Juan and Zhiboedov, Alexander},
	doi = {10.1007/JHEP02(2016)020},
	eprint = {1407.5597},
	journal = {JHEP},
	pages = {020},
	primaryclass = {hep-th},
	title = {{Causality Constraints on Corrections to the Graviton Three-Point Coupling}},
	volume = {02},
	year = {2016}}

@article{Bucciotti:2026svg,
    author = "Bucciotti, Bruno and Creminelli, Paolo and Longo, Alessandro and McBlain, Warin Patrick and Trincherini, Enrico",
    title = "{On the asymptotic causal structure in gravitational EFTs}",
    eprint = "2605.00089",
    archivePrefix = "arXiv",
    primaryClass = "hep-th",
    doi = "10.1007/JHEP11(2026)237",
    journal = "JHEP",
    volume = "11",
    pages = "237",
    year = "2026"
}

@article{Bellazzini:2015cra,
	archiveprefix = {arXiv},
	author = {Bellazzini, Brando and Cheung, Clifford and Remmen, Grant N.},
	doi = {10.1103/PhysRevD.93.064076},
	eprint = {1509.00851},
	journal = {Phys. Rev. D},
	number = {6},
	pages = {064076},
	primaryclass = {hep-th},
	reportnumber = {CALT-TH-2015-044, SACLAY-T15-161},
	title = {{Quantum Gravity Constraints from Unitarity and Analyticity}},
	volume = {93},
	year = {2016}}

@article{Bern:2021ppb,
	archiveprefix = {arXiv},
	author = {Bern, Zvi and Kosmopoulos, Dimitrios and Zhiboedov, Alexander},
	doi = {10.1088/1751-8121/ac0e51},
	eprint = {2103.12728},
	journal = {J. Phys. A},
	number = {34},
	pages = {344002},
	primaryclass = {hep-th},
	reportnumber = {CERN-TH-2021-035},
	title = {{Gravitational effective field theory islands, low-spin dominance, and the four-graviton amplitude}},
	volume = {54},
	year = {2021}}

@article{Caron-Huot:2022ugt,
    author = "Caron-Huot, Simon and Li, Yue-Zhou and Parra-Martinez, Julio and Simmons-Duffin, David",
    title = "{Causality constraints on corrections to Einstein gravity}",
    eprint = "2201.06602",
    archivePrefix = "arXiv",
    primaryClass = "hep-th",
    reportNumber = "CALT-TH 2021-003",
    doi = "10.1007/JHEP05(2023)122",
    journal = "JHEP",
    volume = "05",
    pages = "122",
    year = "2023"
}

@article{Bellazzini:2025bay,
    author = "Bellazzini, B. and Berman, J. and Isabella, G. and Riva, F. and Romano, M. and Sciotti, F.",
    title = "{Positivity with long-range interactions}",
    eprint = "2512.13780",
    archivePrefix = "arXiv",
    primaryClass = "hep-th",
    doi = "10.1007/JHEP07(2026)235",
    journal = "JHEP",
    volume = "07",
    pages = "235",
    year = "2026"
}

@article{Serra:2022pzl,
    author = "Serra, Francesco and Serra, Javi and Trincherini, Enrico and Trombetta, Leonardo G.",
    title = "{Causality constraints on black holes beyond GR}",
    eprint = "2205.08551",
    archivePrefix = "arXiv",
    primaryClass = "hep-th",
    doi = "10.1007/JHEP08(2022)157",
    journal = "JHEP",
    volume = "08",
    pages = "157",
    year = "2022"
}

@article{Chang:2025cxc,
    author = "Chang, Cyuan-Han and Parra-Martinez, Julio",
    title = "{Graviton loops and negativity}",
    eprint = "2501.17949",
    archivePrefix = "arXiv",
    primaryClass = "hep-th",
    doi = "10.1007/JHEP08(2025)175",
    journal = "JHEP",
    volume = "08",
    pages = "175",
    year = "2025"
}

@article{Gruzinov:2006ie,
    author = "Gruzinov, Andrei and Kleban, Matthew",
    title = "{Causality Constrains Higher Curvature Corrections to Gravity}",
    eprint = "hep-th/0612015",
    archivePrefix = "arXiv",
    journal = "Class. Quant. Grav.",
    volume = "24",
    pages = "3521--3524",
    year = "2007"
}

@article{Nicolis:2004qq,
    author = "Nicolis, Alberto and Rattazzi, Riccardo",
    title = "{Classical and quantum consistency of the DGP model}",
    eprint = "hep-th/0404159",
    archivePrefix = "arXiv",
    reportNumber = "IFT-UAM-CSIC-04-13, CERN-PH-TH-2004-063",
    doi = "10.1088/1126-6708/2004/06/059",
    journal = "JHEP",
    volume = "06",
    pages = "059",
    year = "2004"
}

@article{Adams:2006sv,
    author = "Adams, Allan and Arkani-Hamed, Nima and Dubovsky, Sergei and Nicolis, Alberto and Rattazzi, Riccardo",
    title = "{Causality, analyticity and an IR obstruction to UV completion}",
    eprint = "hep-th/0602178",
    archivePrefix = "arXiv",
    reportNumber = "CERN-PH-TH-2006-033, HUTP-06-A0005",
    doi = "10.1088/1126-6708/2006/10/014",
    journal = "JHEP",
    volume = "10",
    pages = "014",
    year = "2006"
}

@article{deRham:2019ctd,
    author = "de Rham, Claudia and Tolley, Andrew J.",
    title = "{Speed of gravity}",
    eprint = "1909.00881",
    archivePrefix = "arXiv",
    primaryClass = "hep-th",
    reportNumber = "Imperial/TP/2019/CdR/04",
    doi = "10.1103/PhysRevD.101.063518",
    journal = "Phys. Rev. D",
    volume = "101",
    number = "6",
    pages = "063518",
    year = "2020"
}

@article{AccettulliHuber:2020dal,
    author = "Accettulli Huber, Manuel and Brandhuber, Andreas and De Angelis, Stefano and Travaglini, Gabriele",
    title = "{From amplitudes to gravitational radiation with cubic interactions and tidal effects}",
    eprint = "2012.06548",
    archivePrefix = "arXiv",
    primaryClass = "hep-th",
    reportNumber = "QMUL-PH-20-19, SAGEX-20-19-E",
    doi = "10.1103/PhysRevD.103.045015",
    journal = "Phys. Rev. D",
    volume = "103",
    number = "4",
    pages = "045015",
    year = "2021"
}

@article{Berti:2015itd,
    author = "Berti, Emanuele and others",
    title = "{Testing General Relativity with Present and Future Astrophysical Observations}",
    eprint = "1501.07274",
    archivePrefix = "arXiv",
    primaryClass = "gr-qc",
    doi = "10.1088/0264-9381/32/24/243001",
    journal = "Class. Quant. Grav.",
    volume = "32",
    pages = "243001",
    year = "2015"
}

@article{Barack:2018yly,
    author = "Barack, Leor and others",
    title = "{Black holes, gravitational waves and fundamental physics: a roadmap}",
    eprint = "1806.05195",
    archivePrefix = "arXiv",
    primaryClass = "gr-qc",
    doi = "10.1088/1361-6382/ab0587",
    journal = "Class. Quant. Grav.",
    volume = "36",
    number = "14",
    pages = "143001",
    year = "2019"
}

@article{Berti:2018vdi,
    author = "Berti, Emanuele and Yagi, Kent and Yang, Huan and Yunes, Nicol{\'a}s",
    title = "{Extreme Gravity Tests with Gravitational Waves from Compact Binary Coalescences: (II) Ringdown}",
    eprint = "1801.03587",
    archivePrefix = "arXiv",
    primaryClass = "gr-qc",
    doi = "10.1007/s10714-018-2372-6",
    journal = "Gen. Rel. Grav.",
    volume = "50",
    number = "5",
    pages = "49",
    year = "2018"
}

@article{Berti:2025hly,
    author = "Berti, Emanuele and others",
    editor = "Berti, Emanuele and Cardoso, Vitor and Carullo, Gregorio",
    title = "{Black hole spectroscopy: from theory to experiment}",
    eprint = "2505.23895",
    archivePrefix = "arXiv",
    primaryClass = "gr-qc",
    reportNumber = "RUP-25-10; YITP-25-64; RIKEN-iTHEMS-Report-25",
    doi = "10.1088/1361-6382/ae59e2",
    journal = "Class. Quant. Grav.",
    volume = "43",
    number = "12",
    pages = "123001",
    year = "2026"
}

@article{LIGOScientific:2025wao,
    author = "Abac, A. G. and others",
    collaboration = "LIGO Scientific, Virgo, KAGRA",
    title = "{Black Hole Spectroscopy and Tests of General Relativity with GW250114}",
    eprint = "2509.08099",
    archivePrefix = "arXiv",
    primaryClass = "gr-qc",
    reportNumber = "LIGO P2500461",
    doi = "10.1103/6c61-fm1n",
    journal = "Phys. Rev. Lett.",
    volume = "136",
    number = "4",
    pages = "041403",
    year = "2026"
}

@article{Wardell:2021fyy,
    author = "Wardell, Barry and Pound, Adam and Warburton, Niels and Miller, Jeremy and Durkan, Leanne and Le Tiec, Alexandre",
    title = "{Gravitational Waveforms for Compact Binaries from Second-Order Self-Force Theory}",
    eprint = "2112.12265",
    archivePrefix = "arXiv",
    primaryClass = "gr-qc",
    doi = "10.1103/PhysRevLett.130.241402",
    journal = "Phys. Rev. Lett.",
    volume = "130",
    number = "24",
    pages = "241402",
    year = "2023"
}

@article{Barack:2018yvs,
    author = "Barack, Leor and Pound, Adam",
    title = "{Self-force and radiation reaction in general relativity}",
    eprint = "1805.10385",
    archivePrefix = "arXiv",
    primaryClass = "gr-qc",
    doi = "10.1088/1361-6633/aae552",
    journal = "Rept. Prog. Phys.",
    volume = "82",
    number = "1",
    pages = "016904",
    year = "2019"
}

@article{Cao:2025qws,
    author = "Cao, Li-Ming and Ji, Ming-Fei and Wu, Liang-Bi and Zhou, Yu-Sen",
    title = "{Pseudospectrum and time-domain analysis of the EFT corrected black holes}",
    eprint = "2508.13894",
    archivePrefix = "arXiv",
    primaryClass = "gr-qc",
    reportNumber = "ICTS-USTC/PCFT-25-33",
    doi = "10.1103/jc1v-g6hc",
    journal = "Phys. Rev. D",
    volume = "112",
    number = "12",
    pages = "124022",
    year = "2025"
}

@misc{Scheopner:2026sok,
    author = "Scheopner, Trevor and Lichtner, Felix",
    title = "{Variational Approach to the Mathisson-Papapetrou-Dixon Equations of Motion for Extended Objects in General Relativity}",
    eprint = "2611.10794",
    archivePrefix = "arXiv",
    primaryClass = "gr-qc",
    month = "11",
    year = "2026"
}

@misc{Weller:2026jqu,
    author = "Weller, Colin and Li, Dongjun and Wagle, Pratik and Laeuger, Andrew and Chen, Yanbei and Yunes, Nicol{\'a}s",
    title = "{Chiral symmetry and black hole isospectrality}",
    eprint = "2608.21532",
    archivePrefix = "arXiv",
    primaryClass = "gr-qc",
    month = "8",
    year = "2026"
}

@article{Mart_n_Garc_a_2008,
   title={x{P}erm: fast index canonicalization for tensor computer algebra},
   eprint = "0803.0862",
   archivePrefix = "arXiv",
   primaryClass = "cs-sc",
   volume={179},
   ISSN={0010-4655},
   url={http://dx.doi.org/10.1016/j.cpc.2008.05.009},
   DOI={10.1016/j.cpc.2008.05.009},
   number={8},
   journal={Computer Physics Communications},
   publisher={Elsevier BV},
   author={Martin-Garcia, Jose M.},
   year={2008},
   month={Oct},
   pages={597--603}
}

@misc{xAct,
  title = {\emph{x{A}ct: Efficient tensor computer algebra for the Wolfram Language}},
  howpublished = {\url{http://www.xact.es/ }}
}

\end{document}